\documentclass[journal=jctcce,manuscript=article]{achemso}

\usepackage{amsmath}
\usepackage{amssymb}
\usepackage{graphicx}
\usepackage{tikz}
\usetikzlibrary{shapes.geometric}
\usepackage{float}
\usepackage{placeins}
\usepackage{needspace}
\usepackage{hyperref}
\usepackage{xcolor}
\usepackage[normalem]{ulem}
\usepackage{csvsimple}
\usepackage{booktabs}
\usepackage{siunitx}
\usepackage{ifthen}
\usepackage{makecell}
\usepackage{multirow}
\usepackage[utf8]{inputenc}

\author{Yi-Fan Hou}
\email{yfhou2000@stu.xmu.edu.cn}
\affiliation[First University]{State Key Laboratory of Physical Chemistry of Solid Surfaces, Department of Chemistry, College of Chemistry and Chemical Engineering, and Fujian Provincial Key Laboratory of Theoretical and Computational Chemistry, Xiamen University, Xiamen 361005, China.}

\author{Jinming Hu}
\affiliation[First University]{State Key Laboratory of Physical Chemistry of Solid Surfaces, Department of Chemistry, College of Chemistry and Chemical Engineering, and Fujian Provincial Key Laboratory of Theoretical and Computational Chemistry, Xiamen University, Xiamen 361005, China.}

\author{Pavlo O. Dral}
\email{dral@xmu.edu.cn}
\affiliation[First University]{State Key Laboratory of Physical Chemistry of Solid Surfaces, Department of Chemistry, College of Chemistry and Chemical Engineering, and Fujian Provincial Key Laboratory of Theoretical and Computational Chemistry, Xiamen University, Xiamen 361005, China.}
\alsoaffiliation[Second University]{Institute of Physics, Faculty of Physics, Astronomy, and Informatics, Nicolaus Copernicus University in Torun, ul. Grudziadzka 5, 87-100 Torun, Poland.}
\alsoaffiliation[Third Institution]{Institute of Advanced Studies, Nicolaus Copernicus University in Torun, ul. Wilenska 4, 87-100 Torun, Poland.}
\alsoaffiliation[Aitomistic]{Aitomistic, Shenzhen 518000, China.}

\title[GOAL]{GOAL: Enabling Geometry Optimization for Methods Lacking Analytical Gradients via Active Delta-Learning}

\makeatletter

\newcommand*\l@sisection{\@dottedtocline{1}{0em}{0em}}
\newcommand*\l@sisubsection{\@dottedtocline{2}{1.5em}{0em}}

\newcommand{\sicontentsname}{\texorpdfstring{Table of Contents}{Supporting Information Contents}}

\newcommand{\sisection}[1]{%
  \phantomsection\addcontentsline{sit}{sisection}{#1}\section*{#1}}
\newcommand{\sisubsection}[1]{%
  \phantomsection\addcontentsline{sit}{sisubsection}{#1}\subsection*{#1}}

\newcommand{\printsicontents}{%
  \begingroup
    \c@tocdepth=2\relax
    \renewcommand*\@pnumwidth{1.8em}%
    \renewcommand*\@tocrmarg{2.4em}%
    \section*{\sicontentsname}%
    \setlength{\baselineskip}{16pt}\@starttoc{sit}%
  \endgroup}

\makeatother

\mciteErrorOnUnknownfalse
\makeatletter
\newwrite\si@auxout
\newcommand{\startsireferences}[1]{%
  \if@filesw
    \immediate\openout\si@auxout=\jobname-si.aux\relax
    \immediate\write\si@auxout{\relax}%
    \immediate\write\si@auxout{\string\citation{achemso-control}}%
    \immediate\write\si@auxout{\string\bibstyle{\acs@bibstyle}}%
    \immediate\write\si@auxout{\string\bibdata{acs-\jobname,#1}}%
  \fi
  \gdef\mciteauxout{\si@auxout}%
  \gdef\mcitetrackID{si}%
  \gdef\@extra@b@citeb{@SI}%
  \global\let\si@std@citex\@citex
  \gdef\@citex[##1][##2]##3{%
    \begingroup\let\@auxout\si@auxout
    \si@std@citex[##1][##2]{##3}%
    \endgroup}%
  \global\let\si@main@citenumfont\citenumfont
  \gdef\citenumfont##1{\si@main@citenumfont{S##1}}%
}
\newcommand{\printsireferences}{%
  \begingroup
    \def\mcitebibtrackID{si}%
    \let\si@main@bibnumfmt\bibnumfmt
    \def\bibnumfmt##1{\si@main@bibnumfmt{S##1}}%
    \def\bibsection{\sisection{References}}%
    \let\si@std@NAT@wrout\NAT@wrout
    \def\NAT@wrout##1##2##3##4##5{\si@std@NAT@wrout{##1}{##2}{##3}{##4}{##5@SI}}%
    \@input@{\jobname-si.bbl}%
  \endgroup
  \if@filesw\immediate\closeout\si@auxout\fi
}
\makeatother

\begin{document}
\pdfbookmark[0]{GOAL}{goal-paper}

\begin{abstract}
Geometry optimization is a prerequisite for studying molecular properties, yet many quantum mechanical (QM) methods lack analytical energy gradients, and numerical gradients are expensive. We introduce GOAL---Geometry Optimization via Active Delta-Learning---which enables efficient geometry optimization for electronic-structure methods lacking analytical gradients. GOAL trains a machine learning (ML) correction to a low-cost baseline method to approximate an expensive QM target method, while physics-informed active learning minimizes the required number of target single-point calculations. In our benchmarks, GOAL closely reproduces analytical-gradient reference geometries while greatly reducing the number of single-point energy calculations at the target level compared with numerical differentiation. Stochastic sampling also lets GOAL explore nearby minima, e.g., finding lower-energy minima where the reference QM calculations with analytical gradients from the same starting geometries stop at saddle points. We demonstrate on systems with 29--58 atoms that GOAL enables DLPNO-CCSD(T)-level optimizations for applications of practical interest, e.g., pericyclic reaction energies, the Rolipram conformer energy gap, and hydrogen bonding and stacking in guanine--cytosine complexes. For the hydrogen-bonded protons, the calculated changes in $^1$H NMR chemical shifts upon pair formation differ by up to 0.60~ppm between GOAL and DFT geometries, highlighting the importance of the optimization level for properties sensitive to minute changes in the local environment.
\end{abstract}

\section{Introduction}

\begin{figure}[!htbp]
\centering
\includegraphics[width=0.95\textwidth]{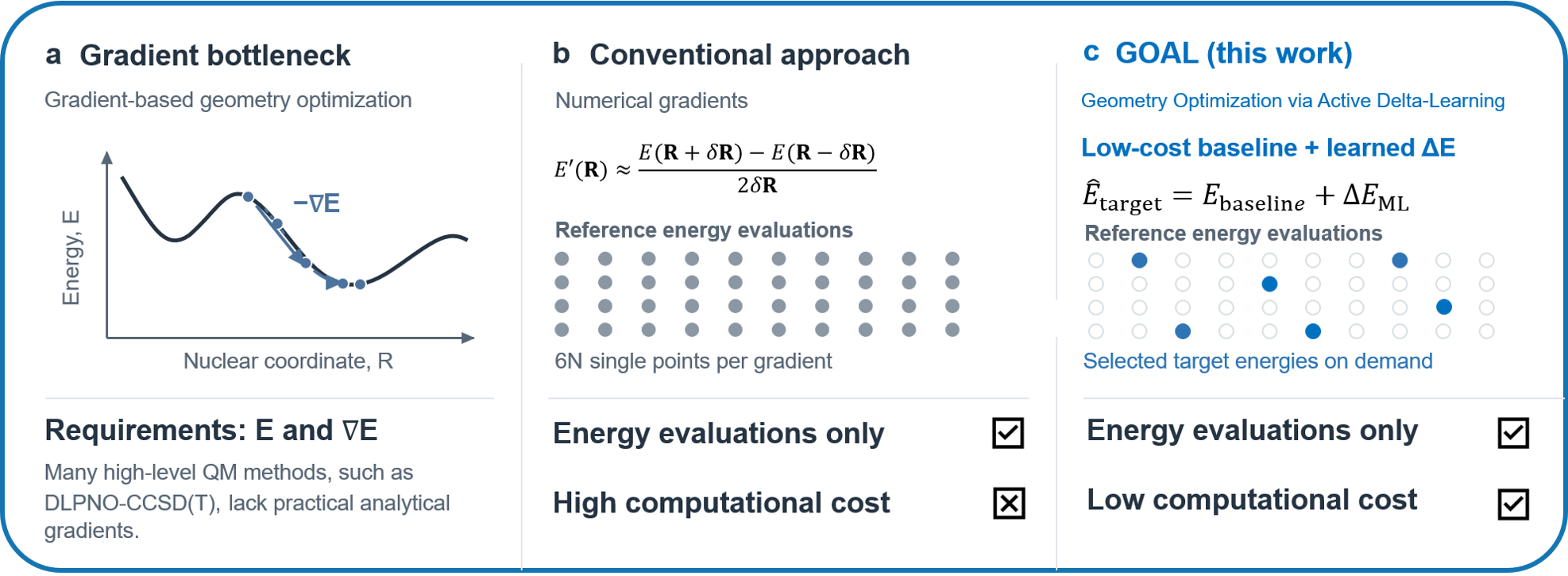}
\caption{Motivation and overview of GOAL. (a) Many high-level QM methods lack practical analytical gradients. (b) Central finite differences require approximately \(6N\) target energy evaluations per gradient for an \(N\)-atom system. (c) GOAL uses ML-based surrogate gradients through active $\Delta$-learning. The dot patterns are schematic.}
\label{fig:overview}
\end{figure}

Geometry optimization is typically a prerequisite for investigating molecular properties.\cite{Schlegel2011_GeometryOptimization} The procedure requires at least first-order energy derivatives (gradients), and sometimes higher-order derivatives. However, deriving and implementing analytical energy gradients remains one of the major challenges in theoretical chemistry.\cite{AlAbri2021_DerivativeFreeOptimizationMethod,Larson2019_DerivativeFreeOptimizationMethods} Many highly accurate quantum mechanical (QM) methods---including local coupled-cluster approximations such as DLPNO-CCSD(T)\cite{Liakos2020_ComprehensiveBenchmarkResults,Pogrebetsky2023_MP2BasedCorrectionScheme} and multireference perturbation theories such as QD-NEVPT2\cite{Angeli2001_IntroductionNElectronValence,Angeli2002_NElectronValenceState}---lack practical analytical gradient implementations. The standard alternative is to approximate gradients numerically via finite differences or related schemes,\cite{Berahas2019_TheoreticalEmpiricalComparison,Shi2021_NumericalPerformanceDerivativeFree} but these approaches require multiple single-point calculations per degree of freedom per optimization step, rapidly becoming prohibitive for larger molecules (Figure~\ref{fig:overview}).

Machine learning (ML) offers an attractive alternative and has been used to accelerate geometry optimization.\cite{Denzel2018_GeometryOptimization,Raggi2020_RestrictedVarianceMolecularGeometry,Yang2021_MLGeometryOptimization,Singh2024_HybridGeometryOptimization} An ML model trained on the potential energy surface (PES) is inherently differentiable, providing energy gradients through automatic differentiation at low computational cost.\cite{Unke2021_MachineLearningForceFields,Xia2025_EvolutionMachineLearning,Dral2024_AIComputationalChemistry} This principle has already been exploited to access levels of theory that lack analytical gradients: ANI-1ccx uses transfer learning on high-level energies to approximate CCSD(T)*/CBS level,\cite{Smith2019_ApproachingCoupledCluster} AIQM-series of methods achieve better performance by combining this transfer learning approach with delta-learning,\cite{Zheng2021_ArtificialIntelligenceEnhanced,Chen2025_AIQM2OrganicReaction,AIQM3} ML-driven nonadiabatic dynamics have recently been carried out at the QD-NEVPT2 level without target gradients,\cite{Martyka2026_GradientsNotNeeded} and other multi-fidelity and multi-task training strategies\cite{Messerly2025_MultifidelityLearningInteratomic,Chen2025_OneToRule} have shown that high-accuracy models can be built from target-level energies alone. However, all these models are typically trained on large number of target-level energies, e.g., half a million in case of ANI-1ccx and AIQM method, and do not guarantee the same performance as their target methods. For example, the ANI-1ccx fails to reproduce the potential energy surface of the hydrogen molecule.\cite{Energy-conservation} For accurate geometry optimization of a specific molecule using only target energies, the challenge is to minimize total computational time by building an accurate, system-specific ML surrogate from the fewest possible target single-point calculations, while keeping training overhead very low.

Active learning (AL) offers a natural approach to this challenge by attempting to iteratively select the most relevant training points.\cite{Dai2020_EfficientPhaseDiagram,Smith2018_LessIsMore} Various AL strategies have been proposed.\cite{Chepkasov2026_ActiveLearningInteratomic,Wang2026_UniversalMLFFMaterialsReview,BurrSettles2009_ActiveLearningLiterature} For instance, the query-by-committee approach estimates uncertainty from the disagreement among multiple models.\cite{Smith2018_LessIsMore} In our previous work, we introduced active delta-learning (ADL),\cite{Huang2025_ActiveDeltaLearning} which combines delta-learning with physics-informed AL\cite{Hou2024_PhysicsInformedActive}---an uncertainty quantification scheme where two models trained on different amounts of physical information (with and without energy gradients) naturally disagree in under-sampled regions. ADL was shown to be more data-efficient and to deliver shorter time-to-solution than standard AL approaches,\cite{Huang2025_ActiveDeltaLearning} and has since proven effective for nonadiabatic molecular dynamics.\cite{Martyka2026_ActiveDeltaLearningSurface} An indication that ADL is the right approach for geometry optimization is the earlier RIPLEY algorithm\cite{Schmitz2018_GaussianProcessRegression} that combined delta-learning (HF or MP2 baseline, CCSD(F12$^{\ast}$)(T)/cc-pVDZ-F12 target) with the selection of new training points based on geometric dissimilarity and required about 30\% of the target single-point calculations needed for numerical-gradient optimization; however, this previous study was only shown to work for small molecules with up to 17 atoms and the authors highlighted the need for improved sampling.

Here, we adapt our physics-informed ADL scheme to geometry optimization without target-level gradients and show its general applicability to various combinations of methods and systems of practically relevant sizes with up to 58 atoms at the DLPNO-CCSD(T) level, for which analytical gradients are unavailable. In this approach, which we call GOAL (Geometry Optimization via Active Delta-Learning), the main model learns the energy correction $\Delta E = E_{\text{target}} - E_{\text{baseline}}$, where the baseline is a cheap electronic structure method whose analytical gradients are available (e.g., a semi-empirical QM method); adding this correction to the baseline energy yields the estimated energy at the target level $\hat{E}_{\text{target}} = E_{\text{baseline}} + \Delta E_{\text{ML}}$. The auxiliary model, by contrast, is trained directly on $E_{\text{target}}$. Because the main model prediction incorporates additional physical knowledge from the baseline PES that the auxiliary model lacks, the two predictions diverge in under-sampled regions, providing a robust, gradient-free uncertainty signal for active learning. Whenever the disagreement exceeds a threshold, GOAL adds one geometry to the training set, evaluates its target energy and retrains both models. In our two-step protocol, we first locate a minimum and then tighten this threshold to refine the geometry near the minimum.

We implemented GOAL as open-source software using the active learning module of MLatom.\cite{Dral2013_MLatomPackageAtomistic,Dral2024_MLatom3Platform} While the framework is agnostic to the choice of ML model, we adopt kernel ridge regression (KRR),\cite{Hou2023_ExplicitLearningDerivatives} which has been shown to outperform feedforward neural networks in the relevant regime of small, system-specific, and energy-only training sets ($<$1000 points).\cite{Pinheiro2021_ChoosingRightMolecular} Although equivariant graph neural networks excel when trained on both energies and gradients,\cite{Batzner2022_E3EquivariantGraph,Zhang2026_NodeEquivariantMessage} they are computationally more demanding, and their performance in the regime considered here has not been systematically assessed. To evaluate GOAL's accuracy and efficiency, we benchmark it against optimization with analytical and numerical gradients on the e-Baker set of 33 organic molecules and the A24 set of 24 noncovalent complexes, assessing both structural accuracy and data efficiency relative to numerical gradients. On average, two-step GOAL required 22\% and 12\% of the estimated number of target single-point calculations for numerical-gradient optimization on e-Baker and A24, respectively. We further demonstrate GOAL for geometry optimization at the DLPNO-CCSD(T) and CCSD(T) levels of theory on the MGBL19 dataset. We also show that the random initial sampling of training geometries in GOAL can find lower-energy local minima in the vicinity of the initial geometry compared to the reference optimizations with the QM methods with analytical gradients. Finally, we apply GOAL to relatively large systems of practical interest to perform geometry optimizations at the DLPNO-CCSD(T) level and demonstrate that for guanine--cytosine, the calculated changes in the $^1$H NMR chemical shifts are sensitive to the level of theory used for optimization. To facilitate automated use, we also provide GOAL as an agent skill that enables coding agents to autonomously set up and run calculations.

\section{Methods}

\subsection{Physics-informed active delta-learning}

\begin{figure}[!htbp]
\centering
\resizebox{0.8\textwidth}{!}{\includegraphics{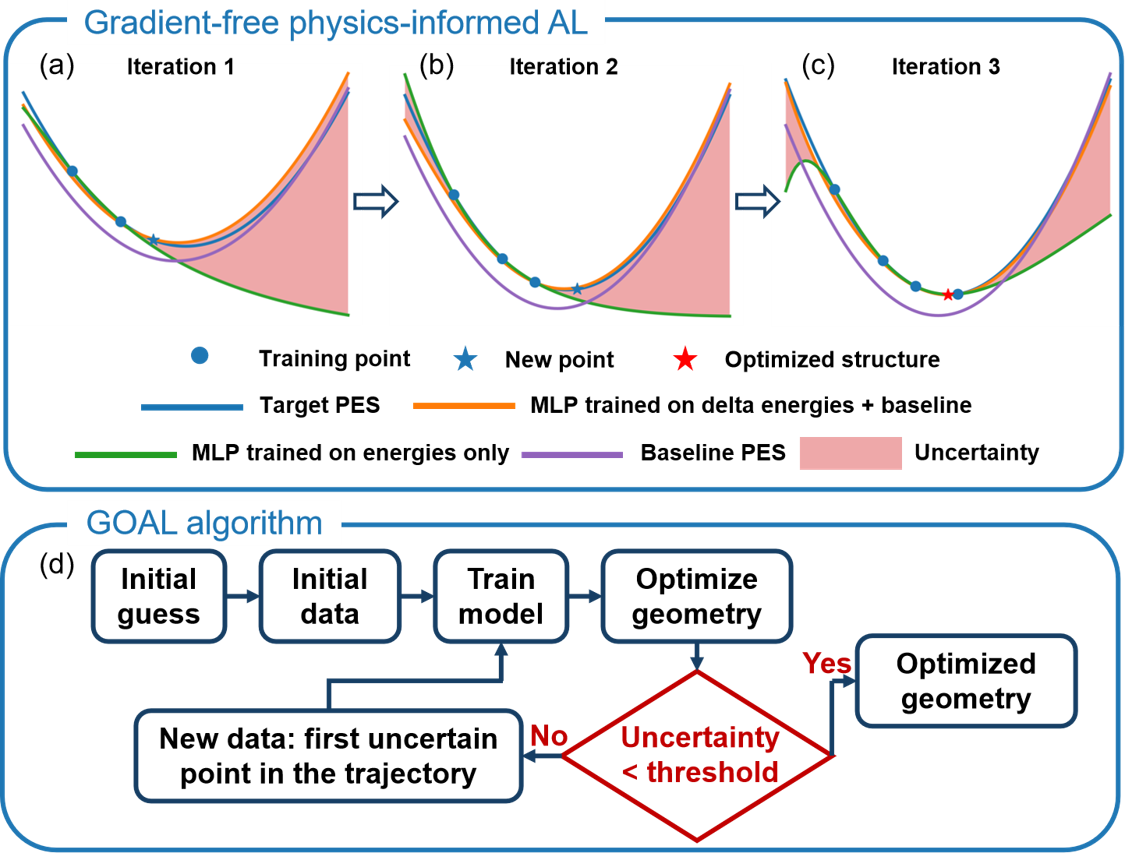}}
\par\smallskip
\includegraphics[width=0.90\textwidth]{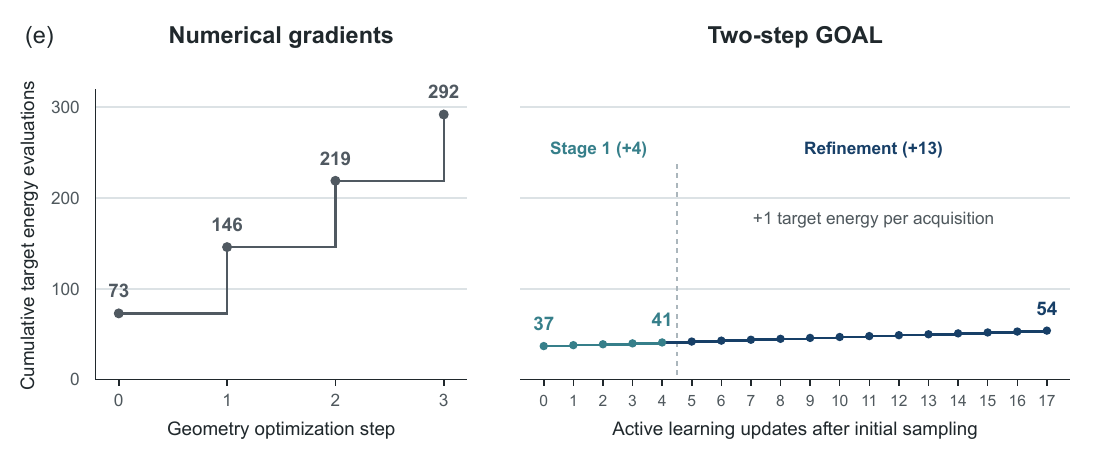}
\caption{Physics-informed active delta-learning scheme and the GOAL workflow. Blue solid line: target PES; orange: main model (delta-learning plus baseline PES); green: auxiliary model (trained on energies only); purple: baseline PES. Blue circles: training points; blue stars: newly added points; red star: final optimized structure; red shading: model uncertainty. (a)~First iteration: models are trained on randomly sampled points around the initial guess; an uncertain point encountered during optimization is labeled and added. (b)~Subsequent iteration with improved models. (c)~Final iteration: the optimized structure is certain and AL converges. (d)~Schematic workflow of the GOAL algorithm. (e)~Example application of GOAL for benzene optimization with B3LYP/6-31G* using GFN2-xTB as baseline. GOAL starts with 37 geometries, including the initial guess, and adds one per active-learning update. For comparison, each numerical energy-and-gradient evaluation uses 72 displaced geometries and the central geometry.}
\label{fig:1}
\end{figure}

The GOAL algorithm builds on the physics-informed AL scheme introduced in Ref.~\citenum{Hou2024_PhysicsInformedActive}. The central idea is that two models trained on different physical information will diverge in extrapolative (under-sampled) regions, providing a natural uncertainty measure (Figure~\ref{fig:1}).

In the original, gradient-based variant, the main model is trained on energies and energy gradients while the auxiliary model is trained on energies only. Because this formulation requires target gradients, it cannot be applied when such gradients are unavailable. We therefore propose an active delta-learning scheme in which the required physical discrepancy is introduced through delta-learning rather than through gradient information.

The main model is trained on the energy difference between the target and baseline methods:
\begin{equation}
\label{eq:1}
\Delta E = E_{\text{target}} - E_{\text{baseline}}.
\end{equation}
The predicted energy at the target level is then:
\begin{equation}
\label{eq:2}
\hat{E}_{\text{target}} = E_{\text{baseline}} + \Delta E_{\text{ML}},
\end{equation}
where $\Delta E_{\text{ML}}$ is the ML prediction of the energy correction. The auxiliary model, in contrast, is trained directly on $E_{\text{target}}$~and yields its energy prediction $\hat{E}_{\text{aux}}$. The key insight is that the main model possesses additional physical knowledge from the baseline PES, causing the two models to disagree in under-sampled regions.

The forces are obtained analogously---the ML-predicted energy correction is differentiated and the resulting forces are added to the baseline forces:
\begin{equation}
\label{eq:3}
\hat{F}_{\text{target}} = F_{\text{baseline}} + \Delta F_{\text{ML}}.
\end{equation}

The uncertainty $U$ is defined as the absolute energy deviation between the two models:
\begin{equation}
\label{eq:4}
U = |\hat{E}_{\text{target}} - \hat{E}_{\text{aux}}|.
\end{equation}

The uncertainty quantification (UQ) threshold is set as:
\begin{equation}
\label{eq:5}
\text{UQ}_{\text{threshold}} = \sqrt{N_{\text{atom}}} \times E_{\text{th}},
\end{equation}
where $N_{\text{atom}}$ is the number of atoms and $E_{\text{th}}$ is a user-defined constant. Throughout this work, threshold values are quoted as $E_{\text{th}}$, e.g.\ $E_{\text{th}}=10^{-5}$~hartree corresponds to $\text{UQ}_{\text{threshold}}=\sqrt{N_{\text{atom}}}\times10^{-5}$~hartree.

We use a two-step protocol for GOAL unless mentioned otherwise. We first locate a minimum with a normal UQ threshold ($E_{\text{th}}=10^{-5}$~hartree) and then refine the geometry with a tight threshold ($E_{\text{th}}=10^{-6}$~hartree). We also tested single-step optimizations and a three-step protocol that adds an initial optimization with a loose threshold ($E_{\text{th}}=10^{-4}$~hartree). The Supporting Information (SI) compares the threshold strategies (Tables~\ref{tab:s1}--\ref{tab:s3} and Figures~\ref{fig:all_thresholds} and~\ref{fig:ebaker_3step}).

The initial training set consists of $N_{\text{train}}^{\text{init}} = \max(20,\, 3N_{\text{atom}}+1)$ structures: the initial guess plus additional conformations obtained by random perturbation of up to $\pm 0.001$~\AA{} in each Cartesian degree of freedom.

In each AL iteration, geometry optimization proceeds on the main model PES until the uncertainty exceeds $\text{UQ}_{\text{threshold}}$. Only a single uncertain geometry is then labeled at the target QM level and added to the training set (Figure~\ref{fig:1}a--b). As an example, for benzene, GOAL added only four geometries in the first stage and 13 during refinement (Figure~\ref{fig:1}e, see the e-Baker benchmark below). If the initial structure itself is flagged as uncertain, a randomly perturbed neighboring structure is sampled instead. (We mention in passing that we do not start each new iteration from the last point of the optimization trajectory, because the BFGS algorithm, which we use for geometry optimization as mentioned below, approximates Hessian using information from the previous optimization steps and restarting from the last point of the previos optimization trajectory will lose essential information.) Convergence is reached when the fully optimized structure is classified as certain (Figure~\ref{fig:1}c). The complete workflow is summarized in Figure~\ref{fig:1}d.

Throughout this work, we use KRR with the RE descriptor (KREG), which has shown good accuracy for small training sets\cite{ML-CH3Cl,Hou2023_ExplicitLearningDerivatives}. We randomly divided the training set into ten subsets. For each subset, we optimized the KREG hyperparameters by a two-stage grid search using the other nine subsets for training and the held-out subset for validation. We selected the hyperparameters that yielded the lowest validation RMSE among the ten splits and retrained the model on the full training set.

\subsection{Geometry optimization setup}

GOAL is agnostic to the choice of geometry optimization algorithm. In this work, we use the GeomeTRIC optimizer,\cite{Wang2016_GeometryOptimizationSimple} which transforms Cartesian coordinates into translation-rotation-internal coordinates (TRIC) and employs a trust-radius quasi-Newton method with Broyden–Fletcher–Goldfarb–Shanno (BFGS) Hessian updates.

For comparison, numerical gradients are computed via central finite differences:
\begin{equation}
E'(\mathbf{R}) \approx \frac{E(\mathbf{R}+\delta\mathbf{R}) - E(\mathbf{R}-\delta\mathbf{R})}{2\delta\mathbf{R}},
\end{equation}
requiring $6N_{\text{atom}}+1$ single-point energy evaluations per optimization step (without exploiting symmetry).

\subsection{Computational details}

We performed the GOAL calculations with MLatom.\cite{Dral2013_MLatomPackageAtomistic,Dral2024_MLatom3Platform} We used Gaussian~16\cite{Frisch2016_Gaussian16RevB01} for the B3LYP/6-31G* and B3LYP-D3(BJ)/def2-TZVP benchmark calculations. We combined B3LYP\cite{Becke1993,Lee1988,Stephens1994} with the 6-31G* basis set\cite{Hehre1972,Hariharan1973} for e-Baker and used the D3 dispersion correction\cite{Grimme2010_DFTD} with Becke--Johnson damping\cite{Grimme2011BJ} and the def2-TZVP basis set\cite{Weigend2005_BalancedBasisSets} for A24. We performed GFN2-xTB\cite{Bannwarth2019_GFN2xTBAccurate} calculations with xtb\cite{Bannwarth2020_xtb} and DLPNO-CCSD(T)\cite{Riplinger2013,Guo2018_DLPNOCCSDT} and CCSD(T)\cite{Raghavachari1989_FifthOrderPerturbationComparison} calculations with ORCA.\cite{Neese2012_ORCA,Neese2018_ORCA4} We used the correlation-consistent cc-pVDZ and cc-pVTZ basis sets.\cite{Dunning1989_GaussianBasisSets} We used geomeTRIC for geometry optimization.\cite{Wang2016_GeometryOptimizationSimple} After optimal translation and rotation, we calculated the root-mean-square deviation (RMSD) as $\sqrt{\sum_{i=1}^{N_{\rm atom}}\|\mathbf{r}_i-\mathbf{r}_i^{\rm ref}\|^2/N_{\rm atom}}$. We retained the input atom order for e-Baker and allowed matching of equivalent atoms for A24 using the \texttt{rmsd}\cite{rmsd2020,Kabsch1976_SolutionBestRotation,Crouse2016_Implementing2DRectangular} Python package. We used ORCA~4.2.0 for the MGBL19 benchmark and ORCA~6.1.1 for the Rolipram single points and the guanine--cytosine calculations. For the latter, we used RIJCOSX and TightSCF for the B3LYP-D3BJ/def2-TZVP optimizations of the isolated bases and the pair, and RIJCOSX, TightSCF and TightPNO for the DLPNO-CCSD(T)/cc-pVDZ single points.

We computed gas-phase isotropic shieldings with the gauge-including atomic orbital (GIAO) method\cite{Wolinski1990} at the PBE0/def2-TZVP\cite{Adamo1999,Weigend2005_BalancedBasisSets} level using Gaussian~16, Revision~A.03. We referenced the chemical shifts to tetramethylsilane optimized at the PBE0/def2-TZVP level ($\sigma_{\mathrm{TMS}}=31.756$~ppm). To visualize the chemical shifts, we represented each proton by a Lorentzian line with a full width at half maximum of 0.044~ppm and omitted spin--spin splitting.

We used Aitomol, a molecular visualization tool, and Aitomosaic, a figure layout editor, in Aitomistic Lab (Neo Edition).\cite{AitomisticLabNeo} We rendered the molecular structures in Figures~\ref{fig:2}, \ref{fig:9}, \ref{fig:nearby_minima}, and~\ref{fig:drug20} as vector graphics with Aitomol and arranged the panels of Figures~\ref{fig:2} and~\ref{fig:9} with Aitomosaic. For Figure~\ref{fig:nearby_minima}, we combined the renderings with energy levels and geometric annotations using Matplotlib\cite{Hunter2007_Matplotlib} and PyMuPDF.\cite{PyMuPDF} We revised the manuscript in Aitomistic Lab and typeset it with \LaTeX{}.

\subsection{Declaration of generative AI use}

Y.-F.H. and J.H. used Kimi models. P.O.D. used the AI Dral Group, a collective of AI research agents, through Protomia\cite{Protomia} in Aitomistic Lab and OpenAI Codex; the agents used OpenAI models from the Astra and Sol families and DeepSeek to help check numerical results against the underlying data, develop and test plotting scripts, prepare figures, and revise and proofread the manuscript. The authors directed this work and take full responsibility for verifying the results and the final text.

\section{Results and Discussion}

\subsection{Benchmarks}

\subsubsection{e-Baker benchmark}
\label{sec:eBaker}
\begin{figure}[!htbp]
\centering
\includegraphics[width=0.97\textwidth]{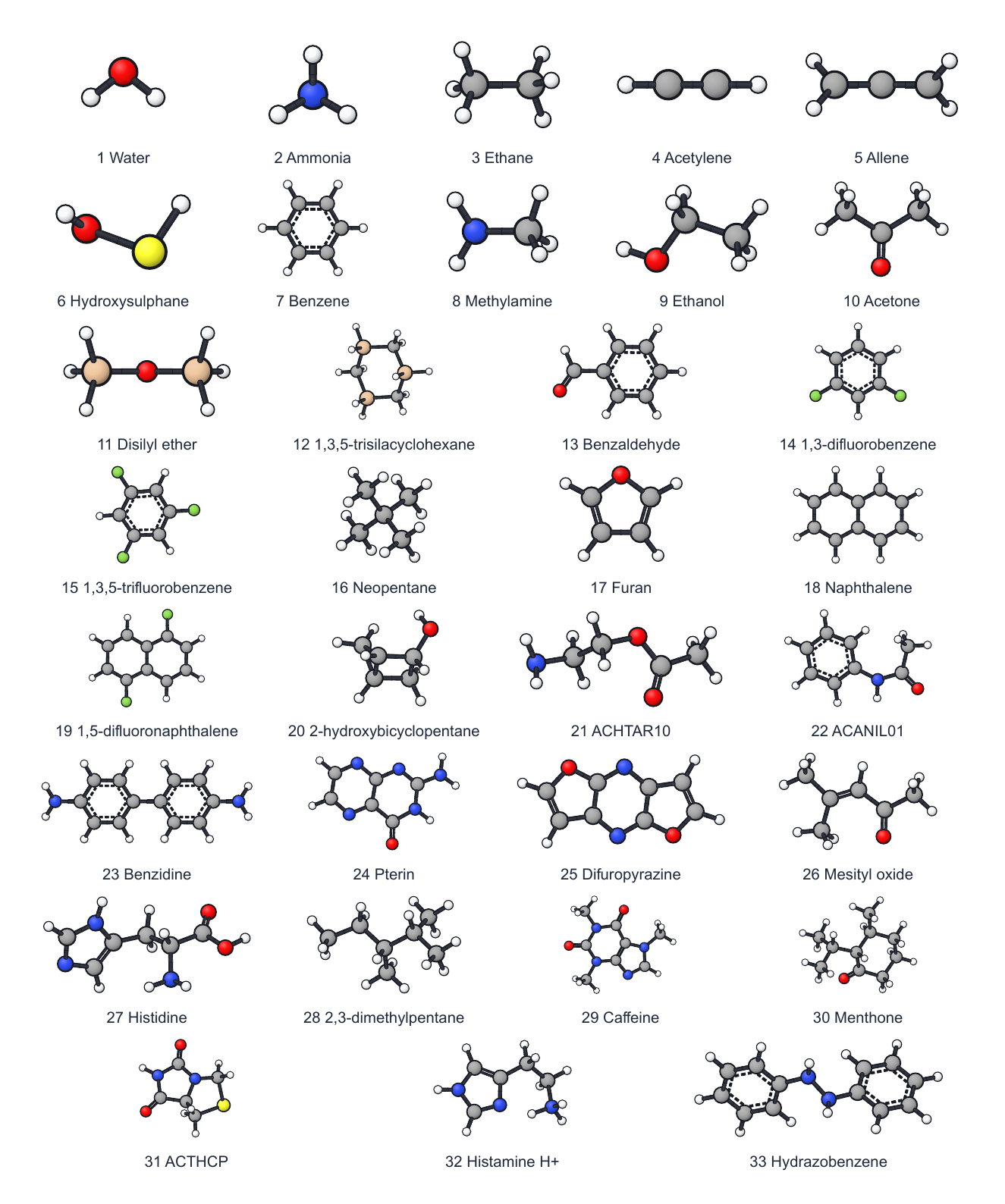}
\caption{Molecules in the e-Baker benchmark set.\cite{Baker1993_TechniquesGeometryOptimization} We rendered the structures with Aitomol and arranged the panels in Aitomosaic, both in Aitomistic Lab (Neo Edition).\cite{AitomisticLabNeo}}
\label{fig:2}
\end{figure}

We benchmark GOAL on the e-Baker dataset,\cite{Baker1993_TechniquesGeometryOptimization} which comprises 33 organic molecules with up to 29 atoms (Figure~\ref{fig:2}). For benchmark, we need to compare our implementation with a reference, i.e., with geometry optimization performed with analytical gradients of the target method, while GOAL itself will exclusively use energies from this target method. For comparison, we also perform optimizations with numerical gradients at the same level of theory. We therefore choose B3LYP/6-31G* as the target method due to its moderate computational cost and the availability of analytical gradients for direct comparison. As the cheap baseline method we use the established GFN2-xTB.\cite{Bannwarth2019_GFN2xTBAccurate} This combination is denoted as B3LYP/6-31G*$||$GFN2-xTB, where $||$ indicates the target$||$baseline pairing; we use this notation throughout the manuscript. For practical applications, other combinations will be needed, e.g., a combination of a cheap baseline (e.g., another semi-empirical or DFT method) with an expensive target lacking analytical gradients (e.g., DLPNO-CCSD(T)).

\begin{figure}[!htbp]
\centering
\captionsetup{font=small}
\includegraphics[width=0.9\textwidth,height=0.62\textheight,keepaspectratio]{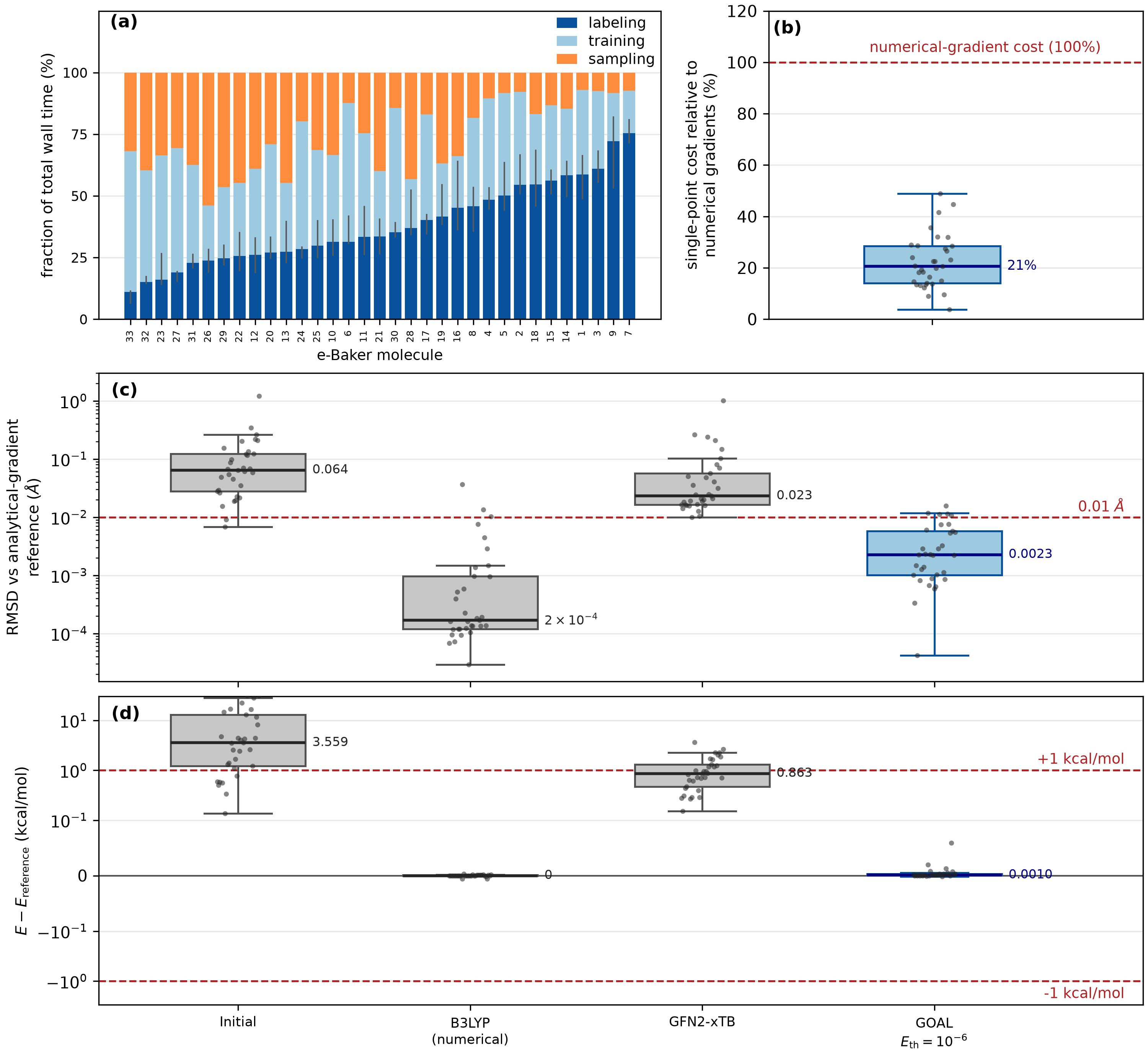}
\caption{GOAL versus numerical gradients on the e-Baker set (33 molecules; target method B3LYP/6-31G*$||$GFN2-xTB). Only the final GOAL structures are shown. (a)~Estimated wall time for the first stage of GOAL. For each molecule, we normalized the median times for labeling, training, and sampling over five independent runs by their sum. Bars are sorted by ascending labeling fraction, with whiskers spanning the minimum and maximum labeling fraction. (b)~Number of target single-point calculations relative to numerical-gradient optimization (100\% = numerical-gradient cost, estimated as (number of optimization steps)~$\times$~$(6N_{\text{atom}}+1)$). (c)~RMSD of the optimized geometries relative to the analytical-gradient reference (log scale). (d)~Energy difference relative to the reference optimized structure, with energies evaluated at the target level (symmetric-log with a linear threshold of 0.1~kcal/mol). Boxes span the interquartile range over the 33 molecules with the median marked; whiskers follow the 1.5$\times$IQR rule; dots are the individual molecules. Both steps of the protocol are shown in SI Figure~\ref{fig:ebaker_2step_full}; per-molecule values in Tables~\ref{tab:s1}--\ref{tab:s3}.}
\label{fig:3}
\end{figure}

Data efficiency is assessed by the number of single-point calculations (Figure~\ref{fig:3}b), while accuracy is evaluated via the RMSD (Figure~\ref{fig:3}c) and energy difference (Figure~\ref{fig:3}d) relative to structures optimized with analytical gradients. Note that the RMSDs and energy differences are plotted on logarithmic scales. Tables with detailed information are provided in the SI (Tables~\ref{tab:s1}--\ref{tab:s3}).

Gratifyingly, even though labeling with B3LYP/6-31G* is relatively fast (compared to typical high-cost target methods without analytical gradients such as DLPNO-CCSD(T)), the overhead added by model training and the active learning loop is of a comparable magnitude (medians of 66.5\% for training and sampling and 33.5\% for labeling of the estimated wall-clock time in the first stage of GOAL, Figure~\ref{fig:3}a and SI Figure~\ref{fig:wallclock}a). For more expensive target methods, labeling accounts for a larger fraction of the wall-clock time, and the overhead added by ML is negligible in typical applications. For simplicity, in the following we report the number of target single-point calculations as the main cost metric because it is independent of the target methods, which are also typically more expensive than B3LYP/6-31G* in the most expected use cases.

GOAL converged for all 33 molecules and required fewer target single-point evaluations than estimated for numerical gradients in every case (Figure~\ref{fig:3}b). For benzene, GOAL required 54 target energies (Figure~\ref{fig:1}e), fewer than the 73 estimated for a single numerical energy and gradient evaluation. Relative to the analytical-gradient geometries, the final GOAL geometries had a median RMSD of 0.0023~\AA{}. The RMSD was below 0.01~\AA{} for 28 of the 33 molecules and reached its maximum of 0.016~\AA{} for mesityl oxide (26). All energy differences were within 0.06~kcal/mol (Figure~\ref{fig:3}c,d). The RMSDs are comparable to those reported for an optimization algorithm based on machine learning models trained on both energies and gradients.\cite{Raggi2020_RestrictedVarianceMolecularGeometry} Geometry optimization with numerical gradients achieves the highest accuracy overall, although the RMSD for disilyl ether (11) reaches 0.036~\AA{} (Figure~\ref{fig:3}c).

\subsubsection{A24 noncovalent complexes}

\begin{figure}[!htbp]
\centering
\includegraphics[width=0.97\textwidth]{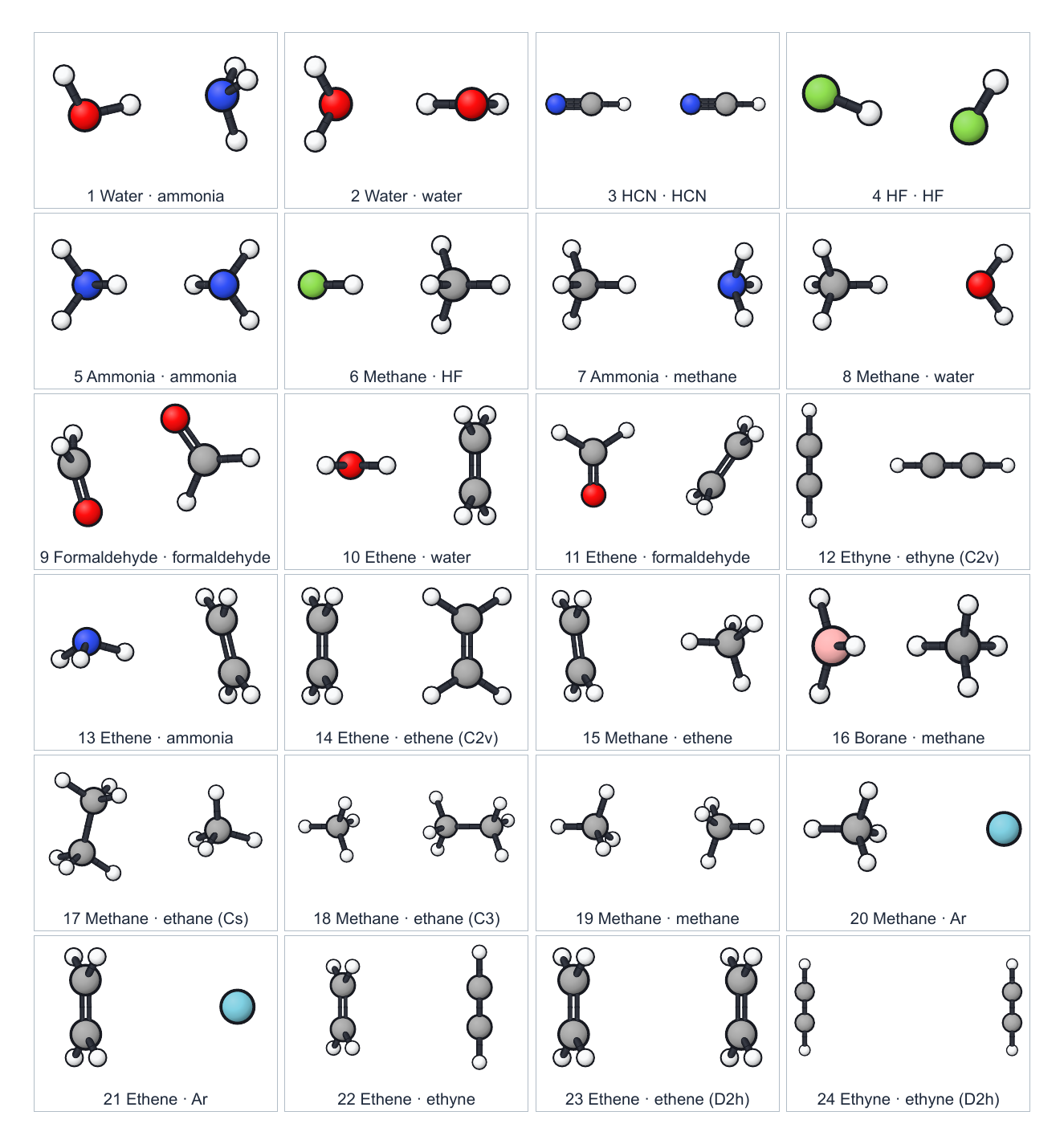}
\caption{Structures of the complexes in the A24 dataset. We rendered the structures with Aitomol and arranged the panels in Aitomosaic, both in Aitomistic Lab (Neo Edition).\cite{AitomisticLabNeo}}
\label{fig:9}
\end{figure}

\begin{figure}[!htbp]
\centering
\includegraphics[width=0.95\textwidth]{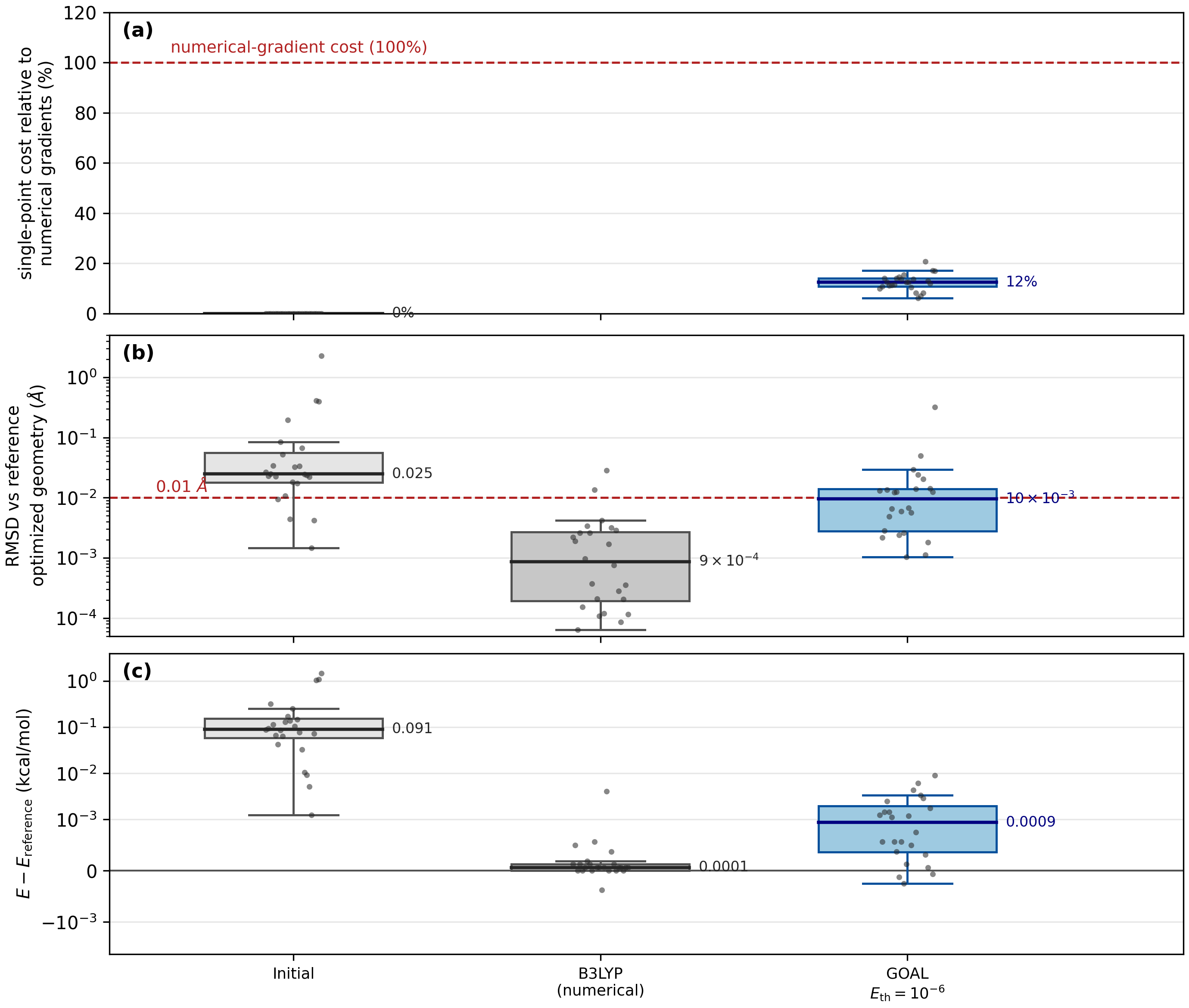}
\caption{A24 benchmark (B3LYP-D3BJ/def2-TZVP$||$GFN2-xTB) for the final GOAL structures (see SI Figure~\ref{fig:a24_full} for both steps), relative to the analytical-gradient reference structure: (a)~the number of target single-point calculations relative to that of numerical-gradient optimization, (b)~RMSD (log scale), and (c)~energy difference (symmetric-log scale). The Initial column shows the dataset starting structures.}
\label{fig:a24_frames}
\end{figure}

The A24 set of 24 noncovalent complexes\cite{Rezac2013_DescribingNoncovalentInteractions} (Figure~\ref{fig:9}) tests GOAL on shallow potential energy surfaces. At B3LYP-D3(BJ)/def2-TZVP$||$GFN2-xTB, GOAL used on average 12\% of the estimated target single-point evaluations for numerical-gradient optimization (Figure~\ref{fig:a24_frames}a and SI Tables~\ref{tab:s9}--\ref{tab:s11}). As for e-Baker, we compared the final GOAL geometries with those obtained by optimization with analytical gradients from the same starting geometries. The RMSDs were below 0.01~\AA{} for 12 of the 24 complexes, whereas the absolute energy differences were below 0.01~kcal/mol for all 24 complexes.

For weakly bound complexes, appreciable changes in the relative positions of the monomers can have little effect on the energy. For example, the ethyne dimer (24) had the largest RMSD (0.32~\AA{}). The distance between the midpoints of the two C$\equiv$C bonds was 7.41~\AA{} with GOAL and 8.03~\AA{} with analytical gradients, yet the GOAL structure was only 0.009~kcal/mol higher in energy. Reoptimization of the GOAL structure with analytical gradients changed its geometry by only 0.0004~\AA{} RMSD (SI Tables~\ref{tab:s12} and~\ref{tab:s13}). Starting from the same geometry, the two optimizations can also lead to different local minima, as we discuss in the section on stochastic geometry optimization (Figure~\ref{fig:nearby_minima}).

\subsubsection{Geometry optimization on MGBL19}

Having established the accuracy and efficiency of GOAL in the proof-of-concept benchmarks, we now assess its performance at more computationally demanding QM levels. We optimize the MGBL19 set of small molecules\cite{Zhao2006_NewLocalDensity} at DLPNO-CCSD(T)/cc-pVTZ$||$B3LYP-D3BJ/def2-TZVP and CCSD(T)/cc-pVTZ$||$B3LYP-D3BJ/def2-TZVP, and compare against optimization with numerical gradients at the respective target levels. Experimental bond lengths\cite{Hamprecht1998_DevelopmentAssessmentExchangeCorrelation} serve as an independent benchmark.

\begin{figure}[!htbp]
\centering
\includegraphics[width=1.0\textwidth]{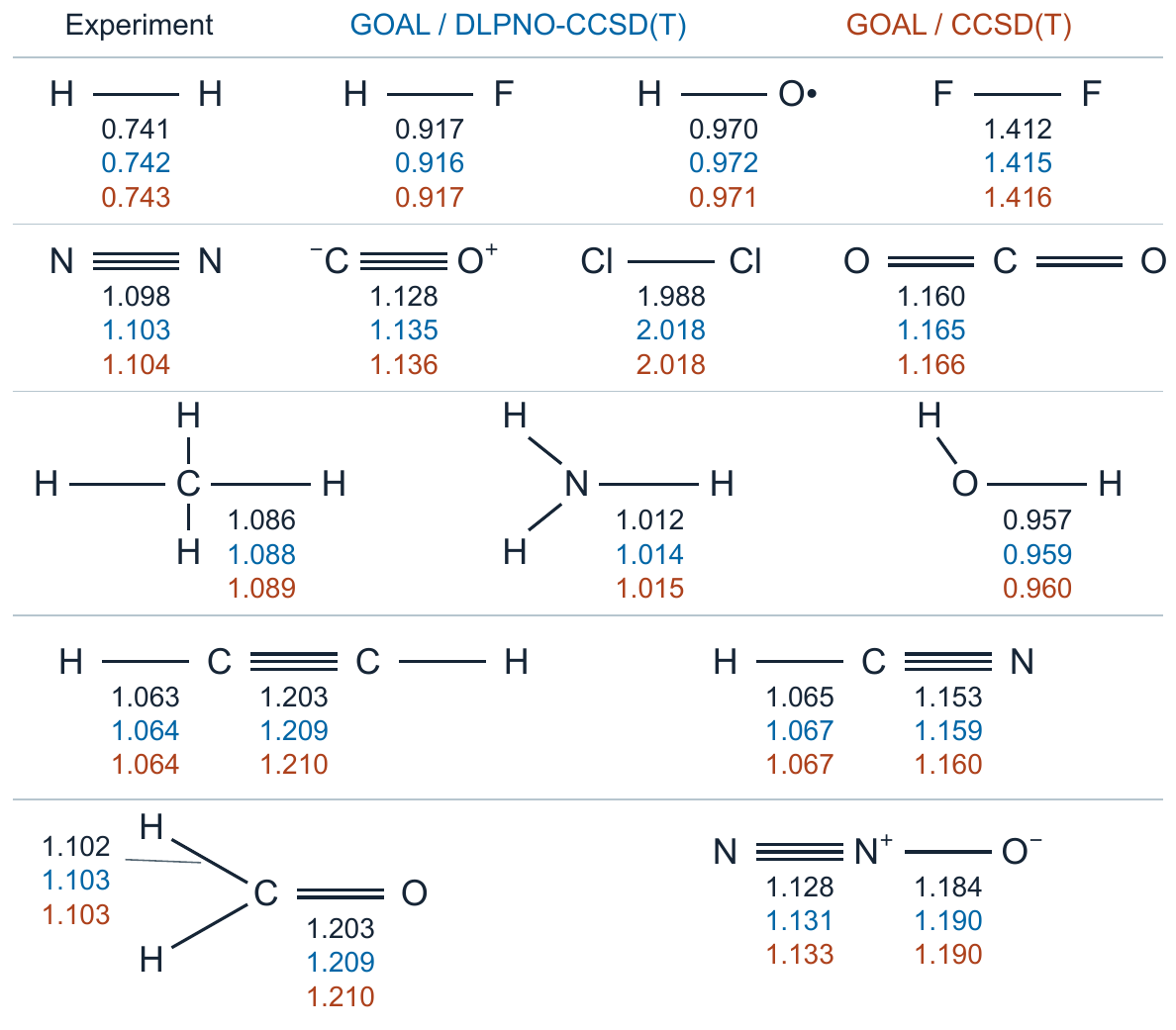}
\caption{Bond lengths (\AA) for the 15 molecules in MGBL19. The values beside each bond give, from top to bottom, the experimental length and the final GOAL results at DLPNO-CCSD(T)/cc-pVTZ and CCSD(T)/cc-pVTZ, both with a B3LYP-D3BJ/def2-TZVP baseline. Figure~\ref{fig:mgbl19_full} compares both steps with numerical-gradient optimizations.}
\label{fig:mgbl19}
\end{figure}

Figure~\ref{fig:mgbl19} compares the optimized bond lengths with experiment. For all 19 bonds, the final GOAL bond lengths differ by less than 0.002~\AA{} from those obtained with numerical gradients at the same level (Table~\ref{tab:1}). Only the Cl--Cl bond in Cl$_2$ deviates from experiment by more than 0.01~\AA{} at both target levels. This difference is due to the basis set choice: a larger basis set with the "tight"-d functions is needed to get the correct Cl--Cl bond length when the frozen-core approximation is used, which neglects core--valence correlation.\cite{Peterson2002_AccurateCorrelationConsistent,Hill2022_CorrelationConsistentBasis} The DLPNO-CCSD(T) bond lengths closely match those from canonical CCSD(T), confirming the reliability of both GOAL and the DLPNO approximation for geometry optimization of small molecules.

\subsection{Exploring nearby minima through stochastic geometry optimization}

A geometry optimization can converge to a local minimum other than the one we seek. For example, a torsion may relax in one direction even though rotation in the opposite direction would lead to a lower-energy conformer. Repeating a deterministic optimization with analytical gradients from the same initial geometry and with the same settings leads back to the same minimum. To explore another minimum, we typically change the starting geometry or try a different optimization algorithm.

GOAL allows us to explore the minima near the local structure by simply repeating the optimization several times with the same starting geometry and optimizer, because each run starts from a new initial set of randomly displaced geometries used for training the ML model. However, our settings were optimized to yield GOAL optimizations that are as reproducible as possible. In five independent runs of the first stage of the default protocol ($E_{\text{th}}=10^{-5}$~hartree), the RMSD from the analytical-gradient reference varied little for most molecules (median standard deviation across the 33 e-Baker molecules, 0.0017~\AA{}, SI Figure~\ref{fig:stability_spread}).

If it is desirable to explore minima nearby, we suggest influencing the path by varying the initial uncertainty threshold and switching to a three-step procedure starting with a very loose uncertainty threshold of $10^{-4}$~hartree followed by the standard sequence of refinements with normal $10^{-5}$~hartree and tight $10^{-6}$~hartree thresholds. A looser initial threshold lets the optimization proceed further on the surrogate PES before disagreement between the models triggers another target energy calculation, and the subsequent steps with tighter thresholds can refine the geometry, ultimately yielding a different (local) minimum. We refer to this procedure as three-step GOAL.

\begin{figure}[!htbp]
\centering
\includegraphics[width=0.92\textwidth]{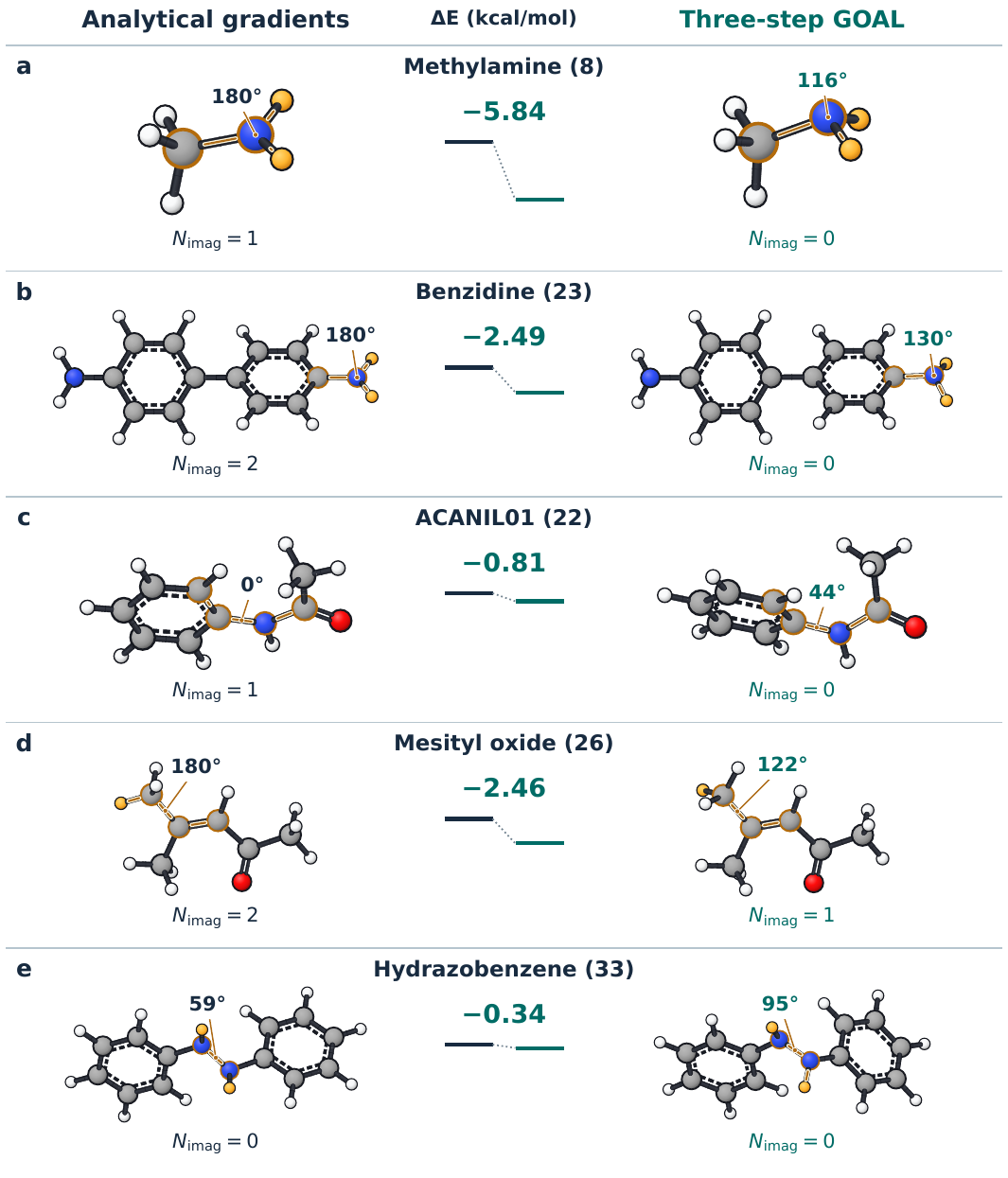}
\caption{Five lower-energy structures obtained with three-step GOAL from the same starting geometries as analytical-gradient BFGS. For each pair, $\Delta E=E_{\rm GOAL}-E_{\rm analytical}$, where $E_{\rm GOAL}$ is the B3LYP/6-31G* single-point energy at the final three-step GOAL geometry before DFT reoptimization and $E_{\rm analytical}$ is the B3LYP/6-31G* energy at the analytical-gradient endpoint. We counted imaginary frequencies ($N_{\rm imag}$) at the two geometries shown using the same DFT method. We rendered the structures with Aitomol.\cite{AitomisticLabNeo} Gold highlights selected H atoms. Angles are absolute dihedrals. In (a) and (b), the H--N--C--H improper dihedral is $180^\circ$ for a planar amino group.}
\label{fig:nearby_minima}
\end{figure}

Our benchmarks revealed a few cases where such stochastic exploration of nearby minima with three-step GOAL helped find new minima, including minima with lower energies than those obtained with the analytical gradients of the target method from the same initial structure and with the same BFGS optimizer. For Figure~\ref{fig:nearby_minima}, we performed a B3LYP/6-31G* single-point calculation at the final geometry from three-step GOAL, before any DFT reoptimization. We compared this energy with the B3LYP/6-31G* energy at the geometry obtained by analytical-gradient BFGS from the same starting structure. We used the subsequent DFT reoptimization to assess how closely GOAL approached a stationary point in the same basin (Tables~\ref{tab:s4} and~\ref{tab:s5}). Among 33 molecules, we found five cases where three-step GOAL produced a geometry at least 0.34~kcal/mol lower in energy than the geometry obtained by optimizing with the analytical gradients of the target method (Figure~\ref{fig:nearby_minima}); the largest energy increase was 0.021~kcal/mol.

{\clubpenalty=10000 For three molecules, the analytical-gradient optimization stopped at a saddle point, whereas three-step GOAL found a lower-energy structure with no imaginary frequencies (Figure~\ref{fig:nearby_minima}a--c). For methylamine the effect is strongest. The amino group remains planar in the analytical-gradient optimization, while three-step GOAL lowers the energy by 5.84~kcal/mol as the H--N--C--H improper dihedral decreases from $180^\circ$ to $116^\circ$. The gradient along the pyramidalization coordinate can vanish even though bending the group out of plane lowers the energy, while a small asymmetry in the GOAL PES can lift this restriction.\par}

In benzidine, both amino groups become pyramidal and the energy decreases by 2.49~kcal/mol (Figure~\ref{fig:nearby_minima}b). The H--N--C--H improper dihedral decreases from $180^\circ$ to $130^\circ$ in both amino groups. The angle between the phenyl ring planes remains close to $36^\circ$ in both structures. In acetanilide (ACANIL01), the amide group twists relative to the phenyl ring. The C--C--N--C dihedral angle changes from $0^\circ$ to $44^\circ$ and the energy decreases by 0.81~kcal/mol (Figure~\ref{fig:nearby_minima}c).

A lower energy alone does not establish that the optimization has reached a minimum. In mesityl oxide, rotation of a methyl group accompanies an energy decrease of 2.46~kcal/mol, but one of the two imaginary frequencies remains (Figure~\ref{fig:nearby_minima}d).

For hydrazobenzene, both structures are minima at B3LYP/6-31G* (Figure~\ref{fig:nearby_minima}e). The H--N--N--H dihedral angle changes from $59^\circ$ to $95^\circ$, and the minimum found by three-step GOAL lies 0.34~kcal/mol below the analytical-gradient minimum. Thus, three-step GOAL can find another minimum near the starting geometry. Finding the global minimum still requires exploring other starting geometries or performing a conformer search.

\subsection{Applications at the DLPNO-CCSD(T) level}

\subsubsection{Reaction and conformer energetics}

Here we demonstrate the use of GOAL to perform DLPNO-CCSD(T)-level optimizations for larger systems and applications of practical interest. Typically, such optimizations are prohibitively expensive because they require numerical gradients. A common alternative is to perform DLPNO-CCSD(T) single-point calculations on DFT-optimized geometries. GOAL gives us an opportunity to see how strongly the level of theory used for geometry optimization influences the energetics. We use GFN2-xTB as the baseline throughout these applications.

\begin{figure}[!htbp]
\centering
\includegraphics[width=0.88\textwidth]{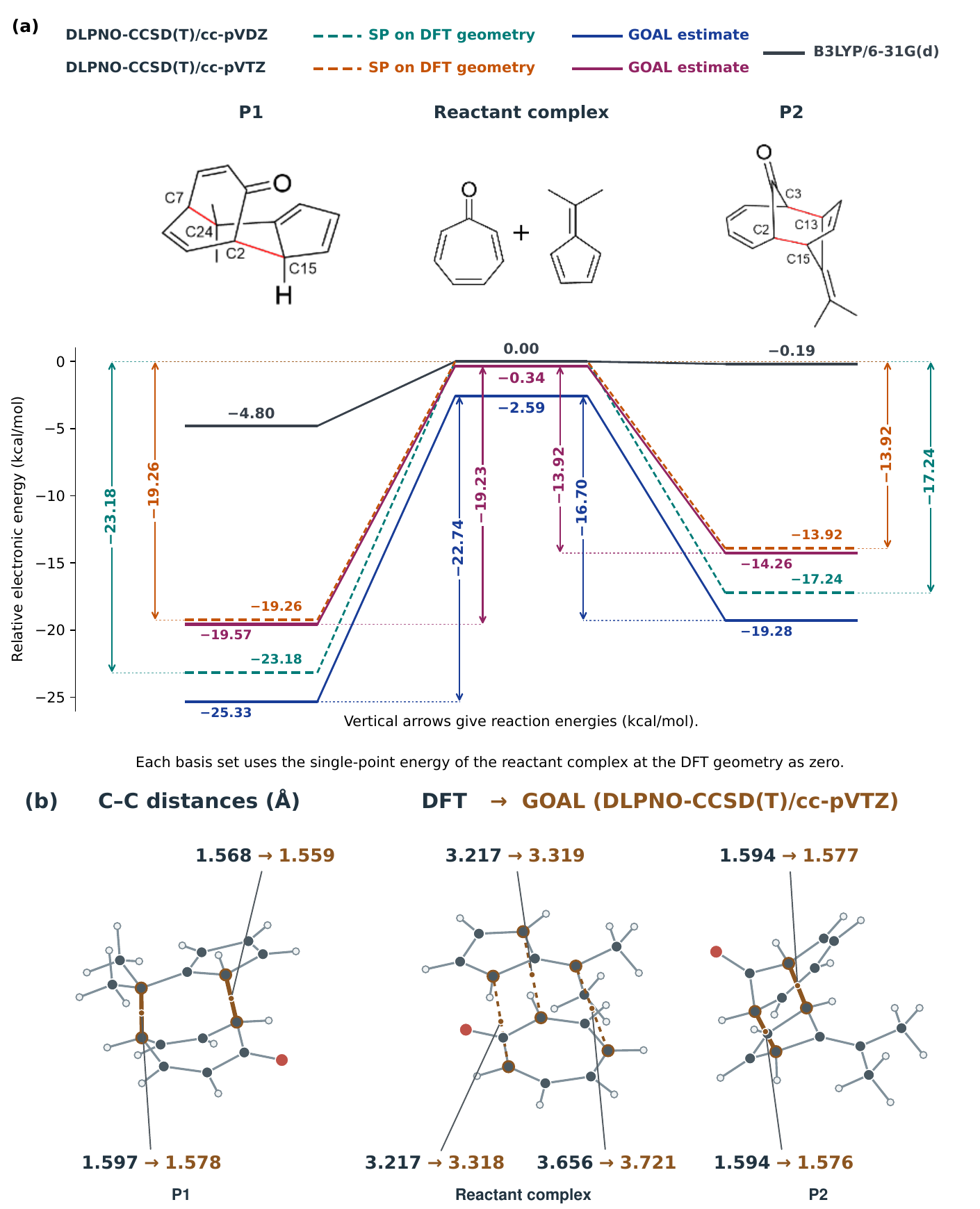}
\caption{Cycloaddition of tropone with 6,6-dimethylfulvene:\cite{Yu2017_PeriselectivityAmbimodalCycloadditions} (a) Electronic energies relative to the reactant complex at the B3LYP/6-31G(d) geometry for each basis set. Dashed lines show DLPNO-CCSD(T) single points (SP) on the DFT geometries and solid lines show GOAL estimates at the optimized geometries. Vertical arrows give the reaction energies. Gray denotes B3LYP/6-31G(d). (b) Selected C$\cdots$C contacts in the reactant complex (dashed) and newly formed C--C bonds in the products (solid). Each pair gives the distance in the B3LYP/6-31G(d) structure followed by that in the GOAL structure shown (DLPNO-CCSD(T)/cc-pVTZ$||$GFN2-xTB).}
\label{fig:da_reaction}
\end{figure}

One of our applications is the cycloaddition of tropone with 6,6-dimethylfulvene,\cite{Yu2017_PeriselectivityAmbimodalCycloadditions} where we compare DLPNO-CCSD(T) single points on B3LYP/6-31G(d) geometries with energetics obtained from the GOAL-enabled optimization at the DLPNO-CCSD(T) level directly (Figure~\ref{fig:da_reaction}). The geometries are remarkably close to each other at both DFT and DLPNO-CCSD(T) levels, but the individual energies still decrease substantially by 2.04--2.59~kcal/mol with cc-pVDZ and 0.32--0.34~kcal/mol with cc-pVTZ (Figure~\ref{fig:da_showcase}). Nevertheless, these changes largely cancel in the reaction energies, which change by at most 0.54 and 0.024~kcal/mol, respectively. Similar error cancellation has been observed when varying the basis set used for DFT geometry optimization.\cite{Wang2023_GeometryBasis}

\begin{figure}[!htbp]
\centering
\includegraphics[width=1.0\textwidth]{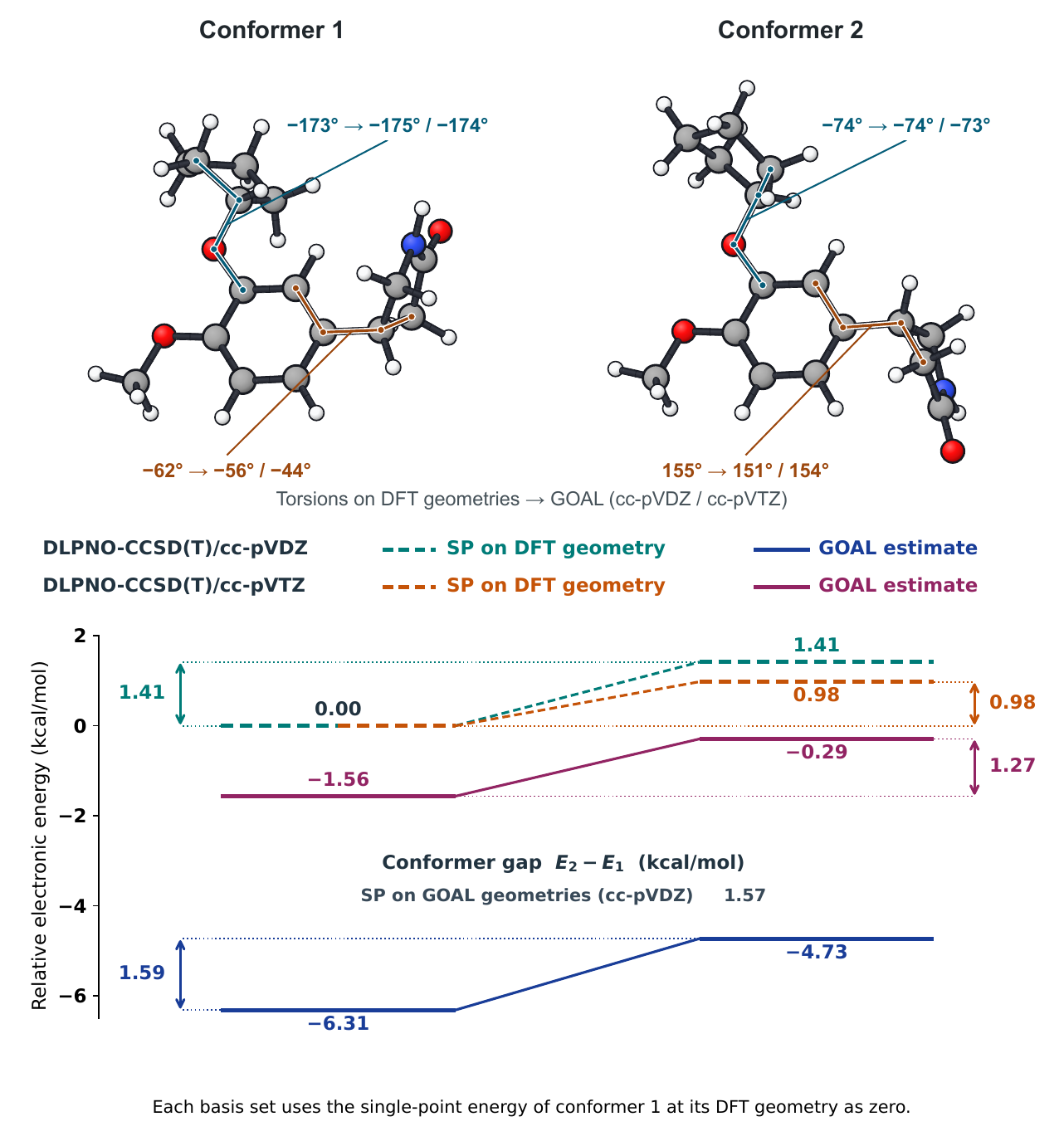}
\caption{Rolipram conformers (molecule 13 of Drug20\cite{Kong2025_DiscriminatingConformersDruglike}). The highlighted dihedral angles are given for the PBE0-D3BJ/def2-TZVPP structures shown and after GOAL optimization at DLPNO-CCSD(T)/cc-pVDZ and cc-pVTZ with a GFN2-xTB baseline. For each basis set, the zero of energy is the DLPNO-CCSD(T) single-point energy of conformer~1 at its DFT geometry. Vertical arrows show the gas-phase energy gap $E_2-E_1$ for single points on DFT geometries (dashed profiles) and GOAL estimates (solid profiles). We also evaluated the gap by direct cc-pVDZ single points on the GOAL geometries.}
\label{fig:drug20}
\end{figure}

For two conformers of Rolipram (41 atoms), we start from PBE0-D3BJ/def2-TZVPP geometries optimized with the conductor-like polarizable continuum model (CPCM, dielectric constant 80).\cite{Kong2025_DiscriminatingConformersDruglike} With cc-pVTZ, the dihedral angle about the bond linking the phenyl and lactam rings changes by $18^\circ$ in conformer 1 and by less than $1^\circ$ in conformer 2 (Figure~\ref{fig:drug20}). Yet the predicted gas-phase energy gap changes by less than 0.3~kcal/mol with either basis set. Direct DLPNO-CCSD(T)/cc-pVDZ single points on both sets of geometries confirm a small change ($+0.15$~kcal/mol).

\FloatBarrier
\subsubsection{Proton NMR chemical shifts upon base pairing and stacking}

Even small changes in hydrogen-bond lengths can appreciably affect $^1$H NMR chemical shifts. For example, the amino protons of guanosine and cytidine shift downfield upon pairing in dimethyl sulfoxide,\cite{Newmark1968} and calculations on the Watson--Crick G--C pair show that the shielding of the nuclei involved in hydrogen bonding depends strongly on the hydrogen-bond lengths.\cite{Giessner1984} Here, we compare B3LYP-D3(BJ)/def2-TZVP and DLPNO-CCSD(T)/cc-pVDZ$||$GFN2-xTB GOAL geometries for guanine (G), cytosine (C), the G--C pair and the GCGC tetramer.

For each proton, we calculated the change in chemical shift upon pairing as $\Delta\delta=\delta_{\mathrm{pair}}-\delta_{\mathrm{isolated\ base}}$ using independently optimized geometries of the pair and the isolated base at each level.

\begin{figure}[!htbp]
\centering
\makebox[0.06\textwidth][l]{\textbf{(a)}}\raisebox{\dimexpr-\height+1.5ex\relax}{\includegraphics[width=0.82\textwidth,trim=0 21bp 0 21bp,clip]{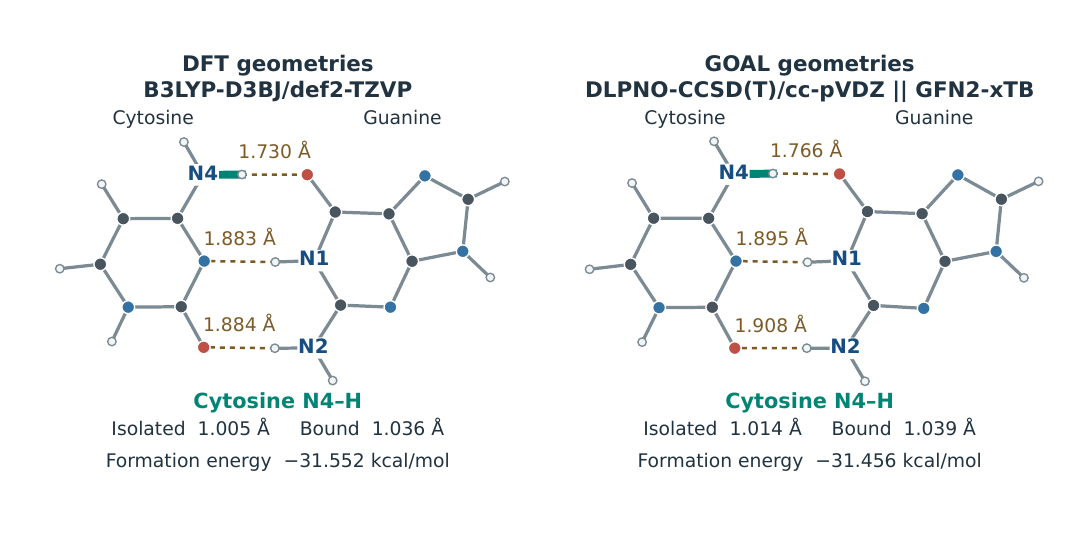}}
\par\smallskip
\makebox[0.06\textwidth][l]{\textbf{(b)}}\raisebox{\dimexpr-\height+1.5ex\relax}{\includegraphics[width=0.89\textwidth]{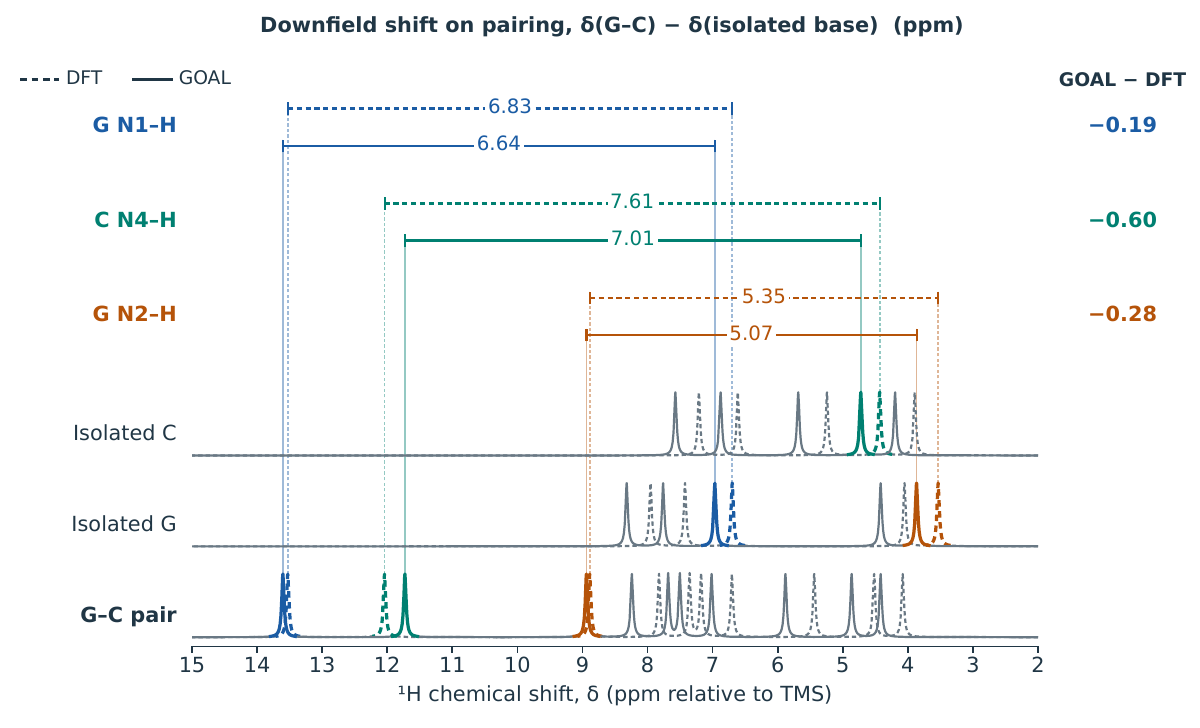}}
\par\smallskip
\makebox[0.06\textwidth][l]{\textbf{(c)}}\raisebox{\dimexpr-\height+1.5ex\relax}{\includegraphics[width=0.80\textwidth]{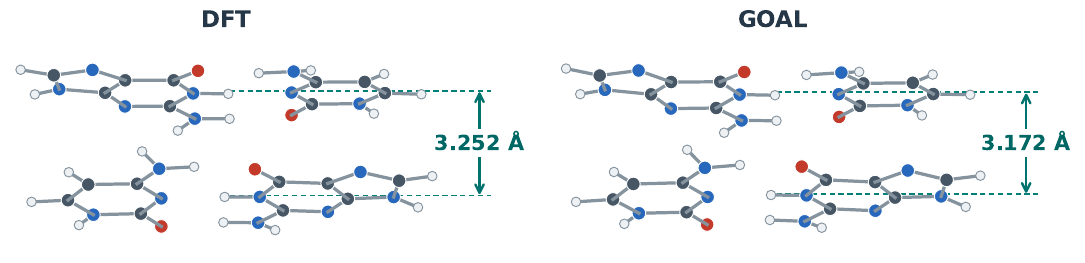}}
\caption{Guanine--cytosine systems. (a)~H$\cdots$acceptor distances and DLPNO-CCSD(T)/cc-pVDZ single-point formation energies. (b)~Gas-phase GIAO-PBE0/def2-TZVP $^1$H NMR spectra relative to tetramethylsilane at DFT (dashed) and GOAL (solid) geometries. Horizontal bars show the downfield shifts upon pairing. The right column gives $\Delta\delta_{\mathrm{GOAL}}-\Delta\delta_{\mathrm{DFT}}$ in ppm. (c)~GCGC tetramer. The interlayer distance is the projection of the heavy-atom centroid separation onto the mean normal to the least-squares planes fitted to the heavy atoms of each layer. SI Figure~\ref{fig:gc_energy} gives the formation energies of the pair and tetramer.}
\label{fig:gcgc_combined}
\end{figure}

At the DFT level, G--C pairing elongates the cytosine N4--H bond from 1.005 to 1.036~\AA{} (Figure~\ref{fig:gcgc_combined}a). The calculated chemical shift of this proton increases from 4.43 to 12.04~ppm at the DFT geometries and from 4.72 to 11.73~ppm at the GOAL geometries (Figure~\ref{fig:gcgc_combined}b). Thus, the downfield shift upon pairing decreases from 7.61 to 7.01~ppm. This decrease of 0.60~ppm accompanies an increase in the H$\cdots$O distance from 1.730 to 1.766~\AA{} (Figure~\ref{fig:gcgc_combined}a). For the guanine N1--H and N2--H protons involved in hydrogen bonding, $\Delta\delta$ decreases by 0.19 and 0.28~ppm, respectively, whereas it changes by at most 0.051~ppm for the remaining seven protons.

We then stacked two G--C pairs to form the 58-atom GCGC tetramer (Figure~\ref{fig:gcgc_combined}c). To isolate the effect of the second pair, we calculated the chemical shifts of each pair separately at its geometry in the tetramer. The presence of the other pair shifts the hydrogen-bonded cytosine N4--H resonance upfield by 0.38--0.39~ppm in both layers. Although the interlayer distance decreases from 3.252~\AA{} at the DFT geometry to 3.172~\AA{} with GOAL, the calculated stacking shifts differ by less than 0.05~ppm for all 20 protons.

\subsection{AI Agent for GOAL}

\begin{figure}[!htbp]
\centering
\resizebox{\textwidth}{!}{\begin{tikzpicture}[x=1cm,y=1cm,font=\sffamily\small]
\definecolor{ink}{HTML}{193D60}
\definecolor{teal}{HTML}{006F6B}
\fill[ink!6,rounded corners=5pt] (1.15,0) rectangle (13,-2.88);
\node[anchor=west,text=ink] at (1.47,-.39) {\bfseries User};
\node[anchor=east,text=ink] at (12.66,-.39) {\texttt{HOSH.xyz}};
\node[anchor=north west,text width=10.98cm,align=left] at (1.47,-.65) {Optimize the attached hydroxysulfane molecule using GOAL at B3LYP/6-31G* with GFN2-xTB as the baseline. Report the final energy, bond lengths and dihedral angle.};
\fill[teal!6,rounded corners=5pt] (0,-3.12) rectangle (11.85,-7.12);
\node[anchor=west,text=teal] at (.31,-3.54) {\bfseries Protomia};
\node[anchor=north west,inner sep=0pt] at (.46,-3.98) {\begin{tabular}{@{}ll@{}}
Final energy & $-474.5687545$ hartree\\[3pt]
O--H & 0.972~\AA{}\\[3pt]
S--O & 1.696~\AA{}\\[3pt]
S--H & 1.361~\AA{}\\[3pt]
H--O--S--H & $-93.78^\circ$
\end{tabular}};
\coordinate (a0) at (10.2082,-5.1500);
\coordinate (a1) at (8.4918,-5.1500);
\coordinate (a2) at (9.9333,-6.2771);
\coordinate (a3) at (7.8718,-4.3660);
\draw[line width=5pt,gray!65] (a3)--(a1)--(a0)--(a2);
\shade[ball color=red!85!black] (a1) circle (.43);
\shade[ball color=yellow!85!orange] (a0) circle (.54);
\foreach \i in {2,3}{\shade[ball color=white,draw=gray!45] (a\i) circle (.27);}
\end{tikzpicture}}
\caption{User request and abridged response from Protomia for the two-step GOAL optimization of hydroxysulfane. The structure shows the optimized geometry. The energy is the B3LYP/6-31G* single-point energy at this geometry.}
\label{fig:14}
\end{figure}
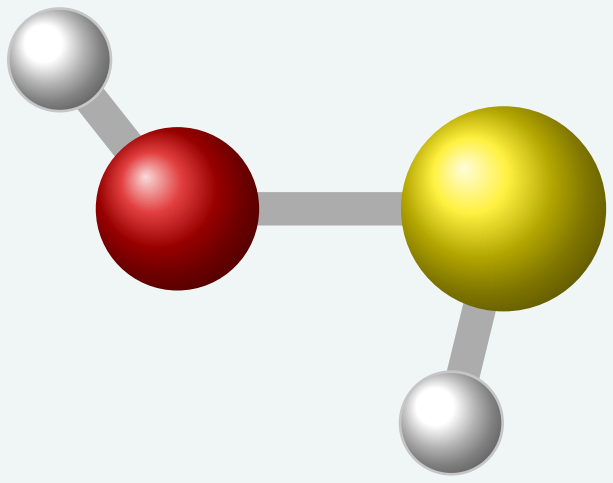

We packaged the two-step GOAL scripts used for the e-Baker benchmark as a skill for AI agents following the format of the MLatom Skills collection.\cite{MLatomSkills} The scripts use the active learning module of MLatom.\cite{Dral2013_MLatomPackageAtomistic,Dral2024_MLatom3Platform} We supplied Protomia,\cite{Protomia} the successor to Aitomia,\cite{Aitomia} with an XYZ file and a natural language request in Aitomistic Lab (Neo Edition).\cite{AitomisticLabNeo} Protomia selected the GOAL skill, identified the three bonds and the H--O--S--H dihedral angle in hydroxysulfane, and submitted the optimization to Slurm (Figure~\ref{fig:14}).

\section{Conclusions and Outlook}

We have presented GOAL, an active delta-learning algorithm that enables geometry optimization for electronic structure methods lacking analytical energy gradients. By training a delta-learning ML model on the energy difference between a cheap baseline and the expensive target method, and using physics-informed active learning for data-efficient sampling, GOAL provides surrogate gradients at a fraction of the cost of numerical differentiation.

Benchmarks on the e-Baker dataset (33 organic molecules) and A24 (24 noncovalent complexes) demonstrate that GOAL achieves accuracy comparable to optimization with analytical gradients while requiring fewer target single-point calculations than estimated for numerical differentiation in every case. Stochastic sampling also lets GOAL explore nearby minima. Adding an initial optimization step with a looser uncertainty threshold helped locate lower-energy minima in cases where optimization with analytical gradients from the same starting geometry stopped at a saddle point.

Application to small molecules at the DLPNO-CCSD(T) and CCSD(T) levels confirms that GOAL reproduces numerical-gradient results with comparable accuracy, validating its practical utility for methods where analytical gradients are genuinely unavailable. For the systems studied here, the changes in the individual energies largely cancel in the reaction energies, the Rolipram conformer energy gap and the G--C pair formation energy. These results are consistent with earlier thermochemical benchmarks in which CCSD(T) single points on B3LYP geometries closely reproduced the energies obtained with CCSD(T) geometries.\cite{Martin1999_W1W2,Karton2021_EquilibriumStructures}

The G--C pair illustrates why the choice of geometry also depends on the property of interest. Although the formation energy changes little, the calculated downfield shifts upon pairing decrease by 0.19--0.60~ppm for the three hydrogen-bonded protons. Agreement in relative energies alone therefore gives little guidance on whether a geometry is adequate for predicting local spectroscopic properties.

To reduce the human effort required for calculation setup and analysis, we have also integrated GOAL into an agent skill. The GOAL skill allows coding agents to autonomously prepare input files, run optimizations, and analyze results, further enhancing the accessibility of the method.

Although the present work focuses on ground-state geometry optimization, the GOAL algorithm is, in principle, extensible to excited-state optimization. Future work will extend the algorithm to locate transition states.

\section{Associated Content}

\subsection{Data and Software Availability Statement}

The GOAL scripts, molecular geometries, benchmark results, and analysis scripts are available under the MIT license at \url{https://github.com/Yi-Fan-Hou/goal2026}. The GOAL scripts use the active learning module of MLatom.\cite{Dral2013_MLatomPackageAtomistic,Dral2024_MLatom3Platform} The GOAL skill used with MLatom~3.28.0 in Figure~\ref{fig:14} is available in the MLatom Skills collection\cite{MLatomSkills} at \url{https://github.com/dralgroup/mlatom-skills}. Both MLatom and the MLatom Skills collection are distributed under the Apache License 2.0.

\subsection{Supporting Information}

Additional e-Baker benchmarks and re-active learning results, A24 results with standard and very tight convergence criteria, MGBL19 bond lengths, structural overlays for the pericyclic reaction, and formation energies of guanine--cytosine complexes (PDF)

\section{Author Contributions}

Y.-F.H. conceived the project and implemented the GOAL algorithm. Y.-F.H. and J.H. performed calculations, prepared figures, and wrote the initial draft. P.O.D. provided scientific supervision, discussed the methods and results, prepared figures, and revised the manuscript. Y.-F.H. and J.H. also discussed the results and revised the manuscript.

\begin{acknowledgement}
P.O.D. acknowledges funding from the National Natural Science Foundation of China through the International Senior Scientists (Project No.\ W2531013) and Outstanding Youth Scholars (Overseas, 2021) projects and from New Generation Artificial Intelligence-National Science and Technology Major Project 2026ZD0128501. We acknowledge Polish high-performance computing infrastructure PLGrid for awarding this project access to the LUMI supercomputer, owned by the EuroHPC Joint Undertaking, hosted by CSC (Finland) and the LUMI consortium through PLL/2026/10/019484. This work was supported by the PIAST-AI Factory project - PIAST AIF, co-financed by the EuroHPC Joint Undertaking through the European Union's Digital Europe Programme, and by Poland as the Participating Country, under Grant Agreement No. 101250730. Views and opinions expressed are however those of the author(s) only and do not necessarily reflect those of the European Union, EuroHPC Joint Undertaking or Poland. Neither the European Union, the EuroHPC Joint Undertaking nor Poland can be held responsible for them.

We used generative AI tools to check numerical results, develop and test plotting scripts, prepare figures, and revise and proofread the manuscript, as detailed in the Methods.
\end{acknowledgement}

\bibliography{goal}
\clearpage

\begingroup
\startsireferences{goal}
\setcounter{page}{1}\renewcommand{\thepage}{S\arabic{page}}
\setcounter{table}{0}\renewcommand{\thetable}{S\arabic{table}}
\setcounter{figure}{0}\renewcommand{\thefigure}{S\arabic{figure}}
\setcounter{equation}{0}\renewcommand{\theequation}{S\arabic{equation}}
\renewcommand{\theHtable}{S\arabic{table}}
\renewcommand{\theHfigure}{S\arabic{figure}}
\renewcommand{\theHequation}{S\arabic{equation}}

\phantomsection\pdfbookmark[1]{Supporting Information}{si.titlepage}
\begin{center}
  {\Large Supporting Information for}\\[8pt]
  {\Large\bfseries GOAL: Enabling Geometry Optimization for Methods Lacking Analytical Gradients via Active Delta-Learning}\\[14pt]
  Yi-Fan Hou,\textsuperscript{1,*} Jinming Hu,\textsuperscript{1}
  and Pavlo O. Dral\textsuperscript{1,2,3,4,*}
\end{center}

\vspace{0.6em}
{\small\itshape
\noindent\textsuperscript{1}State Key Laboratory of Physical Chemistry of Solid Surfaces, Department of Chemistry, College of Chemistry and Chemical Engineering, and Fujian Provincial Key Laboratory of Theoretical and Computational Chemistry, Xiamen University, Xiamen 361005, China.

\noindent\textsuperscript{2}Institute of Physics, Faculty of Physics, Astronomy, and Informatics, Nicolaus Copernicus University in Torun, ul. Grudziadzka 5, 87-100 Torun, Poland.

\noindent\textsuperscript{3}Institute of Advanced Studies, Nicolaus Copernicus University in Torun, ul. Wilenska 4, 87-100 Torun, Poland.

\noindent\textsuperscript{4}Aitomistic, Shenzhen 518000, China.
\par}

\vspace{0.6em}
\noindent\textsuperscript{*}\,E-Mail:
\href{mailto:yfhou2000@stu.xmu.edu.cn}{yfhou2000@stu.xmu.edu.cn},
\href{mailto:dral@xmu.edu.cn}{dral@xmu.edu.cn}

\vspace{1.4em}
\printsicontents
\clearpage

\sisection{e-Baker benchmark}

Figure~\ref{fig:all_thresholds} compares the threshold strategies for e-Baker. Across the 33 molecules, the median number of target single-point calculations relative to the numerical-gradient estimate was 19\% for the three-step protocol and 21\% for the two-step protocol. For methylamine and mesityl oxide, however, the three-step protocol exceeded the numerical-gradient estimate, raising the mean relative cost to 30\% compared with 22\% for the two-step protocol.

\begin{table}[!htbp]
\centering
\footnotesize
\setlength{\tabcolsep}{3.5pt}
\caption{Number of single-point calculations for geometry optimization using numerical gradients or GOAL with various threshold strategies for the e-Baker benchmark set. Numerical-gradient cost is estimated as (number of optimization steps)~$\times$~$(6N_{\text{atom}}+1)$. Each GOAL column is labeled by the sequence of energy thresholds ($E_{\text{th}}$, in hartree) used to reach the structure: single-step runs ($10^{-4}$, $10^{-5}$, $10^{-6}$), the three-step protocol ($10^{-4}$, $10^{-4}\to10^{-5}$, $10^{-4}\to10^{-5}\to10^{-6}$), and the default two-step protocol of the main text ($10^{-5}$ for GOAL step 1 and $10^{-5}\to10^{-6}$ for GOAL step 2). Single-point counts for restarted runs are cumulative over all preceding steps. The analytical and numerical gradients are calculated with B3LYP/6-31G*, and the GOAL uses B3LYP/6-31G*||GFN2-xTB. The GOAL columns count only new GOAL energies and exclude the initial guess; the default two-step protocol therefore counts 53 energies for benzene.}
\label{tab:s1}
\resizebox{\textwidth}{!}{%
\begin{filecontents*}{generated/ebaker_sp_counts.csv}
molecule_index,molecule,n_atoms,b3lyp_numerical,al1,al2,al3,al4,al5,al6
1,1,3,76,20,21,21,20,25,22
2,2,4,100,20,22,28,22,27,24
3,3,8,245,24,28,36,28,31,36
4,4,4,125,20,23,27,21,25,26
5,5,7,215,23,26,45,25,34,29
6,6,4,150,26,36,44,32,36,43
7,7,12,292,36,40,56,40,54,53
8,8,7,258,23,24,36,29,442,34
9,9,9,275,28,31,67,33,53,53
10,10,10,366,47,51,103,48,75,67
11,11,9,550,34,52,70,60,86,67
12,12,18,1199,61,108,1716,88,168,161
13,13,14,850,53,83,201,63,83,119
14,14,12,584,41,48,95,43,63,52
15,15,12,365,38,48,101,47,59,60
16,16,17,412,52,61,117,66,248,147
17,17,9,385,30,41,77,39,47,53
18,18,18,872,57,69,231,64,134,197
19,19,18,981,60,71,222,68,217,221
20,20,14,765,45,105,270,85,108,152
21,21,16,873,52,76,242,63,110,280
22,22,19,1150,70,92,445,182,624,478
23,23,26,2041,87,210,676,318,1016,997
24,24,17,1133,77,124,362,101,149,169
25,25,16,873,67,99,307,75,152,180
26,26,17,927,92,70,303,111,1067,89
27,27,20,3025,101,205,846,139,561,829
28,28,23,3058,70,84,412,90,348,813
29,29,24,1450,107,148,775,142,617,462
30,30,29,4025,104,144,1010,105,1420,149
31,31,16,1746,66,149,494,88,417,404
32,32,18,2071,82,221,739,112,351,590
33,33,26,3768,151,544,2434,292,1019,1687
\end{filecontents*}
\csvreader[
  head to column names,
  tabular={*{9}{c}},
  table head={\toprule\multicolumn{9}{c}{Number of single-point calculations}\\\midrule \makecell{Molecule\\index} & N$_{\text{atoms}}$ & \makecell{B3LYP\\(numerical)} & \makecell{GOAL\\($E_{\text{th}}=10^{-4}$)} & \makecell{GOAL\\($10^{-4}\to10^{-5}$)} & \makecell{GOAL\\($10^{-4}\to10^{-5}$\\$\to10^{-6}$)} & \makecell{GOAL\\($E_{\text{th}}=10^{-5}$)} & \makecell{GOAL\\($10^{-5}\to10^{-6}$)} & \makecell{GOAL\\($E_{\text{th}}=10^{-6}$)} \\\midrule},
  late after line=\\,
  late after last line=\\\bottomrule
]{generated/ebaker_sp_counts.csv}{}{\csvcoli & \csvcoliii & \csvcoliv & \csvcolv & \csvcolviii & \csvcolix & \csvcolvi & \csvcolx & \csvcolvii}%
}%
\end{table}

\begin{table}[!htbp]
\centering
\footnotesize
\setlength{\tabcolsep}{1.5pt}
\caption{RMSD of optimized geometries relative to the analytical-gradient reference geometries for the e-Baker benchmark set, in Angstrom. The analytical and numerical gradients are calculated with B3LYP/6-31G*, and the GOAL uses B3LYP/6-31G*||GFN2-xTB.}
\label{tab:s2}
\resizebox{\textwidth}{!}{%
\begin{filecontents*}{generated/ebaker_rmsd.csv}
molecule_index,molecule,n_atoms,initial,b3lyp_numerical,gfn2xtb,al1,al2,al3,al4,al5,al6
1,1,3,0.027906,0.000068,0.016464,0.000942,0.002920,0.000453,0.001168,0.000070,0.001005
2,2,4,0.029097,0.000161,0.014185,0.003593,0.001088,0.000410,0.001413,0.000266,0.000336
3,3,8,0.026201,0.000095,0.018189,0.001991,0.002295,0.001034,0.002897,0.002661,0.001479
4,4,4,0.048894,0.000117,0.016399,0.000555,0.000046,0.000157,0.000695,0.000042,0.000042
5,5,7,0.015373,0.000072,0.015897,0.000705,0.005088,0.001434,0.000437,0.000720,0.002269
6,6,4,0.154276,0.000395,0.050646,0.020704,0.007488,0.000995,0.004196,0.002491,0.000822
7,7,12,0.006780,0.000515,0.015656,0.010228,0.001415,0.000649,0.000967,0.001105,0.001275
8,8,7,0.009057,0.000119,0.019057,0.004256,0.002934,0.000654,0.004342,0.249051,0.002878
9,9,9,0.067477,0.000119,0.009969,0.007043,0.004574,0.000645,0.005476,0.002315,0.001390
10,10,10,0.054257,0.000094,0.035387,0.059469,0.002707,0.002128,0.059571,0.059666,0.002319
11,11,9,0.086316,0.036397,0.260381,0.109547,0.006153,0.012820,0.093902,0.057696,0.006067
12,12,18,0.098591,0.000584,0.024145,0.078357,0.015665,0.019113,0.022115,0.009324,0.011828
13,13,14,0.044965,0.000224,0.016684,0.004994,0.002369,0.000950,0.002478,0.002896,0.000674
14,14,12,0.018654,0.000123,0.012666,0.002130,0.002236,0.000789,0.002118,0.000441,0.002293
15,15,12,0.019232,0.000161,0.010419,0.003983,0.002192,0.000554,0.001758,0.000892,0.000875
16,16,17,0.022686,0.000029,0.020925,0.012624,0.022111,0.002704,0.032122,0.003585,0.002210
17,17,9,0.064432,0.000104,0.018724,0.006355,0.001700,0.000367,0.001327,0.000789,0.000586
18,18,18,0.021426,0.000137,0.020009,0.003411,0.002792,0.001467,0.002933,0.000455,0.000639
19,19,18,0.034739,0.000134,0.015816,0.006691,0.004011,0.002060,0.003097,0.000864,0.001025
20,20,14,0.203421,0.000963,0.048249,0.048509,0.004236,0.003763,0.003426,0.002414,0.002877
21,21,16,0.070520,0.001357,0.240330,0.039906,0.014614,0.005694,0.015520,0.010476,0.011197
22,22,19,0.061272,0.000183,0.024667,0.066064,0.011284,0.001795,0.555636,0.562536,0.007438
23,23,26,0.121165,0.007608,0.056576,0.025494,0.004600,0.006409,0.125258,0.123223,0.003258
24,24,17,0.115990,0.000169,0.023109,0.008765,0.004439,0.001332,0.001910,0.001052,0.001129
25,25,16,0.135126,0.000134,0.020820,0.006936,0.003503,0.001045,0.004308,0.000581,0.000859
26,26,17,0.068359,0.000192,0.040944,0.010205,0.008089,0.004120,0.008107,0.411832,0.015706
27,27,20,0.346831,0.013430,0.208953,0.074755,0.056394,0.010625,0.015356,0.010929,0.011473
28,28,23,0.058641,0.004440,0.080382,0.011575,0.031526,0.006796,0.008977,0.006546,0.007573
29,29,24,0.122550,0.000137,0.031379,0.036753,0.008996,0.004329,0.014094,0.012557,0.005347
30,30,29,0.218382,0.002891,0.070457,0.029968,0.014972,0.007966,0.034024,0.006686,0.010737
31,31,16,0.260765,0.001477,0.101958,0.085410,0.043153,0.005590,0.058651,0.006036,0.005762
32,32,18,0.208944,0.000952,0.147134,0.020407,0.009502,0.011206,0.007475,0.002492,0.002218
33,33,26,1.207633,0.010178,1.007182,0.476344,0.022760,0.004130,0.668872,0.667814,0.005500
\end{filecontents*}
\csvreader[
  head to column names,
  before reading={\sisetup{round-mode=places,round-precision=4}},
  tabular={*{11}{c}},
  table head={\toprule\multicolumn{11}{c}{RMSD compared to the reference optimized geometry (Angstrom)}\\\midrule \makecell{Molecule\\index} & N$_{\text{atoms}}$ & Initial & \makecell{B3LYP\\(numerical)} & GFN2-xTB & \makecell{GOAL\\($E_{\text{th}}=10^{-4}$)} & \makecell{GOAL\\($10^{-4}\to10^{-5}$)} & \makecell{GOAL\\($10^{-4}\to10^{-5}$\\$\to10^{-6}$)} & \makecell{GOAL\\($E_{\text{th}}=10^{-5}$)} & \makecell{GOAL\\($10^{-5}\to10^{-6}$)} & \makecell{GOAL\\($E_{\text{th}}=10^{-6}$)} \\\midrule},
  late after line=\\,
  late after last line=\\\bottomrule
]{generated/ebaker_rmsd.csv}{}{\csvcoli & \csvcoliii & \num{\csvcoliv} & \num{\csvcolv} & \num{\csvcolvi} & \num{\csvcolvii} & \num{\csvcolx} & \num{\csvcolxi} & \num{\csvcolviii} & \num{\csvcolxii} & \num{\csvcolix}}%
}%
\end{table}

\begin{table}[!htbp]
\centering
\footnotesize
\setlength{\tabcolsep}{2.5pt}
\caption{Energy difference of optimized geometries relative to the analytical-gradient reference geometries for the e-Baker benchmark set, in kcal/mol. Energies are evaluated at the target level. The analytical and numerical gradients are calculated with B3LYP/6-31G*, and the GOAL uses B3LYP/6-31G*||GFN2-xTB.}
\label{tab:s3}
\resizebox{\textwidth}{!}{%
\begin{filecontents*}{generated/ebaker_energy_diffs.csv}
molecule_index,molecule,n_atoms,initial,b3lyp_numerical,gfn2xtb,al1,al2,al3,al4,al5,al6
1,1,3,0.586,0.000,0.275,0.002,0.008,0.000,0.002,0.000,0.002
2,2,4,0.508,0.000,0.152,0.010,0.001,0.000,0.002,0.000,0.000
3,3,8,0.576,0.000,0.309,0.005,0.003,0.001,0.010,0.004,0.001
4,4,4,4.749,0.000,0.435,0.003,0.000,0.000,0.003,0.000,0.000
5,5,7,0.565,0.000,0.471,0.000,0.007,0.001,0.000,0.000,0.002
6,6,4,14.674,0.000,0.830,0.285,0.008,0.001,0.013,0.001,0.000
7,7,12,0.137,0.000,0.630,0.237,0.003,0.001,0.002,0.002,0.002
8,8,7,0.336,0.000,0.268,0.004,0.002,0.000,0.002,-5.842,-0.000
9,9,9,1.298,0.000,0.284,0.024,0.015,0.001,0.011,0.002,0.001
10,10,10,1.395,0.000,0.611,0.016,0.006,0.002,0.016,0.007,0.001
11,11,9,16.959,-0.006,3.614,0.241,0.005,0.000,0.016,0.002,-0.001
12,12,18,3.497,0.003,0.985,0.391,0.041,0.036,0.076,0.021,0.020
13,13,14,2.570,-0.000,0.721,0.084,0.007,0.001,0.016,0.006,-0.000
14,14,12,1.103,0.000,0.396,0.009,0.007,0.001,0.010,0.000,0.008
15,15,12,1.666,0.000,0.287,0.051,0.007,0.000,0.011,0.002,0.001
16,16,17,0.772,0.000,0.696,0.029,0.039,0.003,0.067,0.002,0.002
17,17,9,4.387,0.000,0.863,0.042,0.006,0.001,0.005,0.002,0.001
18,18,18,2.420,0.000,0.952,0.037,0.015,0.008,0.025,0.001,0.001
19,19,18,4.036,0.002,0.722,0.072,0.040,0.008,0.037,0.002,0.002
20,20,14,22.450,0.000,0.952,0.470,0.027,0.007,0.018,0.003,0.001
21,21,16,3.559,0.000,0.876,0.076,0.027,0.003,0.022,0.002,0.003
22,22,19,4.245,0.001,1.183,0.217,0.049,0.003,-0.780,-0.810,0.002
23,23,26,12.978,0.001,1.691,0.118,0.013,0.007,-2.471,-2.494,-0.002
24,24,17,31.402,0.001,1.303,0.171,0.043,0.004,0.036,0.001,0.003
25,25,16,40.999,0.001,1.632,0.079,0.028,0.001,0.039,0.000,0.001
26,26,17,2.596,0.001,1.181,0.065,0.031,0.005,0.016,-2.464,0.013
27,27,20,16.686,0.002,2.240,0.187,0.059,0.006,0.040,0.003,0.005
28,28,23,1.208,-0.000,1.229,0.022,0.028,0.004,0.016,0.001,0.001
29,29,24,28.207,-0.002,2.020,0.270,0.080,0.006,0.080,0.002,-0.000
30,30,29,4.443,-0.006,2.260,0.128,0.067,0.012,0.142,-0.001,0.059
31,31,16,11.659,0.001,1.865,0.427,0.121,0.008,0.182,0.004,0.007
32,32,18,8.247,-0.000,0.700,0.201,0.026,0.012,0.048,0.001,0.002
33,33,26,31.480,0.002,2.639,0.905,0.047,0.008,-0.314,-0.342,0.003
\end{filecontents*}
\csvreader[
  head to column names,
  tabular={*{11}{c}},
  table head={\toprule\multicolumn{11}{c}{Energy difference compared to the reference optimized geometry (kcal/mol)}\\\midrule \makecell{Molecule\\index} & N$_{\text{atoms}}$ & Initial & \makecell{B3LYP\\(numerical)} & GFN2-xTB & \makecell{GOAL\\($E_{\text{th}}=10^{-4}$)} & \makecell{GOAL\\($10^{-4}\to10^{-5}$)} & \makecell{GOAL\\($10^{-4}\to10^{-5}$\\$\to10^{-6}$)} & \makecell{GOAL\\($E_{\text{th}}=10^{-5}$)} & \makecell{GOAL\\($10^{-5}\to10^{-6}$)} & \makecell{GOAL\\($E_{\text{th}}=10^{-6}$)} \\\midrule},
  late after line=\\,
  late after last line=\\\bottomrule
]{generated/ebaker_energy_diffs.csv}{}{\csvcoli & \csvcoliii & \csvcoliv & \csvcolv & \csvcolvi & \csvcolvii & \csvcolx & \csvcolxi & \csvcolviii & \csvcolxii & \csvcolix}%
}%
\end{table}

Figure~\ref{fig:all_thresholds} compares all six protocols. Figures~\ref{fig:ebaker_3step} and~\ref{fig:ebaker_2step_full} show the individual stages of the three-step and two-step optimizations, respectively.

\begin{figure}[!htbp]
\centering
\includegraphics[width=0.85\textwidth]{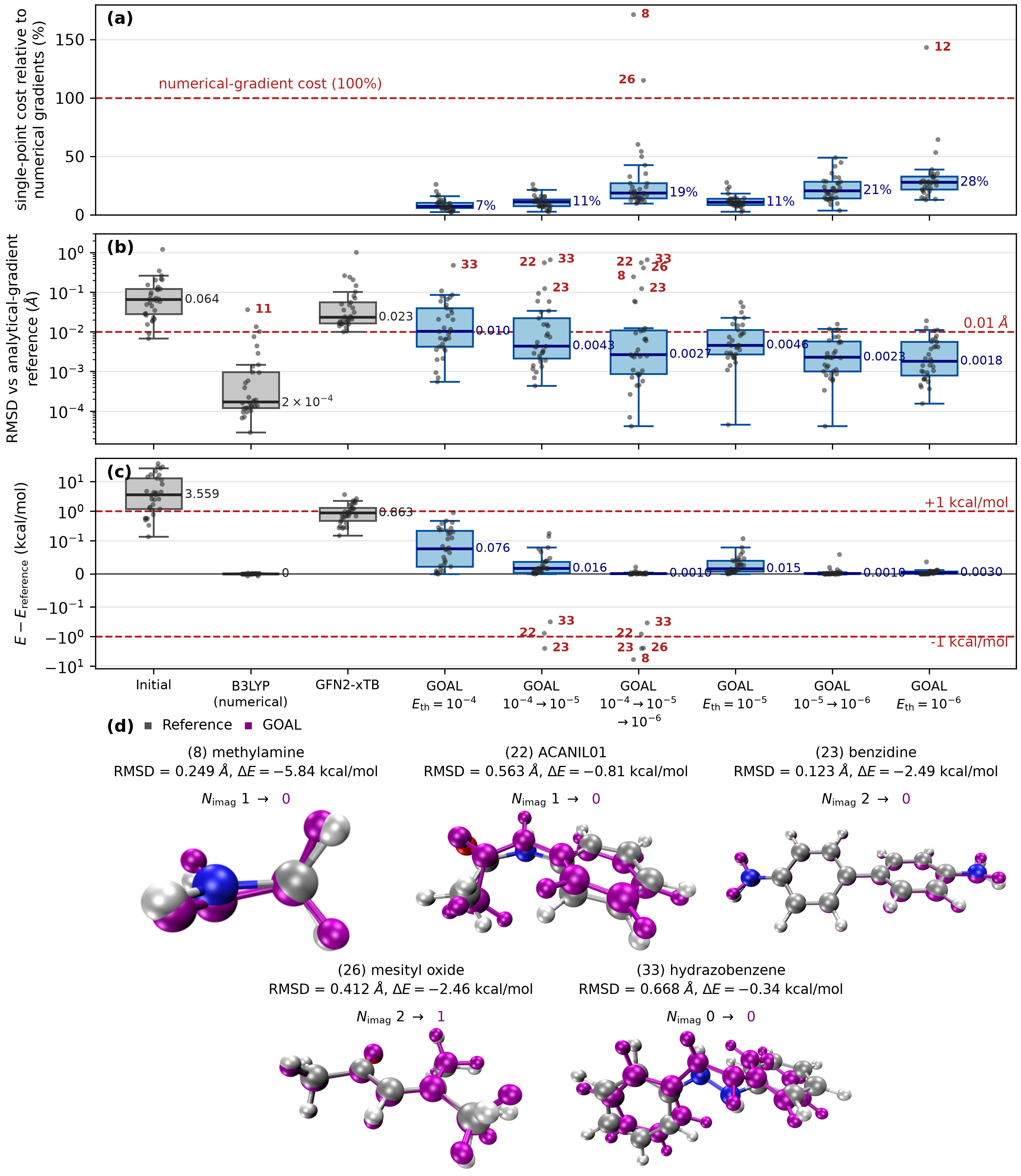}
\caption{GOAL versus numerical gradients on the e-Baker set (33 molecules; target method B3LYP/6-31G*) for all six threshold strategies, labeled by the sequence of $E_{\text{th}}$ values (in hartree) used to reach each structure. The first three GOAL columns form the three-step protocol ($10^{-4}$, $10^{-4}\to10^{-5}$, $10^{-4}\to10^{-5}\to10^{-6}$); the fourth and sixth columns are single-step runs ($10^{-5}$ and $10^{-6}$); and the fifth column is the final structure of the default two-step protocol ($10^{-5}\to10^{-6}$, with its first step shown in the fourth column). Panel layout and conventions are identical to those of Figure~\ref{fig:ebaker_2step_full}; the $y$ axes of (b) and (c) are logarithmic (symmetric-log with a linear threshold of 0.1~kcal/mol in (c)). Red indices mark the runs exceeding the numerical-gradient cost in (a) and cases with different stationary points in (b) and (c). (d)~Overlay of the analytical-gradient reference (normal colors) and GOAL-optimized (purple) structures of the five molecules for which the three-step protocol (up to $10^{-5}$ or $10^{-6}$~hartree) converged to a stationary point different from the reference.}
\label{fig:all_thresholds}
\end{figure}

\begin{figure}[!htbp]
\centering
\includegraphics[width=0.84\textwidth]{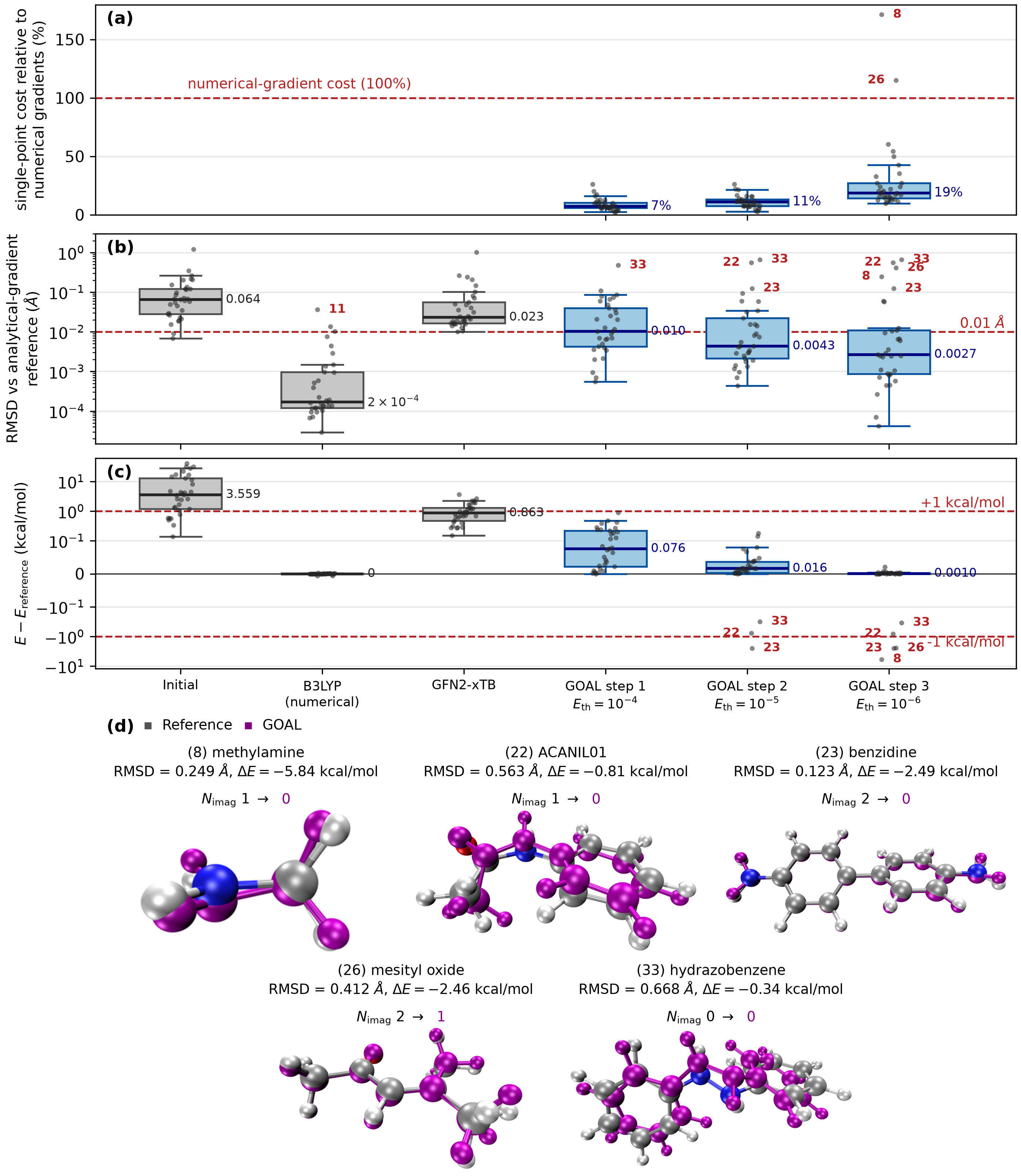}
\caption{Three-step GOAL optimization of the 33 e-Baker molecules at B3LYP/6-31G*$||$GFN2-xTB. GOAL steps 1, 2, and 3 use successive $E_{\text{th}}$ values of $10^{-4}$, $10^{-5}$, and $10^{-6}$~hartree. (a)~Cumulative single-point counts relative to the numerical-gradient estimate. (b)~RMSD and (c)~target energy difference from the analytical-gradient reference. Plot conventions follow Figure~\ref{fig:ebaker_2step_full}. (d)~Reference and GOAL (purple) structures for the five lower-energy outcomes. $N_{\mathrm{imag}}$ gives the number of imaginary frequencies at B3LYP/6-31G* for the reference and GOAL geometries, respectively.}
\label{fig:ebaker_3step}
\end{figure}

\begin{figure}[!htbp]
\centering
\includegraphics[width=0.9\textwidth]{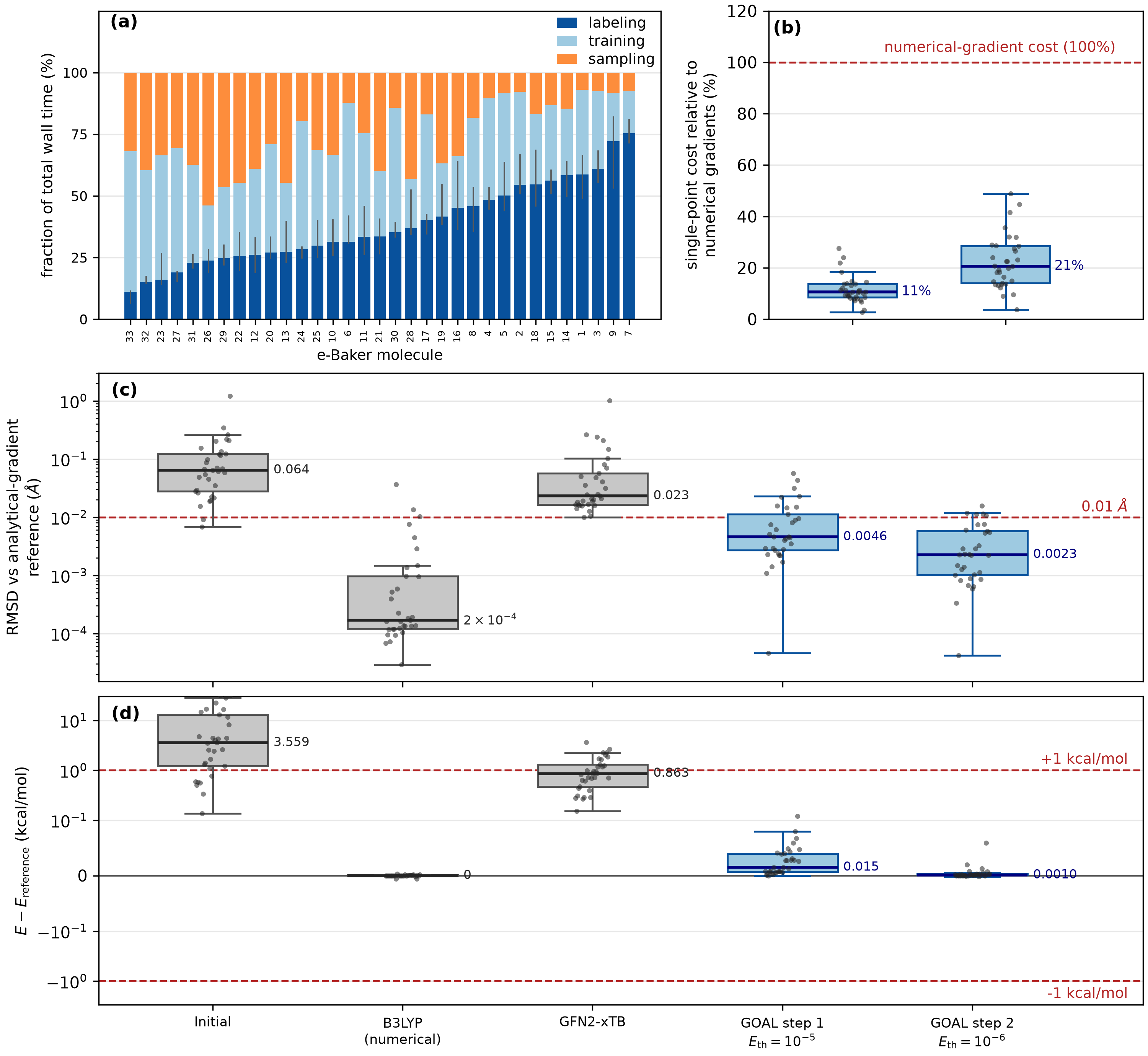}
\caption{Same data and layout as Figure~\ref{fig:3}, but with both steps of the default two-step protocol shown: GOAL step 1 ($E_{\text{th}}=10^{-5}$~hartree) and GOAL step 2 (restart at $E_{\text{th}}=10^{-6}$~hartree; the final structure shown in Figure~\ref{fig:3}). Panel~(a) is identical to Figure~\ref{fig:3}a.}
\label{fig:ebaker_2step_full}
\end{figure}

\begin{table}[!htbp]
\centering
\footnotesize
\setlength{\tabcolsep}{2.5pt}
\caption{RMSD between the GOAL structures and the nearer analytical-gradient stationary points for the e-Baker benchmark set, in Angstrom. The analytical and numerical gradients are calculated with B3LYP/6-31G*, and the GOAL uses B3LYP/6-31G*||GFN2-xTB.}
\label{tab:s4}
\resizebox{\textwidth}{!}{%
\begin{filecontents*}{tables/ebaker_al_opt_rmsd.csv}
molecule_index,n_atoms,b3lyp_numerical,al1,al2,al3,al4,al5,al6,al1_basin,al2_basin,al3_basin,al4_basin,al5_basin,al6_basin
1,3,0.000068,0.000934,0.002900,0.000453,0.001159,0.000070,0.000992,,,,,,
2,4,0.000161,0.003593,0.001072,0.000410,0.001396,0.000266,0.000290,,,,,,
3,8,0.000095,0.001950,0.002256,0.000944,0.002883,0.002353,0.001214,,,,,,
4,4,0.000117,0.000555,0.000046,0.000157,0.000693,0.000042,0.000042,,,,,,
5,7,0.000072,0.000705,0.004600,0.001314,0.000437,0.000720,0.002209,,,,,,
6,4,0.000395,0.020704,0.007488,0.000995,0.004159,0.002362,0.000822,,,,,,
7,12,0.000515,0.010228,0.001387,0.000608,0.000966,0.001053,0.001197,,,,,,
8,7,0.000119,0.004256,0.001506,0.000644,0.004342,0.001852,0.002878,,,,,own,
9,9,0.000119,0.006782,0.004464,0.000571,0.004536,0.001246,0.001383,,,,,,
10,10,0.000094,0.005457,0.002373,0.001303,0.005498,0.002873,0.001113,own,,,own,own,
11,9,0.036397,0.109547,0.004162,0.012820,0.093709,0.040413,0.006067,,,,,own,
12,18,0.000584,0.077279,0.010150,0.009403,0.017619,0.003163,0.006070,,,,,,
13,14,0.000224,0.004994,0.002245,0.000950,0.002478,0.002896,0.000674,,,,,,
14,12,0.000123,0.002130,0.002236,0.000789,0.002118,0.000441,0.002293,,,,,,
15,12,0.000161,0.003959,0.002109,0.000554,0.001744,0.000882,0.000875,,,,,,
16,17,0.000029,0.012624,0.022089,0.002170,0.031304,0.001424,0.001491,,,,,,
17,9,0.000104,0.006288,0.001622,0.000348,0.001213,0.000789,0.000586,,,,,,
18,18,0.000137,0.003409,0.002792,0.001467,0.002933,0.000455,0.000633,,,,,,
19,18,0.000134,0.006691,0.003847,0.002060,0.003097,0.000568,0.000913,,,,,,
20,14,0.000963,0.048509,0.003182,0.003763,0.003326,0.001185,0.001257,,,,,,
21,16,0.001357,0.038761,0.013027,0.004459,0.010523,0.003787,0.009572,,,,,,
22,19,0.000183,0.066064,0.005984,0.001564,0.006372,0.002076,0.002165,,,,own,own,
23,26,0.007608,0.025494,0.004600,0.006409,0.015724,0.005966,0.003258,,,,own,own,
24,17,0.000169,0.008765,0.004439,0.001332,0.001909,0.001052,0.001129,,,,,,
25,16,0.000134,0.006900,0.003503,0.001045,0.004308,0.000581,0.000817,,,,,,
26,17,0.000192,0.010205,0.006071,0.003413,0.008107,0.003016,0.015706,,,,,own,
27,20,0.013430,0.072258,0.055722,0.003498,0.005211,0.007070,0.003169,,,,own,,
28,23,0.004440,0.011575,0.031526,0.006796,0.008977,0.006546,0.001079,,,,,,
29,24,0.000137,0.036721,0.007617,0.002849,0.013597,0.012003,0.002925,,,,,,
30,29,0.002891,0.029968,0.014972,0.007966,0.033799,0.006686,0.010737,,,,,,
31,16,0.001477,0.085410,0.043153,0.003495,0.058651,0.002036,0.003870,,,,,,
32,18,0.000952,0.020182,0.008253,0.011109,0.006634,0.002478,0.001464,,,,,,
33,26,0.010178,0.228301,0.022760,0.002516,0.020492,0.004939,0.003605,own,,,own,own,
\end{filecontents*}
\csvreader[
  head to column names,
  before reading={\sisetup{round-mode=places,round-precision=4}},
  tabular={*{9}{c}},
  table head={\toprule\multicolumn{9}{c}{RMSD between the GOAL structure and the nearer stationary point (Angstrom)}\\\midrule \makecell{Molecule\\index} & N$_{\text{atoms}}$ & \makecell{B3LYP\\(numerical)} & \makecell{GOAL\\($E_{\text{th}}=10^{-4}$)} & \makecell{GOAL\\($10^{-4}\to10^{-5}$)} & \makecell{GOAL\\($10^{-4}\to10^{-5}$\\$\to10^{-6}$)} & \makecell{GOAL\\($E_{\text{th}}=10^{-5}$)} & \makecell{GOAL\\($10^{-5}\to10^{-6}$)} & \makecell{GOAL\\($E_{\text{th}}=10^{-6}$)} \\\midrule},
  late after line=\\,
  late after last line=\\\bottomrule
]{tables/ebaker_al_opt_rmsd.csv}{}{\csvcoli & \csvcolii & \num{\csvcoliii} & \num{\csvcoliv} & \num{\csvcolvii} & \num{\csvcolviii} & \num{\csvcolv} & \num{\csvcolix} & \num{\csvcolvi}}%
}
\end{table}

\begin{table}[!htbp]
\centering
\footnotesize
\setlength{\tabcolsep}{2.5pt}
\caption{Energy difference relative to the stationary point selected in Table~\ref{tab:s4} for the e-Baker benchmark set, in kcal/mol. Each entry is $E(\text{GOAL})-E(\text{target})$ at the target level (B3LYP/6-31G*). The analytical and numerical gradients are calculated with B3LYP/6-31G*, and the GOAL uses B3LYP/6-31G*||GFN2-xTB.}
\label{tab:s5}
\resizebox{\textwidth}{!}{%
\begin{filecontents*}{tables/ebaker_al_opt_energy.csv}
molecule_index,n_atoms,b3lyp_numerical,al1,al2,al3,al4,al5,al6,al1_basin,al2_basin,al3_basin,al4_basin,al5_basin,al6_basin
1,3,0.000,0.002385,0.008384,0.000188,0.002134,0.000000,0.002296,,,,,,
2,4,0.000,0.009601,0.001171,0.000188,0.001632,0.000063,0.000134,,,,,,
3,8,0.000,0.005334,0.003212,0.000628,0.009601,0.004142,0.001159,,,,,,
4,4,0.000,0.003012,0.000008,0.000063,0.003389,0.000000,0.000007,,,,,,
5,7,0.000,0.000377,0.006747,0.000690,0.000126,0.000251,0.002433,,,,,,
6,4,0.000,0.285203,0.007637,0.000690,0.013429,0.001004,0.000339,,,,,,
7,12,0.000,0.236948,0.002683,0.000565,0.002259,0.001694,0.001907,,,,,,
8,7,0.000,0.004393,0.002255,0.000251,0.002322,0.002573,-0.000169,,,,,own,
9,9,0.000,0.023908,0.014280,0.000502,0.010981,0.001130,0.001074,,,,,,
10,10,0.000,0.010228,0.005654,0.001632,0.010166,0.001820,0.001123,own,,,own,own,
11,9,-0.006,0.241403,0.007045,0.000188,0.022339,0.005648,-0.000628,,,,,own,
12,18,0.003,0.389809,0.039904,0.024285,0.074611,0.016629,0.018235,,,,,,
13,14,-0.000,0.083898,0.007346,0.000879,0.015750,0.005899,-0.000087,,,,,,
14,12,0.000,0.008785,0.007236,0.001067,0.009789,0.000314,0.007574,,,,,,
15,12,0.000,0.051079,0.006563,0.000377,0.011421,0.001632,0.001470,,,,,,
16,17,0.000,0.029367,0.037604,0.001255,0.064571,0.000439,0.001089,,,,,,
17,9,0.000,0.041165,0.005061,0.000188,0.004393,0.001883,0.000783,,,,,,
18,18,0.000,0.037274,0.015323,0.008158,0.024975,0.000628,0.000640,,,,,,
19,18,0.002,0.071599,0.039142,0.008346,0.036584,0.000690,0.001100,,,,,,
20,14,0.000,0.469503,0.026712,0.007216,0.018072,0.002510,0.000801,,,,,,
21,16,0.000,0.075615,0.026554,0.003200,0.021461,0.001632,0.002341,,,,,,
22,19,0.001,0.216930,0.048387,0.002259,0.030183,0.000251,0.000794,,,,own,own,
23,26,0.001,0.118223,0.013407,0.007154,0.024912,0.002008,-0.001609,,,,own,own,
24,17,0.001,0.171247,0.043213,0.004079,0.035015,0.000941,0.002898,,,,,,
25,16,0.001,0.079380,0.027548,0.000753,0.038592,0.000063,0.001104,,,,,,
26,17,0.001,0.064696,0.030126,0.004079,0.016001,0.002447,0.012774,,,,,own,
27,20,0.002,0.186684,0.058644,0.005334,0.038466,0.002761,0.003724,,,,own,,
28,23,-0.000,0.021712,0.027820,0.003828,0.015688,0.001318,0.000365,,,,,,
29,24,-0.002,0.272904,0.083409,0.009162,0.083584,0.005585,0.002595,,,,,,
30,29,-0.006,0.127510,0.066716,0.011923,0.148594,-0.000690,0.059191,,,,,,
31,16,0.001,0.427334,0.121087,0.006903,0.181601,0.003075,0.006417,,,,,,
32,18,-0.000,0.200866,0.025717,0.011860,0.048193,0.001569,0.001376,,,,,,
33,26,0.002,1.248179,0.047492,0.006652,0.029995,0.001255,0.001381,own,,,own,own,
\end{filecontents*}
\csvreader[
  head to column names,
  before reading={\sisetup{round-mode=places,round-precision=4}},
  tabular={*{9}{c}},
  table head={\toprule\multicolumn{9}{c}{Energy difference relative to the nearer stationary point (kcal/mol)}\\\midrule \makecell{Molecule\\index} & N$_{\text{atoms}}$ & \makecell{B3LYP\\(numerical)} & \makecell{GOAL\\($E_{\text{th}}=10^{-4}$)} & \makecell{GOAL\\($10^{-4}\to10^{-5}$)} & \makecell{GOAL\\($10^{-4}\to10^{-5}$\\$\to10^{-6}$)} & \makecell{GOAL\\($E_{\text{th}}=10^{-5}$)} & \makecell{GOAL\\($10^{-5}\to10^{-6}$)} & \makecell{GOAL\\($E_{\text{th}}=10^{-6}$)} \\\midrule},
  late after line=\\,
  late after last line=\\\bottomrule
]{tables/ebaker_al_opt_energy.csv}{}{\csvcoli & \csvcolii & \num{\csvcoliii} & \num{\csvcoliv} & \num{\csvcolvii} & \num{\csvcolviii} & \num{\csvcolv} & \num{\csvcolix} & \num{\csvcolvi}}%
}
\end{table}

Figure~\ref{fig:4} compares each GOAL geometry with the stationary point obtained by reoptimizing it with analytical gradients.

\begin{figure}[!htbp]
\centering
\includegraphics[width=0.9\textwidth]{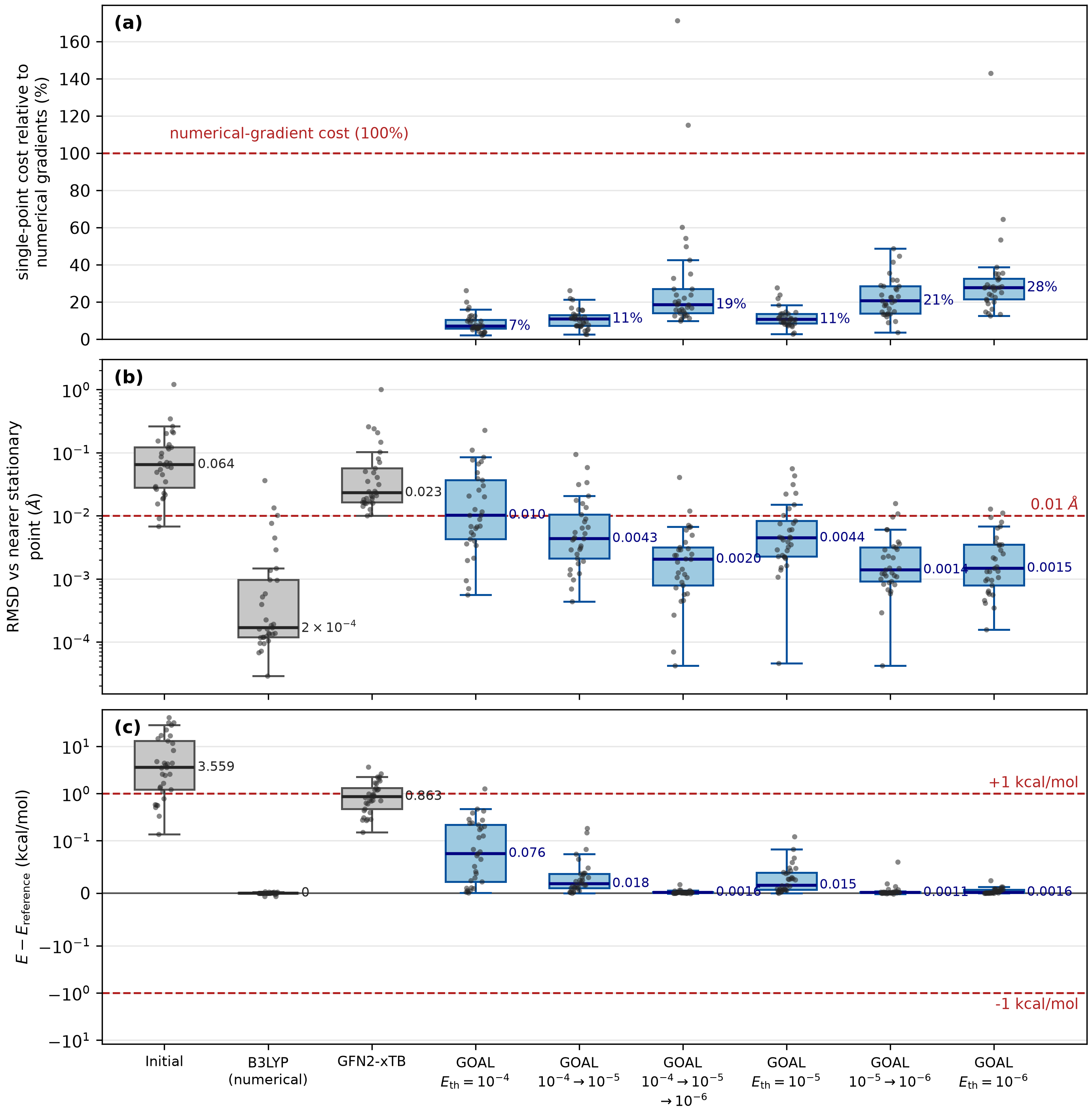}
\caption{Comparison with the nearer stationary point for the e-Baker set (33 molecules; target method B3LYP/6-31G*). We optimized each starting structure and each GOAL geometry with analytical gradients and used the result closer in RMSD to the GOAL geometry for both panels~(b) and~(c). (a)~Single-point cost relative to numerical-gradient optimization. (b)~RMSD between the GOAL structure and the reference stationary point. (c)~Energy difference relative to the reference optimized structure, with energies evaluated at the target level. Boxes span the interquartile range over the 33 molecules with the median marked; whiskers follow the 1.5$\times$IQR rule; dots are the individual molecules.}
\label{fig:4}
\end{figure}

\begin{table}[!htbp]
\centering
\caption{Stability of the GOAL procedure ($E_{\text{th}}=10^{-5}$~hartree) for the e-Baker benchmark set. Averages and standard deviations (in parentheses) over five independent runs are shown for the number of single-point calculations, RMSD, and energy differences. The analytical and numerical gradients are calculated with B3LYP/6-31G*, and the GOAL uses B3LYP/6-31G*||GFN2-xTB.}
\label{tab:0}
\begin{filecontents*}{tables/stability_check_summary.csv}
,,,,
1,3,  21.4 (1.0), 0.001 (0.001),0.002 (0.002)
2,4,  21.8 (1.0), 0.001 (0.001),0.001 (0.002)
3,8,  27.0 (0.9), 0.002 (0.001),0.002 (0.002)
4,4,  23.2 (1.0), 0.001 (0.000),0.002 (0.002)
5,7,  26.4 (1.4), 0.002 (0.001),0.003 (0.002)
6,4,  35.2 (3.1), 0.005 (0.002),0.018 (0.028)
7,12,  38.0 (1.1), 0.001 (0.000),0.003 (0.001)
8,7,  26.6 (2.0), 0.002 (0.001),0.003 (0.002)
9,9,  29.8 (1.8), 0.015 (0.016),0.041 (0.030)
10,10,  51.0 (2.4), 0.005 (0.002),0.006 (0.003)
11,9,  45.4 (3.9), 0.013 (0.003),0.008 (0.005)
12,18,  103.2 (4.8), 0.028 (0.010),0.081 (0.024)
13,14,  80.2 (3.2), 0.002 (0.001),0.010 (0.006)
14,12,  45.0 (1.4), 0.002 (0.001),0.005 (0.001)
15,12,  47.8 (1.9), 0.002 (0.000),0.005 (0.001)
16,17,  62.6 (3.7), 0.004 (0.003),0.006 (0.004)
17,9,  42.0 (2.7), 0.001 (0.000),0.007 (0.003)
18,18,  67.0 (4.4), 0.002 (0.001),0.013 (0.004)
19,18,  71.6 (2.7), 0.003 (0.001),0.035 (0.008)
20,14,  96.2 (6.4), 0.007 (0.002),0.036 (0.016)
21,16,  72.0 (3.9), 0.010 (0.003),0.023 (0.004)
22,19,  106.4 (8.5), 0.014 (0.017),0.023 (0.005)
23,26,  186.6 (37.0), 0.013 (0.011),0.030 (0.025)
24,17,  131.4 (2.9), 0.003 (0.001),0.020 (0.009)
25,16,  110.8 (10.0), 0.002 (0.001),0.024 (0.014)
26,17,  80.0 (6.9), 0.008 (0.002),0.026 (0.005)
27,20,  213.4 (21.4), 0.035 (0.013),0.055 (0.018)
28,23,  88.4 (7.6), 0.018 (0.007),0.018 (0.008)
29,24,  150.8 (10.0), 0.009 (0.001),0.088 (0.015)
30,29,  140.2 (6.9), 0.023 (0.007),0.111 (0.026)
31,16,  149.6 (10.6), 0.032 (0.006),0.118 (0.039)
32,18,  189.4 (16.3), 0.028 (0.010),0.085 (0.035)
33,26,  564.8 (10.4), 0.031 (0.010),0.071 (0.023)
\end{filecontents*}
\csvreader[
  head to column names,
  tabular={*{5}{c}},
  table head={\toprule Molecule index & N$_{\text{atoms}}$ & \makecell{Number of SP\\calculations} & \makecell{RMSD\\(Angstrom)} & \makecell{Energy difference\\(kcal/mol)} \\\midrule},
  late after line=\\,
  late after last line=\\\bottomrule
]{tables/stability_check_summary.csv}{}{\csvlinetotablerow}
\end{table}

\begin{table}[!htbp]
\centering
\caption{Stability check ($E_{\text{th}}=10^{-5}$~hartree) for the e-Baker benchmark set: number of single-point calculations for five independent runs, with averages and standard deviations.}
\label{tab:s6}
\setlength{\tabcolsep}{10pt}
\begin{filecontents*}{tables/stability_check_npoints.csv}
,,,,,,,
1,3,22,23,21,21,20, 21.4 (1.0)
2,4,22,22,23,22,20, 21.8 (1.0)
3,8,28,27,28,26,26, 27.0 (0.9)
4,4,25,23,23,23,22, 23.2 (1.0)
5,7,24,28,27,26,27, 26.4 (1.4)
6,4,29,36,37,37,37, 35.2 (3.1)
7,12,38,37,37,38,40, 38.0 (1.1)
8,7,26,26,30,27,24, 26.6 (2.0)
9,9,29,28,32,32,28, 29.8 (1.8)
10,10,55,48,52,51,49, 51.0 (2.4)
11,9,38,49,48,45,47, 45.4 (3.9)
12,18,106,104,100,110,96, 103.2 (4.8)
13,14,79,85,77,83,77, 80.2 (3.2)
14,12,45,44,43,47,46, 45.0 (1.4)
15,12,46,51,46,47,49, 47.8 (1.9)
16,17,59,63,68,65,58, 62.6 (3.7)
17,9,41,41,47,42,39, 42.0 (2.7)
18,18,73,70,61,68,63, 67.0 (4.4)
19,18,73,68,70,71,76, 71.6 (2.7)
20,14,98,105,97,96,85, 96.2 (6.4)
21,16,71,79,69,68,73, 72.0 (3.9)
22,19,104,122,96,104,106, 106.4 (8.5)
23,26,222,128,213,212,158, 186.6 (37.0)
24,17,131,137,130,130,129, 131.4 (2.9)
25,16,91,118,113,116,116, 110.8 (10.0)
26,17,69,89,76,84,82, 80.0 (6.9)
27,20,223,243,177,212,212, 213.4 (21.4)
28,23,100,94,84,79,85, 88.4 (7.6)
29,24,153,156,163,149,133, 150.8 (10.0)
30,29,131,135,151,142,142, 140.2 (6.9)
31,16,151,160,136,162,139, 149.6 (10.6)
32,18,165,192,178,201,211, 189.4 (16.3)
33,26,553,569,560,583,559, 564.8 (10.4)
\end{filecontents*}
\csvreader[
  head to column names,
  tabular={*{8}{c}},
  table head={\toprule\multicolumn{8}{c}{Number of single-point calculations}\\\midrule \makecell{Molecule\\index} & N$_{\text{atoms}}$ & 1 & 2 & 3 & 4 & 5 & \makecell{Average\\(standard deviation)}\\\midrule},
  late after line=\\,
  late after last line=\\\bottomrule
]{tables/stability_check_npoints.csv}{}{\csvlinetotablerow}
\end{table}

\begin{table}[!htbp]
\centering
\small
\setlength{\tabcolsep}{3pt}
\caption{Stability check ($E_{\text{th}}=10^{-5}$~hartree) for the e-Baker benchmark set: RMSD relative to the analytical-gradient reference for five independent runs, with averages and standard deviations.}
\label{tab:s7}
\begin{filecontents*}{tables/stability_check_rmsd.csv}
,,,,,,,
1,3,0.000,0.001,0.001,0.001,0.002, 0.001 (0.001)
2,4,0.001,0.000,0.000,0.000,0.002, 0.001 (0.001)
3,8,0.002,0.002,0.001,0.003,0.003, 0.002 (0.001)
4,4,0.000,0.001,0.000,0.000,0.001, 0.001 (0.000)
5,7,0.003,0.002,0.002,0.001,0.001, 0.002 (0.001)
6,4,0.009,0.005,0.003,0.004,0.005, 0.005 (0.002)
7,12,0.001,0.001,0.001,0.002,0.002, 0.001 (0.000)
8,7,0.002,0.002,0.004,0.002,0.002, 0.002 (0.001)
9,9,0.007,0.010,0.047,0.005,0.008, 0.015 (0.016)
10,10,0.003,0.009,0.005,0.002,0.003, 0.005 (0.002)
11,9,0.009,0.019,0.013,0.013,0.014, 0.013 (0.003)
12,18,0.021,0.020,0.030,0.023,0.047, 0.028 (0.010)
13,14,0.002,0.002,0.002,0.002,0.003, 0.002 (0.001)
14,12,0.003,0.002,0.001,0.002,0.002, 0.002 (0.001)
15,12,0.002,0.002,0.002,0.002,0.002, 0.002 (0.000)
16,17,0.003,0.004,0.003,0.002,0.010, 0.004 (0.003)
17,9,0.002,0.002,0.001,0.001,0.002, 0.001 (0.000)
18,18,0.002,0.002,0.003,0.002,0.003, 0.002 (0.001)
19,18,0.003,0.003,0.004,0.003,0.003, 0.003 (0.001)
20,14,0.006,0.006,0.008,0.006,0.010, 0.007 (0.002)
21,16,0.012,0.006,0.010,0.014,0.009, 0.010 (0.003)
22,19,0.007,0.005,0.049,0.006,0.006, 0.014 (0.017)
23,26,0.006,0.033,0.004,0.007,0.012, 0.013 (0.011)
24,17,0.002,0.003,0.003,0.003,0.001, 0.003 (0.001)
25,16,0.004,0.001,0.002,0.003,0.003, 0.002 (0.001)
26,17,0.009,0.009,0.009,0.004,0.007, 0.008 (0.002)
27,20,0.017,0.050,0.050,0.023,0.035, 0.035 (0.013)
28,23,0.015,0.013,0.031,0.018,0.012, 0.018 (0.007)
29,24,0.007,0.009,0.010,0.009,0.008, 0.009 (0.001)
30,29,0.029,0.028,0.015,0.012,0.030, 0.023 (0.007)
31,16,0.034,0.023,0.030,0.042,0.032, 0.032 (0.006)
32,18,0.038,0.023,0.025,0.041,0.015, 0.028 (0.010)
33,26,0.029,0.026,0.020,0.031,0.049, 0.031 (0.010)
\end{filecontents*}
\csvreader[
  head to column names,
  tabular={*{8}{c}},
  table head={\toprule\multicolumn{8}{c}{RMSD compared to the reference optimized geometry (Angstrom)}\\\midrule \makecell{Molecule\\index} & N$_{\text{atoms}}$ & 1 & 2 & 3 & 4 & 5 & \makecell{Average\\(standard deviation)}\\\midrule},
  late after line=\\,
  late after last line=\\\bottomrule
]{tables/stability_check_rmsd.csv}{}{\csvlinetotablerow}
\end{table}

\begin{table}[!htbp]
\centering
\caption{Stability check ($E_{\text{th}}=10^{-5}$~hartree) for the e-Baker benchmark set: energy difference relative to the analytical-gradient reference for five independent runs, with averages and standard deviations.}
\label{tab:s8}
\setlength{\tabcolsep}{9pt}
\begin{filecontents*}{tables/stability_check_energy.csv}
,,,,,,,
1,3,0.000,0.001,0.002,0.000,0.007, 0.002 (0.002)
2,4,0.001,0.000,0.000,0.000,0.005, 0.001 (0.002)
3,8,0.001,0.001,0.001,0.003,0.005, 0.002 (0.002)
4,4,0.000,0.003,0.000,0.000,0.005, 0.002 (0.002)
5,7,0.006,0.002,0.003,0.002,0.000, 0.003 (0.002)
6,4,0.074,0.004,0.002,0.003,0.007, 0.018 (0.028)
7,12,0.002,0.002,0.003,0.005,0.005, 0.003 (0.001)
8,7,0.003,0.002,0.006,0.003,0.002, 0.003 (0.002)
9,9,0.027,0.030,0.099,0.022,0.025, 0.041 (0.030)
10,10,0.005,0.004,0.007,0.003,0.010, 0.006 (0.003)
11,9,0.011,0.004,0.014,0.000,0.011, 0.008 (0.005)
12,18,0.072,0.060,0.095,0.058,0.121, 0.081 (0.024)
13,14,0.005,0.009,0.007,0.008,0.021, 0.010 (0.006)
14,12,0.007,0.005,0.004,0.004,0.005, 0.005 (0.001)
15,12,0.005,0.004,0.005,0.007,0.004, 0.005 (0.001)
16,17,0.003,0.004,0.005,0.003,0.013, 0.006 (0.004)
17,9,0.004,0.011,0.004,0.004,0.011, 0.007 (0.003)
18,18,0.014,0.007,0.019,0.008,0.016, 0.013 (0.004)
19,18,0.034,0.041,0.044,0.037,0.020, 0.035 (0.008)
20,14,0.025,0.022,0.041,0.028,0.064, 0.036 (0.016)
21,16,0.020,0.020,0.024,0.030,0.023, 0.023 (0.004)
22,19,0.033,0.018,0.021,0.022,0.022, 0.023 (0.005)
23,26,0.011,0.080,0.013,0.021,0.027, 0.030 (0.025)
24,17,0.017,0.013,0.034,0.026,0.010, 0.020 (0.009)
25,16,0.049,0.007,0.015,0.019,0.030, 0.024 (0.014)
26,17,0.033,0.019,0.031,0.022,0.027, 0.026 (0.005)
27,20,0.043,0.049,0.090,0.043,0.050, 0.055 (0.018)
28,23,0.009,0.014,0.029,0.027,0.011, 0.018 (0.008)
29,24,0.101,0.065,0.078,0.093,0.104, 0.088 (0.015)
30,29,0.133,0.133,0.076,0.080,0.130, 0.111 (0.026)
31,16,0.093,0.077,0.168,0.163,0.088, 0.118 (0.039)
32,18,0.126,0.079,0.068,0.119,0.032, 0.085 (0.035)
33,26,0.053,0.065,0.061,0.061,0.116, 0.071 (0.023)
\end{filecontents*}
\csvreader[
  head to column names,
  tabular={*{8}{c}},
  table head={\toprule\multicolumn{8}{c}{Energy difference compared to the reference optimized geometry (kcal/mol)}\\\midrule \makecell{Molecule\\index} & N$_{\text{atoms}}$ & 1 & 2 & 3 & 4 & 5 & \makecell{Average\\(standard deviation)}\\\midrule},
  late after line=\\,
  late after last line=\\\bottomrule
]{tables/stability_check_energy.csv}{}{\csvlinetotablerow}
\end{table}

Unlike deterministic optimization with analytical or numerical gradients, the GOAL algorithm is stochastic: the initial training set is randomly sampled around the initial guess and the dataset is randomly split into subtraining and validation sets. It means that starting from the same initial guess might yield different optimized structures. To assess the stability of the algorithm, we repeat the procedure (with $E_{\text{th}}=10^{-5}$~hartree) five times, starting from the same initial structures. Figure~\ref{fig:stability_spread} shows the spread of the number of single points calculations, RMSD, and energy differences. The averages over the five runs and the detailed results of each run are reported in Tables~\ref{tab:0}--\ref{tab:s8}. Although there are a few outliers, the standard deviations are small for most of the cases, indicating the stability of the algorithm.

\begin{figure}[!htbp]
\centering
\includegraphics[width=0.9\textwidth]{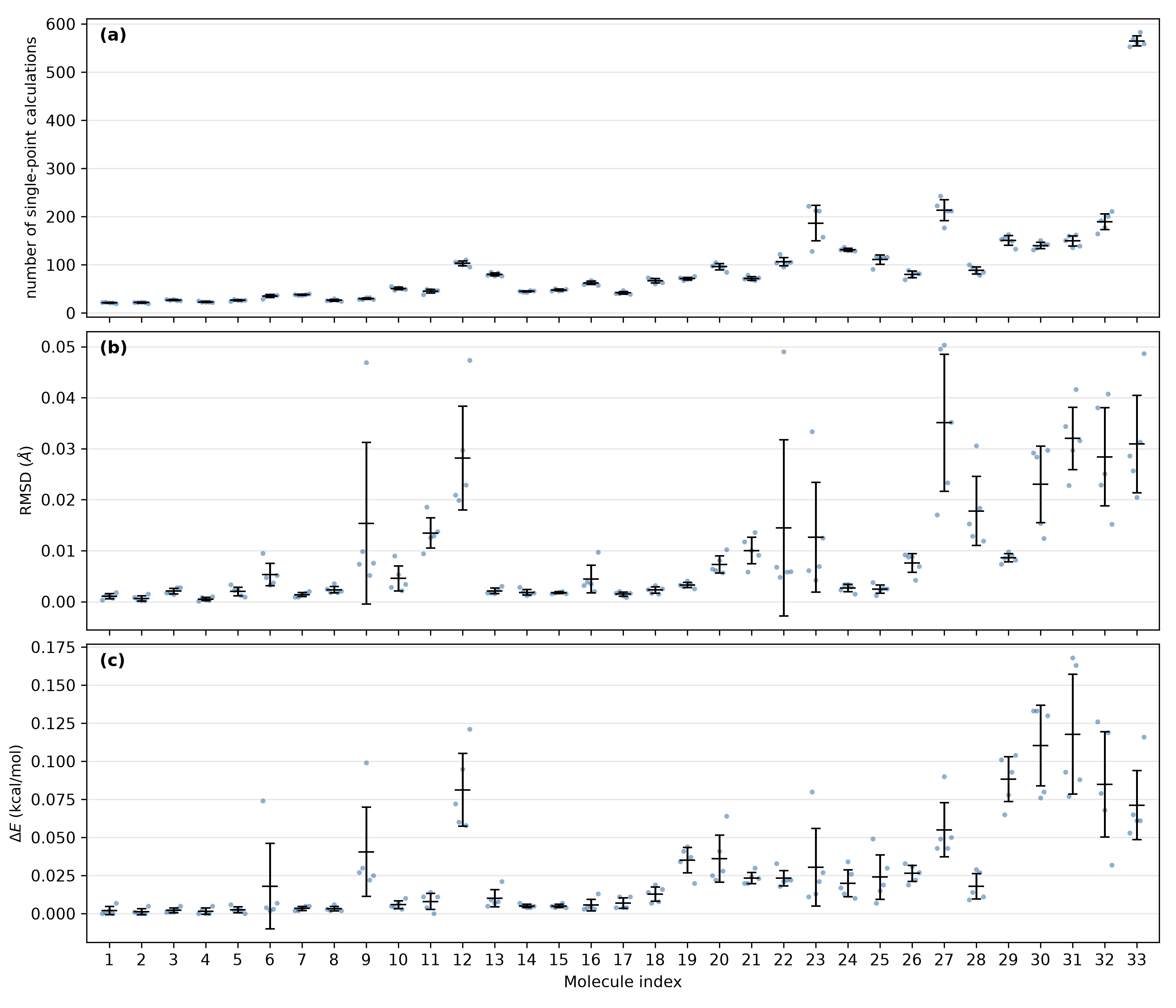}
\caption{Spread of the five independent GOAL repeats for each e-Baker molecule ($E_{\text{th}}=10^{-5}$~hartree): (a)~the number of single-point calculations, (b)~the RMSD relative to the analytical-gradient reference, and (c)~the energy difference relative to the reference. Dots show the individual runs; bars mark the mean $\pm$ standard deviation.}
\label{fig:stability_spread}
\end{figure}

Figure~\ref{fig:wallclock} shows how the wall time is distributed among the three tasks. Figure~\ref{fig:ebaker_sp_iter} shows how the number of target energy evaluations increases with each iteration.

\begin{figure}[!htbp]
\centering
\includegraphics[width=0.9\textwidth]{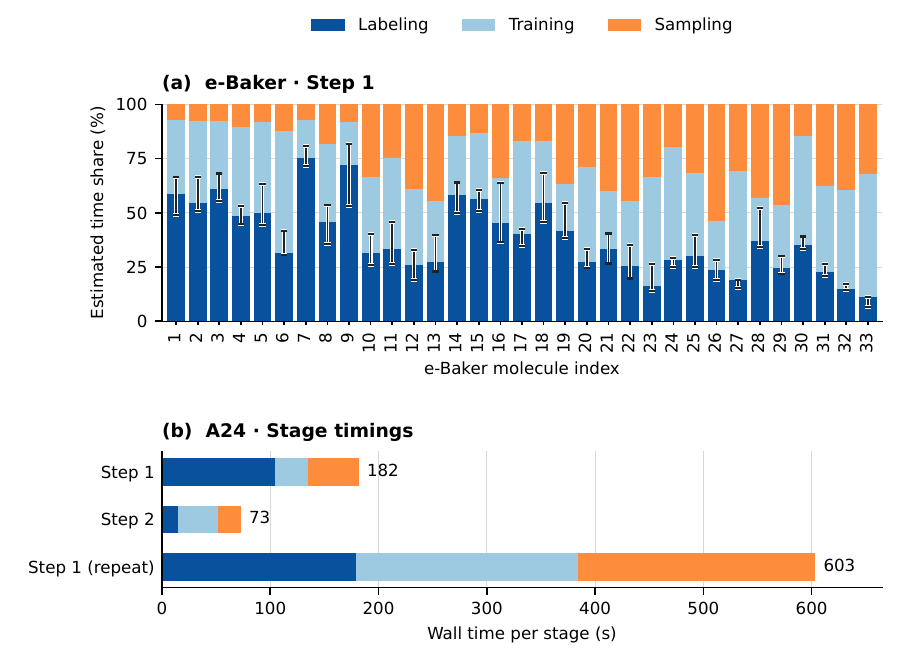}
\caption{Estimated wall times for labeling (target single-point calculations), training the KREG model and sampling new geometries with GOAL. (a)~For each e-Baker molecule, we divided the median time for each component over five independent first-step runs ($E_{\text{th}}=10^{-5}$~hartree) by the sum of the three medians. Whiskers show the range of labeling fractions across the five runs. (b)~For A24, each segment shows the median time across the 24 complexes. The numbers give the sums of the component medians in seconds. Step~2 ($E_{\text{th}}=10^{-6}$~hartree) reuses the labels from step~1 ($E_{\text{th}}=10^{-5}$~hartree), so we count only the labeling time recorded during step~2. The last bar shows an independent repeat of step~1. We estimated the cost of initial labels from the time per geometry and the time for missing iterations from the recorded iterations of the same run.}
\label{fig:wallclock}
\end{figure}

\begin{figure}[!htbp]
\centering
\includegraphics[width=\textwidth]{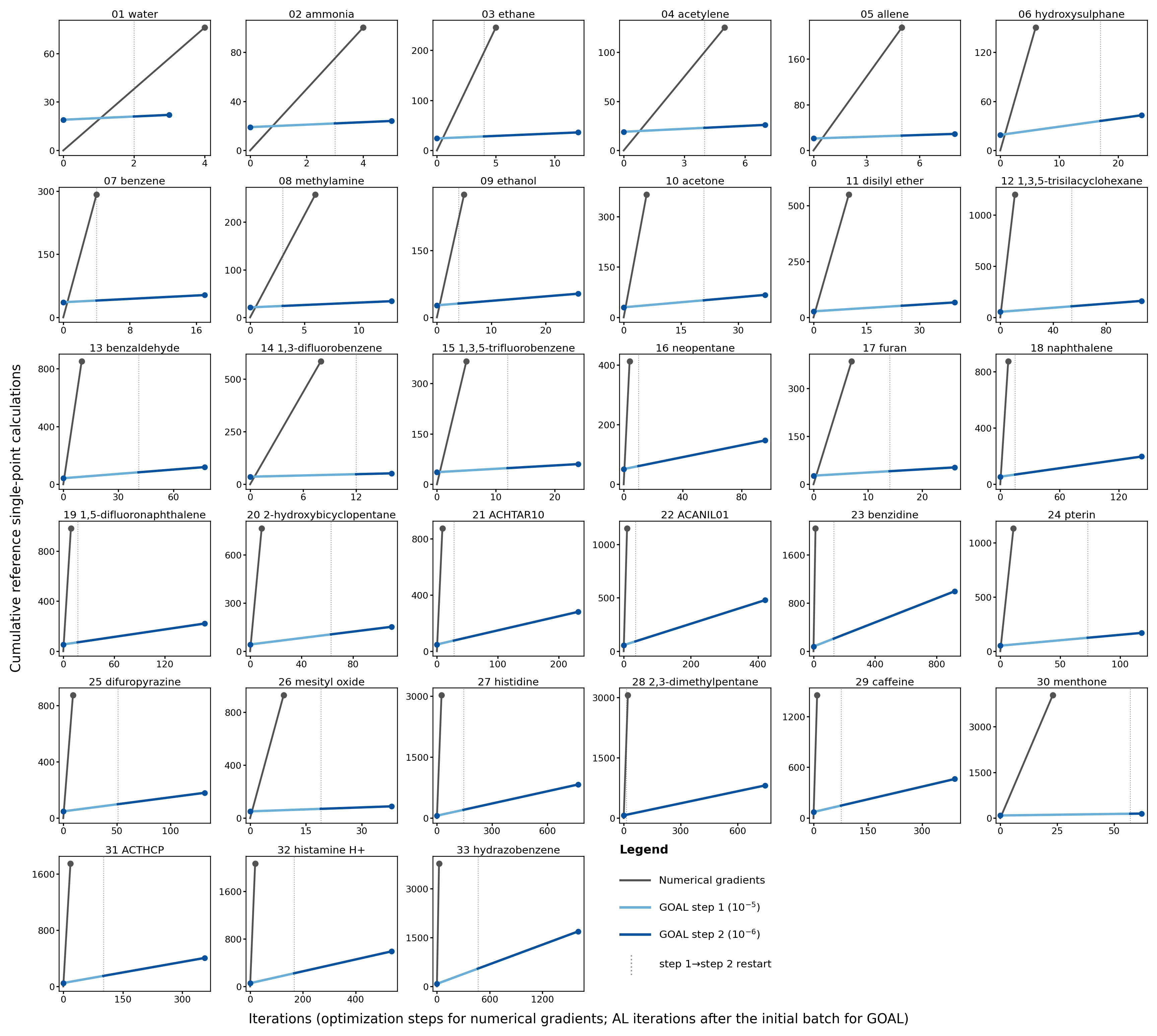}
\caption{Cumulative target single-point calculations versus iteration count for all 33 e-Baker molecules (B3LYP/6-31G*): numerical gradients (gray) versus the default two-step GOAL protocol (blue). For numerical gradients, each optimization step costs $6N_{\text{atom}}+1$ single points. For GOAL, iteration~0 labels the initial training batch of $N_0=\max(20,3N_{\text{atom}}+1)$ points, and each subsequent acquisition adds one target energy. The count starts at $N_0-1$ because the starting geometry is excluded. The horizontal axis counts optimization steps for numerical gradients and acquisitions for GOAL. Light blue shows GOAL step 1 ($E_{\text{th}}=10^{-5}$~hartree) and dark blue shows GOAL step 2 ($E_{\text{th}}=10^{-6}$~hartree), with the vertical dotted line marking the step~1$\to$step~2 restart. Each $y$ axis is scaled to the numerical-gradient cost of the corresponding molecule; the endpoint counts match Table~\ref{tab:s1}.}
\label{fig:ebaker_sp_iter}
\end{figure}

\sisubsection{Refinement via re-active learning}

To further improve the quality of the ML surrogate gradients near the optimized geometry, we explore a re-active-learning (re-AL) protocol. Starting from the equilibria obtained in the original AL stages, we perform two independent rounds of refinement, each consisting of a loose and a tight stage: stage~1 (S1L/S1T) refines the equilibrium of the first step of the two-step protocol (the $E_{\text{th}}=10^{-5}$ column of Figure~\ref{fig:all_thresholds}a), whereas stage~2 (S2L/S2T) refines the equilibrium of its tight-refinement step (the $10^{-5}\to10^{-6}$ column of Figure~\ref{fig:all_thresholds}a). In the loose stages (S1L and S2L: $E_{\text{th}}=10^{-5}$~hartree), points from the preceding stage lying within 0.002~\AA{} of the starting equilibrium are reused and up to $3N_{\text{atom}}+1$ random points are sampled to regenerate the training set, whereas the tight stages (S1T and S2T: $E_{\text{th}}=10^{-6}$~hartree) reuse all points of the corresponding loose stage, supplemented by up to 20 additional random points if fewer than $3N_{\text{atom}}+1$ points lie within 0.001~\AA{} of the starting geometry, and are thus ten times tighter. These two cutoffs refer to the root-mean-square displacement per Cartesian component without alignment. If a stage does not converge within the iteration cap (400 iterations by default, raised dynamically up to 800 for stages restarted from a longer preceding run), the optimization is retried once with the final KREG model and, if it still fails, falls back to the equilibrium of the preceding stage. The re-AL refinement is applied to all 33 e-Baker molecules.

Figure~\ref{fig:real_boxplots} summarizes for each stage the per-molecule distributions of the single-point cost, the RMSD relative to the analytical-gradient reference, the energy difference, and the RMS of the target-method gradient at the final structure.  For the structures that converged at each re-AL stage, the median analytical target-gradient RMS decreases from $3.2\times10^{-4}$~hartree/\AA{} in S1L to $1.2\times10^{-4}$~hartree/\AA{} in S1T, and from $2.4\times10^{-4}$~hartree/\AA{} in S2L to $1.1\times10^{-4}$~hartree/\AA{} in S2T (Figure~\ref{fig:real_boxplots}d). Panel~(d) uses the same re-AL geometries as the energy comparison in panel~(c).  Among the 28 molecules with converged S2T geometries, the median RMSD was 0.0018~\AA{} before re-AL (GOAL step~2) and 0.0010~\AA{} after S2T. On these same molecules, the median estimated target single-point count rose from 20\% to 49\% of the numerical-gradient count, and S2T exceeded the numerical-gradient count in three cases.

Thirteen stages hit the iteration cap and were retried once with the final KREG model; eleven of them remained non-converged (marked as uncertain) and are excluded from the statistics in Figure~\ref{fig:real_boxplots} (the other two, 12~S1T and 33~S2T, converged upon the retry): 22~(S2T), 23~(S1T), 27~(S1T/S2T), 28~(S1T/S2T), 29~(S1T/S2T), 30~(S1T/S2T), and 33~(S1T). Because each tight stage starts from the corresponding loose-stage equilibrium, any stage whose prerequisite geometry did not converge is also regarded as non-converged even if its own AL loop terminated. For these cases the \texttt{eqmol.json} file is flagged as \texttt{uncertain} and the geometry should not be interpreted as a converged stationary point; we mark them as NC (not converged) in the per-molecule tables rather than reporting potentially misleading metrics.

At S2T, the energies of methylamine (8) and benzidine (23) were 5.8 and 2.5~kcal/mol below their respective analytical-gradient references, with RMSDs of 0.250 and 0.122~\AA{}. Excluding these two molecules reduces the mean S2T RMSD from 0.0164 to 0.0034~\AA{}. For disilyl ether (11), the S1L geometry differed from the reference by 0.101~\AA{} in RMSD and only 0.01~kcal/mol in energy.

\begin{figure}[!htbp]
\centering
\includegraphics[width=0.9\textwidth]{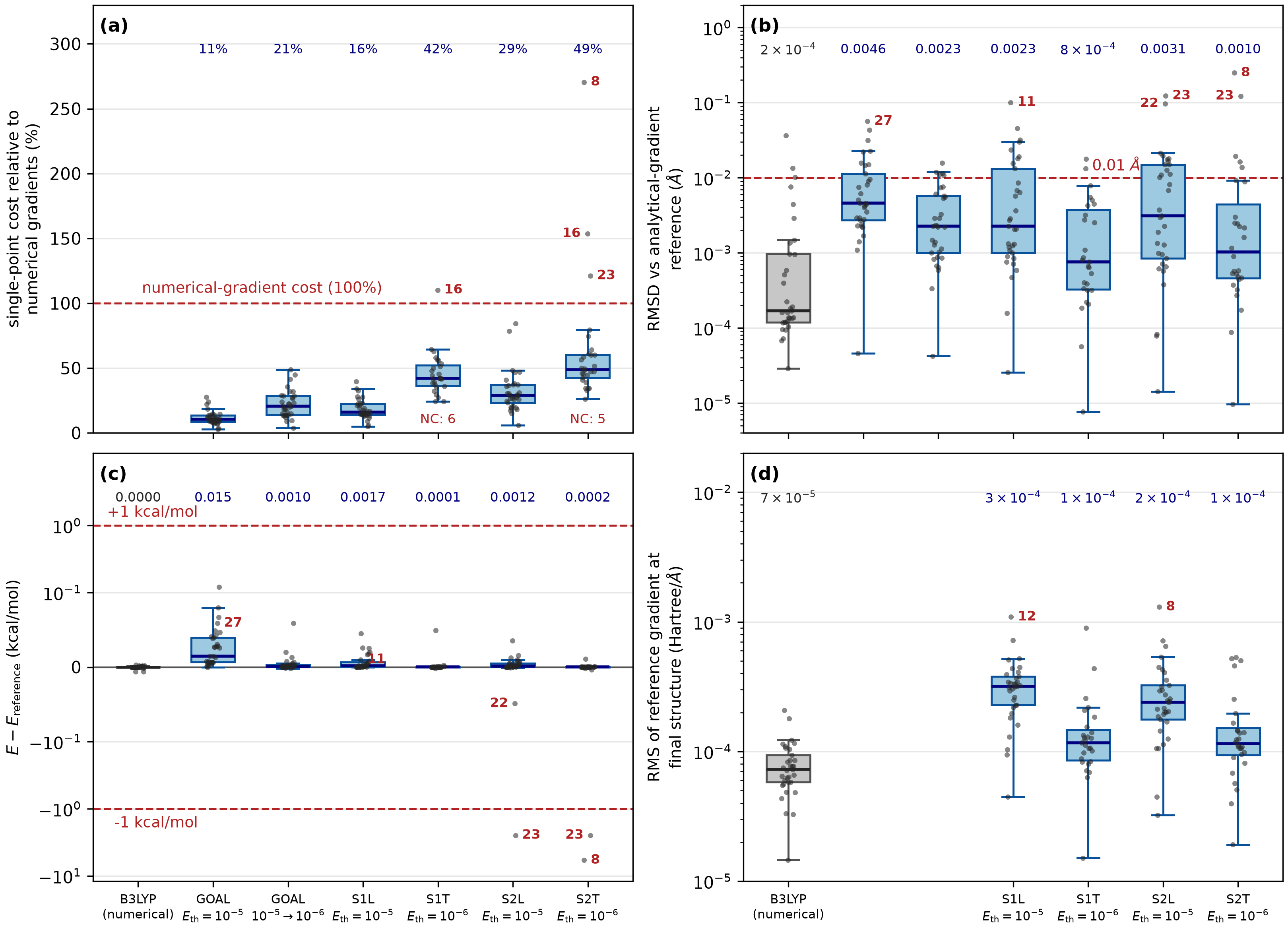}
\caption{Re-AL refinement of the e-Baker set (33 molecules, B3LYP/6-31G*): per-molecule distributions of (a)~the cumulative number of target single-point calculations relative to numerical-gradient optimization (100\% = numerical-gradient cost, estimated as (number of optimization steps)~$\times$~$(6N_{\text{atom}}+1)$; each refinement stage includes the cost of its predecessor stages, i.e.\ S1L/S1T include GOAL step 1 ($E_{\text{th}}=10^{-5}$~hartree), S2L/S2T include GOAL step 2 ($10^{-5}\to10^{-6}$~hartree), and the tight stages include their loose counterparts), (b)~the RMSD relative to the analytical-gradient reference, (c)~the energy difference relative to the reference optimized structure, with energies evaluated at the target level, and (d)~the RMS of the target-method gradient evaluated at the final structure.  Panel~(d) uses the same converged re-AL structures as panel~(c). The two starting GOAL stages are shown in panels~(a)--(c). The gray column shows the numerical-gradient optimization results. The two starting stages are GOAL steps 1 and 2 of the default two-step protocol (columns $10^{-5}$ and $10^{-5}\to10^{-6}$ of Figure~\ref{fig:all_thresholds}); S1L/S1T refine the step-1 equilibrium and S2L/S2T refine the step-2 equilibrium. Boxes span the interquartile range over the converged molecules with the median marked and its value given above each box; whiskers follow the 1.5$\times$IQR rule; dots are the individual molecules; non-converged stages are excluded, and their number per column is given in (a) (columns without an NC label have no failures). Red indices mark the runs with RMSD $>0.05$~\AA{}, the runs exceeding the numerical-gradient cost in (a), and the runs with target-gradient RMS $>10^{-3}$~hartree/\AA{} in (d).}
\label{fig:real_boxplots}
\end{figure}

\FloatBarrier
\sisection{A24 noncovalent complexes}

We used the geometries obtained with analytical gradients from the A24 starting geometries as references throughout (Tables~\ref{tab:s9}--\ref{tab:s11} and Figure~\ref{fig:a24_full}). To assess how much the GOAL geometries change upon further optimization, we also started separate analytical-gradient optimizations from the final GOAL geometries. Under standard convergence criteria, the RMSD between the structures before and after reoptimization was below 0.01~\AA{} for 19 of the 24 complexes with two-step GOAL and 21 with three-step GOAL (Table~\ref{tab:s12}). For the ethyne dimer, reoptimization of the two-step GOAL geometry lowered the energy by only 0.0003~kcal/mol (Table~\ref{tab:s13}). A small displacement upon reoptimization alone does not establish that a structure is a minimum.

\begin{table}[!htbp]
\centering
\footnotesize
\setlength{\tabcolsep}{6pt}
\caption{Number of single-point calculations for geometry optimization using numerical gradients or GOAL with various threshold strategies for the A24 benchmark set. Numerical-gradient cost is estimated as the number of  saved optimization frames (including the starting geometry) multiplied by $(6N_{\text{atom}}+1)$. Thresholds ($E_{\text{th}}$, in hartree): GOAL step 1: $10^{-5}$; GOAL step 2: restart from step 1, $10^{-6}$. The GOAL uses B3LYP-D3BJ/def2-TZVP||GFN2-xTB.}
\label{tab:s9}
\begin{filecontents*}{tables/a24_sp_counts.csv}
complex_index,n_atoms,sp_num,sp_al1,sp_al2
1,7,430,24,43
2,6,259,27,28
3,6,185,21,26
4,4,200,23,25
5,8,343,30,38
6,7,258,23,29
7,9,495,50,57
8,8,343,35,48
9,8,441,33,64
10,9,880,53,120
11,10,305,43,47
12,8,343,26,43
13,10,427,49,53
14,12,657,40,68
15,11,335,38,46
16,9,660,49,54
17,13,632,39,39
18,13,632,41,44
19,10,427,33,35
20,6,111,21,23
21,7,215,24,28
22,10,732,81,88
23,12,803,87,137
24,8,735,116,125
\end{filecontents*}
\csvreader[
  head to column names,
  tabular={*{5}{c}},
  table head={\toprule\multicolumn{5}{c}{Number of single-point calculations}\\\midrule \makecell{Complex\\index} & N$_{\text{atoms}}$ & \makecell{B3LYP\\(numerical)} & \makecell{GOAL step 1\\($E_{\text{th}}=10^{-5}$)} & \makecell{GOAL step 2\\(from step 1,\\$E_{\text{th}}=10^{-6}$)} \\\midrule},
  late after line=\\,
  late after last line=\\\bottomrule
]{tables/a24_sp_counts.csv}{}{\csvlinetotablerow}
\end{table}

\begin{table}[!htbp]
\centering
\footnotesize
\setlength{\tabcolsep}{6pt}
\caption{RMSD of optimized geometries relative to the analytical-gradient reference geometries for the A24 benchmark set, in Angstrom. The GOAL uses B3LYP-D3BJ/def2-TZVP||GFN2-xTB.}
\label{tab:s10}
\begin{filecontents*}{tables/a24_rmsd.csv}
complex_index,n_atoms,rmsd_num,rmsd_al1,rmsd_al2
1,7,0.00221729,0.0141881,0.0131163
2,6,0.00191967,0.0025075,0.00216404
3,6,6.36959e-05,0.0133926,0.00282782
4,4,0.00260979,0.0140068,0.0135805
5,8,0.000152404,0.0185282,0.00487052
6,7,0.000975201,0.00719234,0.00657941
7,9,0.00341801,0.0115499,0.0122707
8,8,0.00262312,0.0144134,0.0125023
9,8,0.000371781,0.00543536,0.00238438
10,9,0.013529,0.152958,0.00591742
11,10,0.000209445,0.00261692,0.00262333
12,8,0.000107989,0.0150283,0.00103038
13,10,0.00422587,0.00719268,0.00675707
14,12,0.000119533,0.0164612,0.00566819
15,11,0.0285655,0.0302043,0.0291728
16,9,0.00171039,0.0142233,0.0140592
17,13,0.00319598,0.0238696,0.0241858
18,13,0.000752677,0.0512212,0.0499536
19,10,0.00286367,0.020863,0.0203092
20,6,0.000281676,0.000859379,0.00112662
21,7,8.59112e-05,0.00164972,0.00181232
22,10,0.000204688,0.0143625,0.014237
23,12,0.000353653,0.0118312,0.0124591
24,8,0.000115614,0.318945,0.318718
\end{filecontents*}
\csvreader[
  head to column names,
  before reading={\sisetup{round-mode=places,round-precision=4}},
  tabular={*{5}{c}},
  table head={\toprule\multicolumn{5}{c}{RMSD compared to the reference optimized geometry (Angstrom)}\\\midrule \makecell{Complex\\index} & N$_{\text{atoms}}$ & \makecell{B3LYP\\(numerical)} & \makecell{GOAL step 1\\($E_{\text{th}}=10^{-5}$)} & \makecell{GOAL step 2\\(from step 1,\\$E_{\text{th}}=10^{-6}$)} \\\midrule},
  late after line=\\,
  late after last line=\\\bottomrule
]{tables/a24_rmsd.csv}{}{\csvcoli & \csvcolii & \num{\csvcoliii} & \num{\csvcoliv} & \num{\csvcolv}}
\end{table}

\begin{table}[!htbp]
\centering
\footnotesize
\setlength{\tabcolsep}{6pt}
\caption{Energy difference of optimized geometries relative to the analytical-gradient reference geometries for the A24 benchmark set, in kcal/mol. Energies are evaluated at the target level. The GOAL uses B3LYP-D3BJ/def2-TZVP||GFN2-xTB.}
\label{tab:s11}
\begin{filecontents*}{tables/a24_energy_diffs.csv}
complex_index,n_atoms,de_num,de_al1,de_al2
1,7,0.000125502,0.00338855,0.00125502
2,6,0.000502008,0.00069026,0.000564759
3,6,0,0.00740461,0.00144327
4,4,0.000125502,0.0030748,0.00251004
5,8,0,0.00363955,0.00144327
6,7,6.27509e-05,0.00138052,0.00112952
7,9,0.000188253,0.000815762,0.000564759
8,8,0.000125502,0.00294929,0.000376506
9,8,0,0.0035768,-0.000125502
10,9,0.000564759,0.0510165,0.000564759
11,10,6.2751e-05,-0.000251004,-0.000251004
12,8,6.27509e-05,0.00363955,0.000125502
13,10,-0.000376506,0.00181978,0.00119227
14,12,6.27509e-05,0.00420431,0.000502008
15,11,0.00407881,0.00470632,0.00432982
16,9,0,0.000941264,0.000753011
17,13,0.000376506,0.00614959,0.00608684
18,13,0.000125502,0.00401606,0.00338855
19,10,0,0.00326305,0.00288654
20,6,6.27509e-05,6.27509e-05,0.000313755
21,7,6.2751e-05,0.000251004,6.2751e-05
22,10,0,0.00257279,0.00175703
23,12,6.27509e-05,0.00533383,-6.27509e-05
24,8,6.27509e-05,0.0104794,0.00903614
\end{filecontents*}
\csvreader[
  head to column names,
  before reading={\sisetup{round-mode=places,round-precision=4}},
  tabular={*{5}{c}},
  table head={\toprule\multicolumn{5}{c}{Energy difference compared to the reference optimized geometry (kcal/mol)}\\\midrule \makecell{Complex\\index} & N$_{\text{atoms}}$ & \makecell{B3LYP\\(numerical)} & \makecell{GOAL step 1\\($E_{\text{th}}=10^{-5}$)} & \makecell{GOAL step 2\\(from step 1,\\$E_{\text{th}}=10^{-6}$)} \\\midrule},
  late after line=\\,
  late after last line=\\\bottomrule
]{tables/a24_energy_diffs.csv}{}{\csvcoli & \csvcolii & \num{\csvcoliii} & \num{\csvcoliv} & \num{\csvcolv}}
\end{table}

\begin{table}[!htbp]
\centering
\footnotesize
\setlength{\tabcolsep}{6pt}
\caption{RMSD (\AA{}) between each final GOAL geometry and the geometry obtained by reoptimizing it with analytical gradients at the B3LYP-D3BJ/def2-TZVP level for A24 under standard convergence criteria.}
\label{tab:s12}
\begin{filecontents*}{tables/a24_relaxation.csv}
complex_index,rmsd_opt_al2,de_opt_al2,rmsd_opt_al5,de_opt_al5
1,0.000913318,0.000251004,0.000948,0.000251
2,0.000637782,0.000188253,0.021299,0.00364
3,0.00163821,0.00138052,0.000335,0.000126
4,0.013623,0.00251004,0.000664,0.000502
5,0.00132833,0.00125502,0.002084,0.000941
6,0.00653764,0.00119227,0.000242,0.000126
7,0.000543383,0.000376506,0.000842,0.000628
8,0.000304013,0.000125502,0.000418,0.000314
9,0.000810982,0.000125502,0.004389,0.001694
10,0.000626553,0.000376506,0.113263,0.030999
11,0.001122,0.000313755,0.000833,0.000314
12,0.000234685,6.2751e-05,0.000388,6.3e-05
13,0.0134571,0.00238454,0.001668,0.001381
14,0.000655061,0.000251004,0.000719,0.000565
15,0.0287282,0.00426706,0.001007,0.000377
16,0.000695532,0.000439257,0.000899,0.000314
17,0.024043,0.00614959,0.019798,0.003514
18,0.000613893,0.000251004,0.000806,0.000502
19,0.0205733,0.00282379,0.000836,6.3e-05
20,0.00066936,0.000251004,0.000576,0.000126
21,0.000460023,0.000125502,0.000607,0.000126
22,0.0011876,0.00163152,0.001494,0.002824
23,0.000534358,0.000188253,0.002414,0.005836
24,0.000374603,0.000313755,0.0003,0.000126
\end{filecontents*}
\csvreader[
  before reading={\sisetup{round-mode=places,round-precision=4}},
  tabular={ccc},
  table head={\toprule Complex index & Two-step GOAL & Three-step GOAL \\\midrule},
  late after line=\\,
  late after last line=\\\bottomrule
]{tables/a24_relaxation.csv}{}{\csvcoli & \num{\csvcolii} & \num{\csvcoliv}}
\end{table}

\begin{table}[!htbp]
\centering
\footnotesize
\caption{Decrease in the B3LYP-D3BJ/def2-TZVP energy (kcal/mol) upon reoptimization of the A24 geometries in Table~\ref{tab:s12}, $E_{\mathrm{GOAL}}-E_{\mathrm{reoptimized}}$.}
\label{tab:s13}
\csvreader[
  before reading={\sisetup{round-mode=places,round-precision=5}},
  tabular={ccc},
  table head={\toprule Complex index & Two-step GOAL & Three-step GOAL \\\midrule},
  late after line=\\,
  late after last line=\\\bottomrule
]{tables/a24_relaxation.csv}{}{\csvcoli & \num{\csvcoliii} & \num{\csvcolv}}
\end{table}

Figure~\ref{fig:a24_full} compares both stages of the two-step protocol with numerical-gradient optimization for A24.

\begin{figure}[!htbp]
\centering
\includegraphics[width=0.95\textwidth]{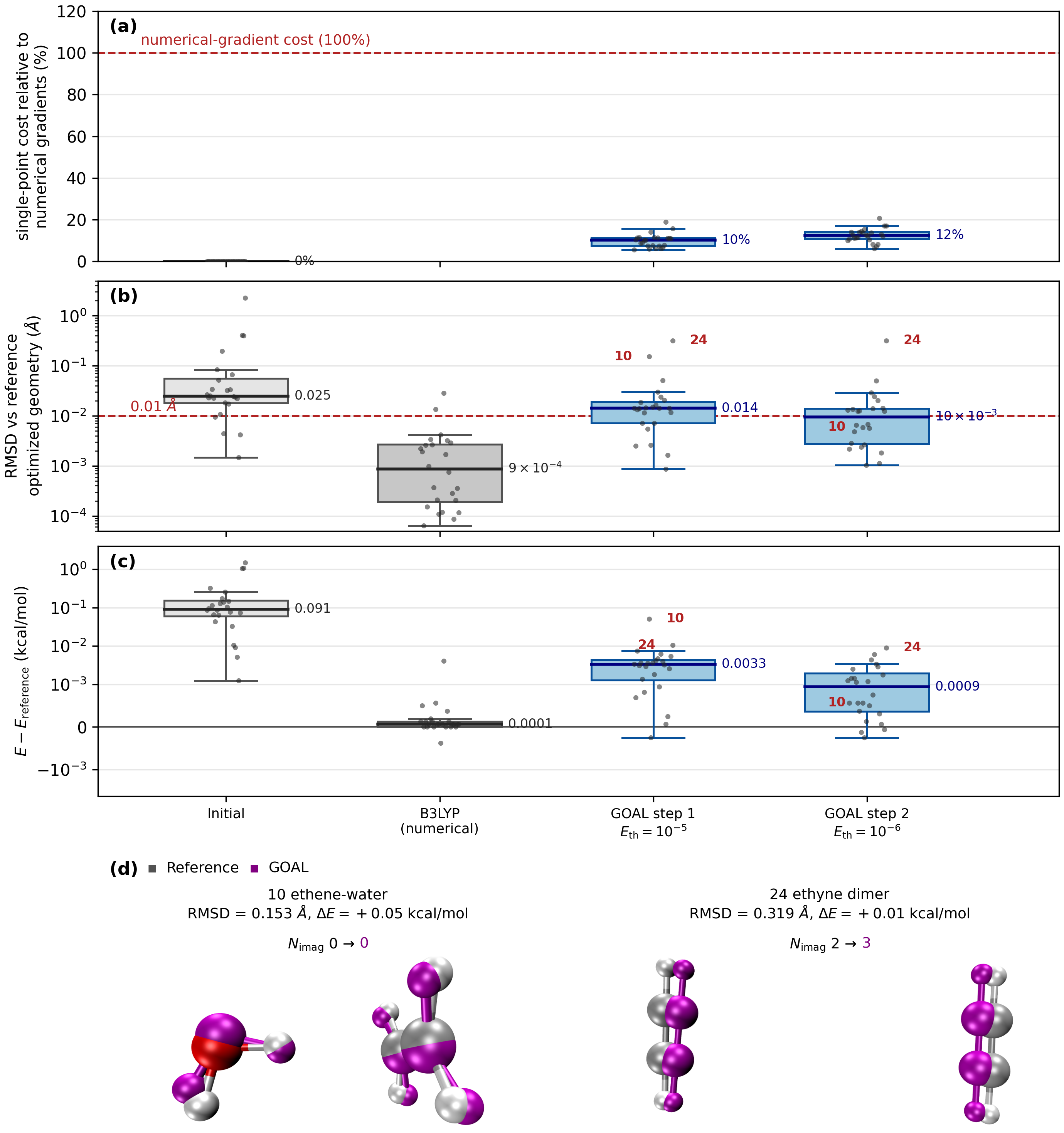}
\caption{Panels (a)--(c) show the same quantities as Figure~\ref{fig:a24_frames}, but with both steps of the two-step protocol shown (GOAL step 1: $E_{\text{th}}=10^{-5}$; GOAL step 2: restart at $E_{\text{th}}=10^{-6}$; the final structure shown in Figure~\ref{fig:a24_frames}). Panel~(d) compares the analytical-gradient reference geometries with the geometries after the first GOAL step for complexes 10 and 24. The ethyne dimer has two imaginary frequencies at the reference geometry and three after the first GOAL step.}
\label{fig:a24_full}
\end{figure}

\sisubsection{A24 benchmark with the standard convergence criteria}

For A24\mbox{\protect\cite{Rezac2013_DescribingNoncovalentInteractions}} we also tested three-step GOAL with the default geomeTRIC convergence thresholds (energy change $1.0\times10^{-6}$, RMS and maximum gradients $3.0\times10^{-4}$ and $4.5\times10^{-4}$, and RMS and maximum displacements $1.2\times10^{-3}$ and $1.8\times10^{-3}$). Across the 24 complexes, three-step GOAL used a mean of 13\% of the estimated numerical-gradient single-point count (Figure~\ref{fig:a24_standard}a). Thirteen GOAL structures were within 0.01~\AA{} RMSD of the analytical-gradient reference from the dataset geometry. For 20 complexes the absolute energy differences were below 0.01~kcal/mol. Against the original analytical-gradient references, the final GOAL geometries for methane--ethene (15) and the ethyne dimer (24) had lower target energies by 0.018 and 1.58~kcal/mol, respectively.

\begin{figure}[!htbp]
\centering
\includegraphics[height=0.70\textheight,keepaspectratio]{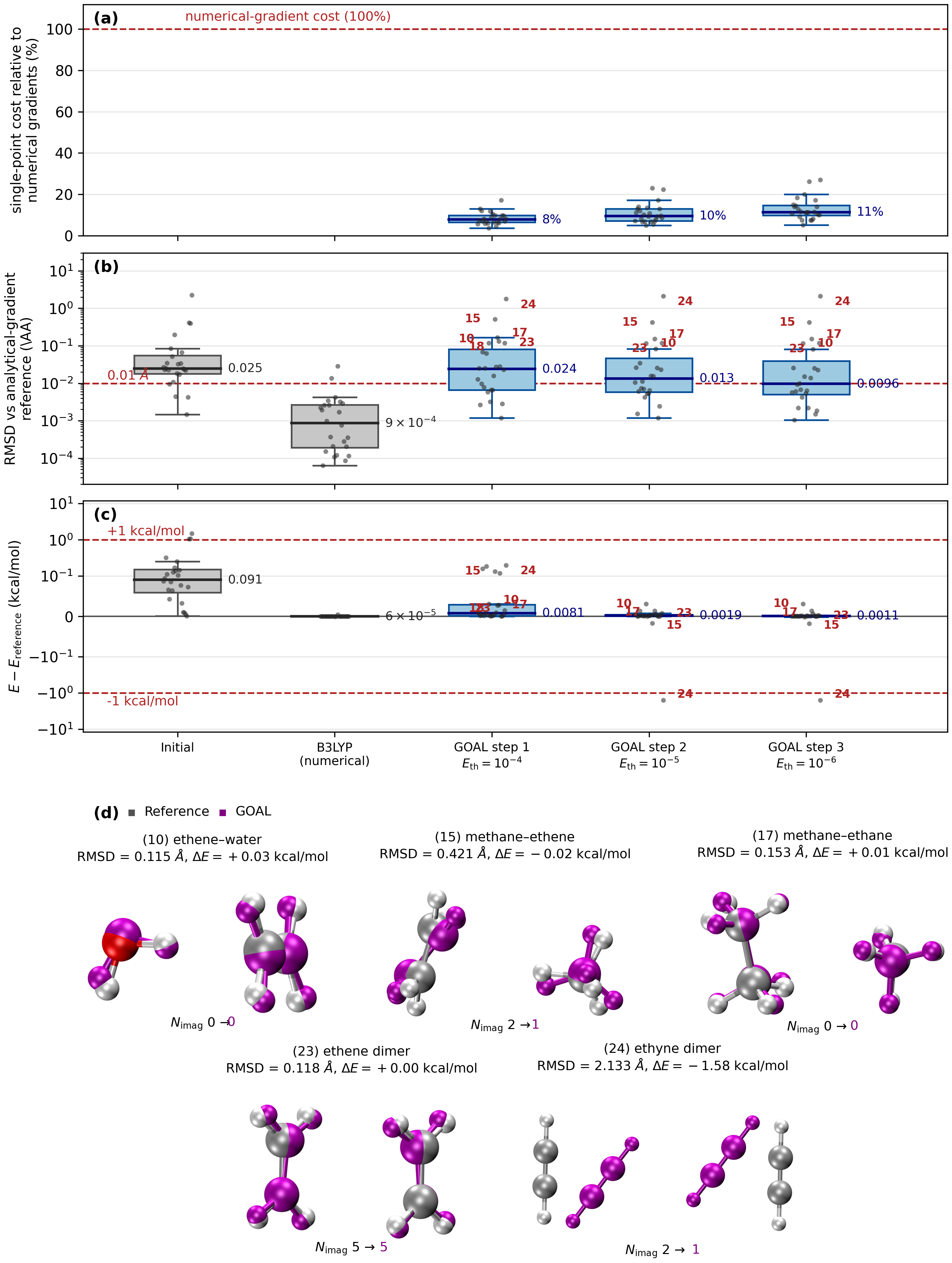}
\caption{GOAL versus numerical gradients on the A24 set (24 noncovalent complexes; target method B3LYP-D3BJ/def2-TZVP$||$GFN2-xTB), for the three-step GOAL protocol (step 1: $E_{\text{th}}=10^{-4}$; step 2: restart from step 1 with $E_{\text{th}}=10^{-5}$; step 3: restart from step 2 with $E_{\text{th}}=10^{-6}$), with the reference geometries optimized under the standard convergence criteria. (a)~Number of target single-point calculations relative to numerical-gradient optimization. (b)~RMSD of the optimized geometries relative to the analytical-gradient reference (log scale). (c)~Energy difference relative to the reference optimized structure, with energies evaluated at the target level (symmetric-log with a linear threshold of 0.1~kcal/mol). Red indices mark the cases with large errors in (b) and (c). (d)~Overlay of the analytical-gradient reference (normal colors) and GOAL-optimized (purple) structures for cases with large errors; $N_{\mathrm{imag}}$ gives the number of imaginary frequencies of the reference and GOAL structures from B3LYP-D3BJ/def2-TZVP frequency calculations.}
\label{fig:a24_standard}
\end{figure}

\sisubsection{Verytight target-method analysis of the A24 set}

\begin{figure}[!htbp]
\centering
\includegraphics[height=0.66\textheight,keepaspectratio]{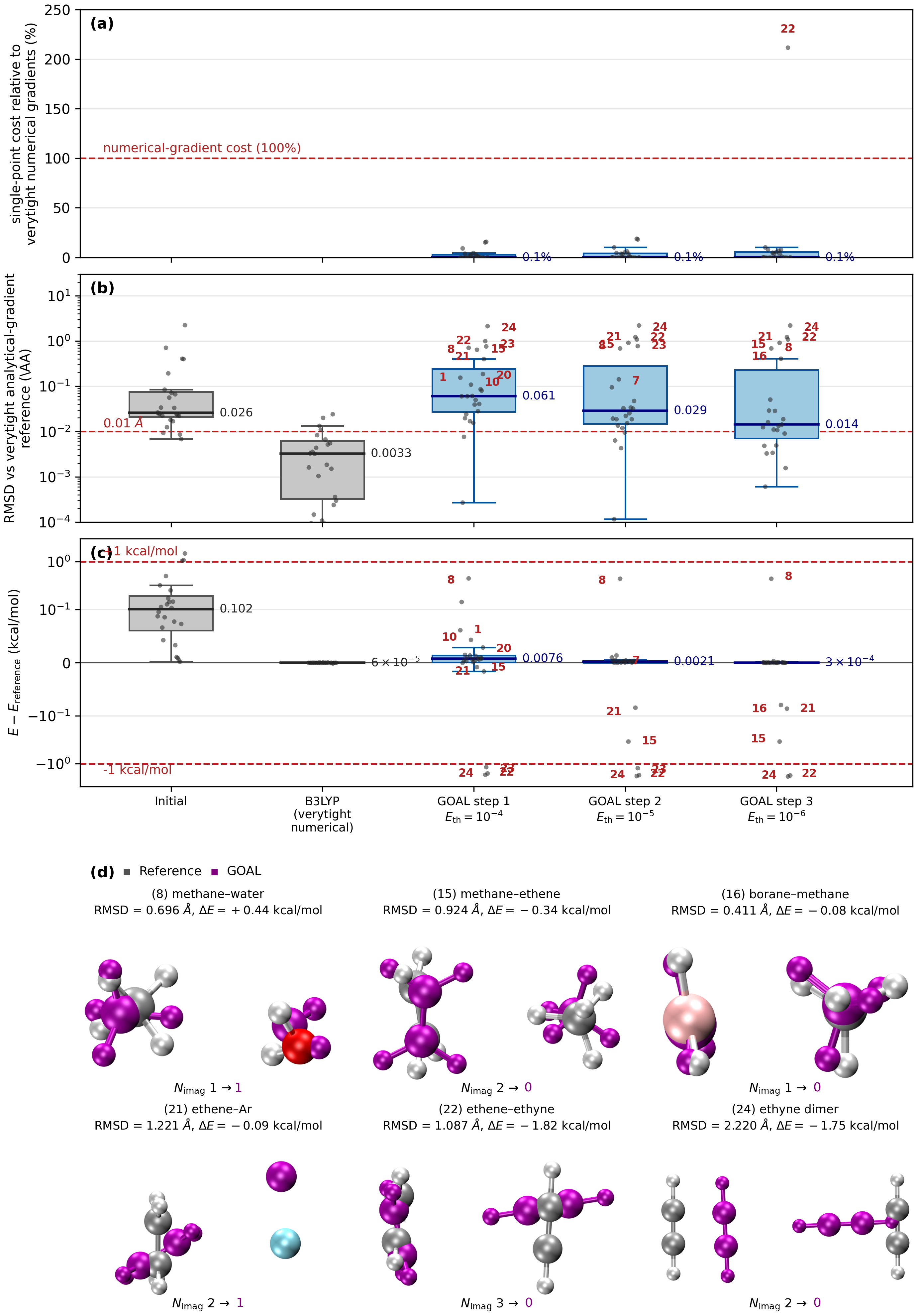}
\caption{GOAL versus numerical gradients on the A24 set (24 noncovalent complexes; target method B3LYP-D3BJ/def2-TZVP$||$GFN2-xTB), for the three-step GOAL protocol (step 1: $E_{\text{th}}=10^{-4}$; step 2: restart from step 1 with $E_{\text{th}}=10^{-5}$; step 3: restart from step 2 with $E_{\text{th}}=10^{-6}$), with the reference geometries optimized under very tight convergence criteria (gau\_verytight in geomeTRIC, up to 5000 optimization steps) and the GOAL runs performed with the same target settings. (a)~Number of target single-point calculations relative to the numerical-gradient optimizations. (b)~RMSD of the optimized geometries relative to the analytical-gradient reference (log scale). (c)~Energy difference relative to the reference optimized structure, with single points at the target level (symmetric-log with a linear threshold of 0.1~kcal/mol). Red indices mark the cases with large errors in (b) and (c). (d)~Overlay of the reference (normal colors) and GOAL-optimized (purple) structures for cases with large errors; $N_{\mathrm{imag}}$ gives the number of imaginary frequencies of the reference and GOAL structures from B3LYP-D3BJ/def2-TZVP frequency calculations.}
\label{fig:a24_vt}
\end{figure}

We repeated the three-step comparison using the \texttt{gau\_verytight} criteria in geomeTRIC and a 5000-step limit. Five analytical-gradient and eight numerical-gradient trajectories with reported endpoints reached the step limit. We used the last available geometries from those runs in the comparison. Complex 18 has no reported numerical-gradient endpoint and complex 23 has no reported GOAL step-3 endpoint (Tables~\ref{tab:vt_sp}--\ref{tab:vt_energy}).

For the 22 complexes with both step-3 GOAL and numerical-gradient counts, the median and mean cumulative GOAL counts were 0.11\% and 12.0\% of the estimated numerical-gradient counts, respectively (Figure~\ref{fig:a24_vt}a). This comparison includes the eight numerical trajectories that reached the step limit. For the 14 paired cases whose numerical trajectories ended before the limit, the median was 4.4\%. Only ethene--ethyne (22) exceeded the estimated numerical-gradient count, using 2068 target evaluations versus 976. Across the other 21 paired cases, the median was 0.104\% and the mean was 2.51\%. Among the 23 reported step-3 GOAL geometries, seven were within 0.01~\AA{} of the corresponding analytical-gradient endpoint and 17 energy differences were below 0.01~kcal/mol in magnitude. Six complexes exceeded 0.1~\AA{} RMSD (Figure~\ref{fig:a24_vt}b--d). Five of those GOAL endpoints had lower energies than their corresponding analytical-gradient endpoints. The reported frequency calculations gave zero imaginary frequencies at four GOAL endpoints (15, 16, 22, and 24) and one at each of the other two (8 and 21). The six corresponding analytical-gradient endpoints each had at least one imaginary frequency.

The very-tight comparisons shown here use the analytical-gradient runs from the dataset starting geometries.

The per-complex values behind Figure~\ref{fig:a24_vt} are collected in
Tables~\ref{tab:vt_sp}--\ref{tab:vt_energy}: the target geometries are
optimized under very tight convergence criteria (gau\_verytight in geomeTRIC,
up to 5000 optimization steps), the GOAL three-step runs use the same
target settings, and the GOAL energies are target-level single points
on the GOAL structures.

\begin{table}[!htbp]
\centering
\footnotesize
\setlength{\tabcolsep}{4pt}
\caption{Number of single-point calculations for geometry optimization using verytight numerical gradients or GOAL with the three-step protocol for the A24 benchmark set. Numerical-gradient cost = (number of optimization frames)~$\times$~$(6N_{\text{atom}}+1)$ from the verytight trajectories. Thresholds ($E_{\text{th}}$, in hartree): GOAL step 1: $10^{-4}$; step 2: restart from step 1, $10^{-5}$; step 3: restart from step 2, $10^{-6}$ (counts are cumulative). The GOAL uses B3LYP-D3BJ/def2-TZVP$||$GFN2-xTB. $^{*}$: the verytight numerical-gradient optimization reached the 5000-step limit without formal convergence. $^{\dagger}$ marks complexes whose analytical-gradient reference reached the step limit. Blank cells indicate unavailable endpoints.}
\label{tab:vt_sp}
\begin{filecontents*}{tables/a24_verytight_sp_counts.csv}
complex_index,n_atoms,sp_num_verytight,sp_al1,sp_al2,sp_al3
1,7,64887,23,36,73
2,6,54945,19,38,51
3,6,259,24,27,27
4,4,105850,22,24,30
5,8,637,25,30,52
6,7,215043$^{*}$,26,41,57
7,9,275055$^{*}$,41,55,68
8,8,245049$^{*}$,27,43,45
9,8,1029,25,41,49
10,9,1485,37,54,60
11,10,111996,41,68,116
12,8,686,31,35,39
13,10,305061$^{*}$,48,53,86
14,12,1095,36,68,74
15$^{\dagger}$,11,2278,36,85,88
16,9,3080,31,41,239
17$^{\dagger}$,13,7110,40,41,53
18,13,,40,56,77
19,10,305061$^{*}$,30,37,78
20$^{\dagger}$,6,185037$^{*}$,19,23,29
21$^{\dagger}$,7,215043$^{*}$,32,51,60
22,10,976,149,186,2068
23,12,949,151,173,
24$^{\dagger}$,8,245049$^{*}$,149,179,202
\end{filecontents*}
\csvreader[
  head to column names,
  tabular={*{6}{c}},
  table head={\toprule\multicolumn{6}{c}{Number of single-point calculations (verytight reference)}\\\midrule \makecell{Complex\\index} & N$_{\text{atoms}}$ & \makecell{B3LYP\\(verytight\\numerical)} & \makecell{GOAL step 1\\($E_{\text{th}}=10^{-4}$)} & \makecell{GOAL step 2\\(from step 1,\\$E_{\text{th}}=10^{-5}$)} & \makecell{GOAL step 3\\(from step 2,\\$E_{\text{th}}=10^{-6}$)} \\\midrule},
  late after line=\\,
  late after last line=\\\bottomrule
]{tables/a24_verytight_sp_counts.csv}{}{\csvlinetotablerow}
\end{table}

\begin{table}[!htbp]
\centering
\footnotesize
\setlength{\tabcolsep}{4pt}
\caption{RMSD of optimized geometries relative to the verytight analytical-gradient reference geometries for the A24 benchmark set, in Angstrom (alignment- and permutation-aware). Initial = the dataset starting structures; numerical = verytight numerical-gradient optimization; GOAL with the three-step protocol at B3LYP-D3BJ/def2-TZVP$||$GFN2-xTB. $^{*}$: the verytight numerical-gradient optimization reached the 5000-step limit; $^{\dagger}$: the verytight analytical-gradient reference reached the limit (the whole row is affected). Blank cells indicate unavailable endpoints.}
\label{tab:vt_rmsd}
\begin{filecontents*}{tables/a24_verytight_rmsd.csv}
complex_index,n_atoms,rmsd_initial,rmsd_num_vs_ref,rmsd_vt_al1,rmsd_vt_al2,rmsd_vt_al3
1,7,0.0266,0.0016,0.1553,0.0962,0.0126
2,6,0.0253,0.0033,0.0600,0.0197,0.0048
3,6,0.0250,0.0001,0.0003,0.0001,0.0006
4,4,0.0341,0.0036,0.0077,0.0064,0.0033
5,8,0.0227,0.0001,0.0198,0.0187,0.0162
6,7,0.0094,0.0033$^{*}$,0.0244,0.0136,0.0294
7,9,0.0847,0.0044$^{*}$,0.0609,0.1434,0.0509
8,8,0.7175,0.0083$^{*}$,0.7170,0.6970,0.6962
9,8,0.0125,0.0010,0.0171,0.0043,0.0034
10,9,0.1954,0.0134,0.1093,0.0120,0.0112
11,10,0.0564,0.0109,0.0611,0.0328,0.0287
12,8,0.0183,0.0001,0.0157,0.0095,0.0050
13,10,0.0720,0.0201$^{*}$,0.0399,0.0224,0.0108
14,12,0.0171,0.0001,0.0501,0.0154,0.0135
15$^{\dagger}$,11,0.0334,0.0068,0.6509,0.9197,0.9238
16,9,0.0666,0.0018,0.0282,0.0255,0.4107
17$^{\dagger}$,13,0.0244,0.0052,0.0413,0.0338,0.0143
18,13,0.0234,,0.0858,0.0189,0.0189
19,10,0.0223,0.0056$^{*}$,0.0806,0.0324,0.0091
20$^{\dagger}$,6,0.0087,0.0015$^{*}$,0.1888,0.0477,0.0016
21$^{\dagger}$,7,0.0069,0.0245$^{*}$,0.4014,1.2213,1.2212
22,10,0.4103,0.0002,1.0058,1.0849,1.0871
23,12,0.3997,0.0004,0.7680,0.7794,
24$^{\dagger}$,8,2.2658,0.0003$^{*}$,2.1538,2.2048,2.2203
\end{filecontents*}
\csvreader[
  head to column names,
  tabular={*{7}{c}},
  table head={\toprule\multicolumn{7}{c}{RMSD vs the verytight reference (Angstrom)}\\\midrule \makecell{Complex\\index} & N$_{\text{atoms}}$ & Initial & \makecell{B3LYP\\(verytight\\numerical)} & \makecell{GOAL step 1\\($E_{\text{th}}=10^{-4}$)} & \makecell{GOAL step 2\\(from step 1,\\$E_{\text{th}}=10^{-5}$)} & \makecell{GOAL step 3\\(from step 2,\\$E_{\text{th}}=10^{-6}$)} \\\midrule},
  late after line=\\,
  late after last line=\\\bottomrule
]{tables/a24_verytight_rmsd.csv}{}{\csvcoli & \csvcolii & \csvcoliii & \csvcoliv & \csvcolv & \csvcolvi & \csvcolvii}
\end{table}

\begin{table}[!htbp]
\centering
\footnotesize
\setlength{\tabcolsep}{4pt}
\caption{Energy difference of optimized geometries relative to the verytight analytical-gradient reference geometries for the A24 benchmark set, in kcal/mol. Energies are evaluated at the target level (single points on the GOAL structures). Initial = the dataset starting structures; numerical = verytight numerical-gradient optimization; GOAL with the three-step protocol at B3LYP-D3BJ/def2-TZVP$||$GFN2-xTB. $^{*}$: the verytight numerical-gradient optimization reached the 5000-step limit; $^{\dagger}$: the verytight analytical-gradient reference reached the limit (the whole row is affected). Blank cells indicate unavailable endpoints.}
\label{tab:vt_energy}
\begin{filecontents*}{tables/a24_verytight_energy.csv}
complex_index,n_atoms,de_initial,de_num_vs_ref,de_vt_al1,de_vt_al2,de_vt_al3
1,7,0.0874,0.0001,0.0616,0.0102,0.0008
2,6,0.0958,0.0002,0.1436,0.0031,0.0005
3,6,0.3234,0.0001,0.0001,0.0000,0.0001
4,4,0.1136,0.0002,0.0053,0.0051,0.0001
5,8,0.0662,0.0000,0.0149,0.0138,0.0010
6,7,0.0428,0.0000$^{*}$,0.0032,0.0003,-0.0003
7,9,0.0855,0.0001$^{*}$,0.0107,0.0033,0.0003
8,8,0.5023,0.0002$^{*}$,0.4514,0.4398,0.4393
9,8,0.1291,0.0001,0.0135,0.0007,0.0008
10,9,0.1722,0.0006,0.0432,0.0028,0.0030
11,10,0.1446,0.0002,0.0071,0.0024,-0.0001
12,8,0.2538,0.0001,0.0011,0.0004,0.0003
13,10,0.1082,0.0004$^{*}$,0.0035,0.0041,0.0006
14,12,0.1466,0.0001,0.0129,0.0013,0.0006
15$^{\dagger}$,11,0.0776,0.0003,-0.0082,-0.3411,-0.3417
16,9,0.0329,0.0000,0.0084,0.0029,-0.0794
17$^{\dagger}$,13,0.0106,0.0005,0.0063,0.0030,0.0007
18,13,0.0092,,0.0103,0.0008,0.0006
19,10,0.0051,0.0001$^{*}$,0.0080,0.0017,0.0001
20$^{\dagger}$,6,0.0017,0.0001$^{*}$,0.0286,0.0035,-0.0001
21$^{\dagger}$,7,0.0733,-0.0010$^{*}$,-0.0163,-0.0841,-0.0862
22,10,1.0508,0.0000,-1.6970,-1.8130,-1.8195
23,12,1.0873,0.0001,-1.1689,-1.2193,
24$^{\dagger}$,8,1.4826,0.0001$^{*}$,-1.5996,-1.7324,-1.7542
\end{filecontents*}
\csvreader[
  head to column names,
  tabular={*{7}{c}},
  table head={\toprule\multicolumn{7}{c}{Energy difference vs the verytight reference (kcal/mol)}\\\midrule \makecell{Complex\\index} & N$_{\text{atoms}}$ & Initial & \makecell{B3LYP\\(verytight\\numerical)} & \makecell{GOAL step 1\\($E_{\text{th}}=10^{-4}$)} & \makecell{GOAL step 2\\(from step 1,\\$E_{\text{th}}=10^{-5}$)} & \makecell{GOAL step 3\\(from step 2,\\$E_{\text{th}}=10^{-6}$)} \\\midrule},
  late after line=\\,
  late after last line=\\\bottomrule
]{tables/a24_verytight_energy.csv}{}{\csvcoli & \csvcolii & \csvcoliii & \csvcoliv & \csvcolv & \csvcolvi & \csvcolvii}
\end{table}

\FloatBarrier
\needspace{0.5\textheight}
\sisection{MGBL19 bond lengths}

\begin{table}[H]
\centering
\small
\setlength{\tabcolsep}{4pt}
\caption{Signed bond-length differences $\Delta r = r(\mathrm{GOAL}) - r(\mathrm{numerical})$ (in \AA) on the MGBL19 dataset\cite{Zhao2006_NewLocalDensity} for the two-step GOAL protocol at the DLPNO-CCSD(T)/cc-pVTZ$||$B3LYP-D3BJ/def2-TZVP and CCSD(T)/cc-pVTZ$||$B3LYP-D3BJ/def2-TZVP levels (GOAL steps 1 and 2 at each level). Differences are computed at full precision from the optimized structures; positive values indicate a longer bond in GOAL than with numerical gradients. Summary rows report the mean, mean absolute difference, RMSE, and maximum absolute difference over the 19 bonds.}
\label{tab:1}
\begin{filecontents*}{tables/MGBL19_diff_two_step.csv}
,,,,,
H$_{2}$,H--H,-0.0000 ,-0.0000 ,-0.0004 ,+0.0000 
CH$_{4}$,C--H,-0.0007 ,-0.0010 ,+0.0000 ,+0.0001 
NH$_{3}$,N--H,+0.0027 ,-0.0001 ,-0.0010 ,+0.0006 
H$_{2}$O,O--H,+0.0003 ,+0.0001 ,-0.0001 ,+0.0001 
HF,F--H,+0.0014 ,-0.0000 ,+0.0001 ,+0.0000 
CO,C--O,-0.0003 ,-0.0001 ,-0.0000 ,+0.0000 
N$_{2}$,N--N,-0.0002 ,-0.0000 ,-0.0001 ,-0.0001 
F$_{2}$,F--F,-0.0008 ,-0.0002 ,+0.0001 ,-0.0002 
C$_{2}$H$_{2}$,C--H,-0.0002 ,-0.0000 ,-0.0002 ,-0.0002 
C$_{2}$H$_{2}$,C--C,-0.0001 ,-0.0003 ,-0.0001 ,-0.0001 
HCN,C--H,-0.0001 ,-0.0000 ,-0.0001 ,-0.0003 
HCN,C--N,-0.0000 ,-0.0001 ,-0.0000 ,-0.0001 
H$_{2}$CO,C--H,-0.0007 ,-0.0006 ,+0.0001 ,-0.0000 
H$_{2}$CO,C--O,+0.0001 ,+0.0000 ,-0.0000 ,-0.0001 
CO$_{2}$,C--O,-0.0004 ,-0.0007 ,-0.0000 ,-0.0000 
N$_{2}$O,N--N,-0.0059 ,-0.0017 ,-0.0000 ,-0.0000 
N$_{2}$O,N--O,-0.0014 ,+0.0002 ,-0.0000 ,-0.0000 
OH,O--H,+0.0009 ,+0.0009 ,-0.0000 ,+0.0002 
Cl$_{2}$,Cl--Cl,-0.0000 ,-0.0002 ,-0.0033 ,-0.0000 
Mean $\Delta r$,,-0.0003 ,-0.0002 ,-0.0003 ,-0.0000 
Mean $|\Delta r|$,,+0.0009 ,+0.0003 ,+0.0003 ,+0.0001 
RMSE,,+0.0016 ,+0.0006 ,+0.0008 ,+0.0002 
Max $|\Delta r|$,,+0.0059 ,+0.0017 ,+0.0033 ,+0.0006 
\end{filecontents*}
\csvreader[
  head to column names,
  tabular={*{6}{c}},
  table head={\toprule\multicolumn{6}{c}{GOAL $-$ numerical-gradient bond-length difference (Angstrom, two-step protocol)}\\\midrule Molecule & Bond & \makecell{DLPNO step 1\\($E_{\text{th}}=10^{-5}$)} & \makecell{DLPNO step 2\\(from step 1,\\$E_{\text{th}}=10^{-6}$)} & \makecell{CCSD(T) step 1\\($E_{\text{th}}=10^{-5}$)} & \makecell{CCSD(T) step 2\\(from step 1,\\$E_{\text{th}}=10^{-6}$)} \\\midrule},
  late after line=\\,
  late after last line=\\\bottomrule
]{tables/MGBL19_diff_two_step.csv}{}{\csvlinetotablerow}
\end{table}

\begin{table}[!htbp]
\centering
\small
\setlength{\tabcolsep}{3pt}
\caption{Signed bond-length differences $\Delta r = r(\mathrm{GOAL}) - r(\mathrm{numerical})$ (in \AA) on the MGBL19 dataset\cite{Zhao2006_NewLocalDensity} for the three-step GOAL protocol at the DLPNO-CCSD(T)/cc-pVTZ$||$B3LYP-D3BJ/def2-TZVP and CCSD(T)/cc-pVTZ$||$B3LYP-D3BJ/def2-TZVP levels (GOAL steps 1--3 at each level). Differences are computed at full precision from the optimized structures; positive values indicate a longer bond in GOAL than with numerical gradients. Summary rows report the mean, mean absolute difference, RMSE, and maximum absolute difference over the 19 bonds.}
\label{tab:mgbl19_3step}
\resizebox{\textwidth}{!}{%
\begin{filecontents*}{tables/MGBL19_diff_three_step.csv}
,,,,,,,
H$_{2}$,H--H,-0.0005 ,-0.0000 ,+0.0002 ,-0.0011 ,-0.0000 ,+0.0000 
CH$_{4}$,C--H,-0.0006 ,-0.0002 ,-0.0008 ,+0.0002 ,+0.0002 ,+0.0001 
NH$_{3}$,N--H,-0.0029 ,-0.0001 ,-0.0001 ,+0.0030 ,+0.0018 ,+0.0006 
H$_{2}$O,O--H,-0.0060 ,-0.0010 ,+0.0000 ,+0.0003 ,+0.0002 ,+0.0007 
HF,F--H,+0.0026 ,-0.0000 ,-0.0000 ,+0.0002 ,+0.0002 ,+0.0002 
CO,C--O,+0.0001 ,+0.0000 ,-0.0001 ,-0.0133 ,-0.0043 ,+0.0002 
N$_{2}$,N--N,-0.0011 ,+0.0001 ,-0.0000 ,-0.0129 ,-0.0129 ,+0.0007 
F$_{2}$,F--F,-0.0017 ,+0.0005 ,-0.0003 ,-0.0130 ,-0.0000 ,-0.0000 
C$_{2}$H$_{2}$,C--H,-0.0002 ,-0.0000 ,+0.0010 ,-0.0010 ,-0.0014 ,-0.0005 
C$_{2}$H$_{2}$,C--C,-0.0001 ,-0.0002 ,+0.0001 ,-0.0129 ,+0.0006 ,+0.0019 
HCN,C--H,+0.0001 ,-0.0000 ,-0.0000 ,-0.0029 ,-0.0029 ,-0.0041 
HCN,C--N,+0.0000 ,+0.0000 ,+0.0000 ,-0.0102 ,-0.0016 ,-0.0008 
H$_{2}$CO,C--H,-0.0005 ,-0.0005 ,-0.0009 ,+0.0013 ,+0.0017 ,+0.0011 
H$_{2}$CO,C--O,-0.0005 ,-0.0005 ,-0.0004 ,-0.0092 ,-0.0083 ,+0.0004 
CO$_{2}$,C--O,-0.0001 ,+0.0005 ,-0.0000 ,-0.0002 ,-0.0004 ,-0.0001 
N$_{2}$O,N--N,-0.0014 ,-0.0008 ,-0.0009 ,+0.0021 ,+0.0005 ,+0.0001 
N$_{2}$O,N--O,+0.0001 ,+0.0008 ,+0.0005 ,-0.0005 ,-0.0001 ,-0.0001 
OH,O--H,-0.0065 ,-0.0013 ,-0.0018 ,+0.0142 ,+0.0008 ,+0.0012 
Cl$_{2}$,Cl--Cl,-0.0024 ,+0.0009 ,+0.0004 ,-0.0043 ,-0.0006 ,+0.0003 
Mean $\Delta r$,,-0.0011 ,-0.0001 ,-0.0002 ,-0.0032 ,-0.0014 ,+0.0001 
Mean $|\Delta r|$,,+0.0014 ,+0.0004 ,+0.0004 ,+0.0054 ,+0.0020 ,+0.0007 
RMSE,,+0.0024 ,+0.0006 ,+0.0006 ,+0.0076 ,+0.0038 ,+0.0012 
Max $|\Delta r|$,,+0.0065 ,+0.0013 ,+0.0018 ,+0.0142 ,+0.0129 ,+0.0041 
\end{filecontents*}
\csvreader[
  head to column names,
  tabular={*{8}{c}},
  table head={\toprule\multicolumn{8}{c}{GOAL $-$ numerical-gradient bond-length difference (Angstrom, three-step protocol)}\\\midrule Molecule & Bond & \makecell{DLPNO step 1\\($E_{\text{th}}=10^{-4}$)} & \makecell{DLPNO step 2\\(from step 1,\\$E_{\text{th}}=10^{-5}$)} & \makecell{DLPNO step 3\\(from step 2,\\$E_{\text{th}}=10^{-6}$)} & \makecell{CCSD(T) step 1\\($E_{\text{th}}=10^{-4}$)} & \makecell{CCSD(T) step 2\\(from step 1,\\$E_{\text{th}}=10^{-5}$)} & \makecell{CCSD(T) step 3\\(from step 2,\\$E_{\text{th}}=10^{-6}$)} \\\midrule},
  late after line=\\,
  late after last line=\\\bottomrule
]{tables/MGBL19_diff_three_step.csv}{}{\csvlinetotablerow}%
}%
\end{table}

For Cl$_2$, the three-step GOAL procedure shows the same discrepancy with experiment as the two-step protocol (Figure~\ref{fig:mgbl19_3step}).

\begin{figure}[!htbp]
\centering
\includegraphics[width=0.9\textwidth]{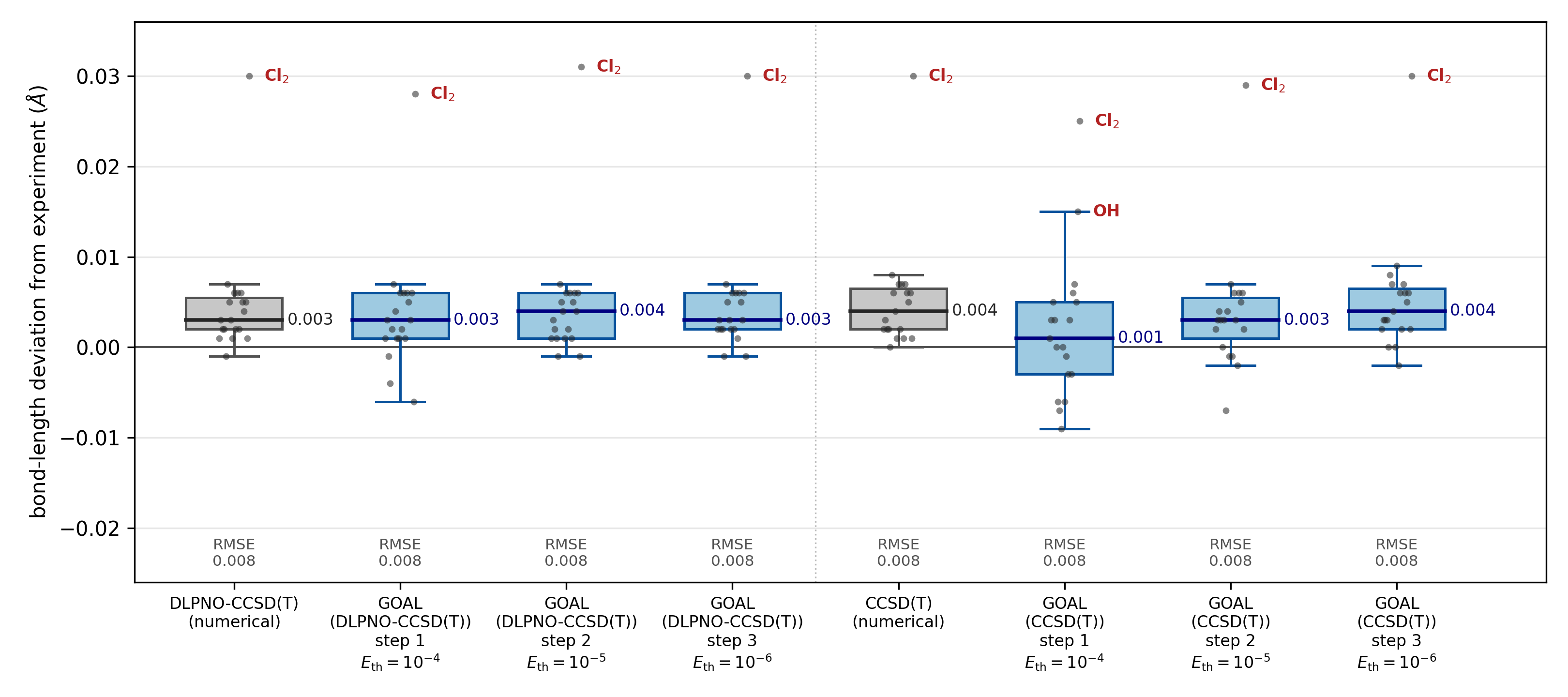}
\caption{MGBL19 benchmark: deviation of optimized bond lengths from experimental values at the DLPNO-CCSD(T)/cc-pVTZ$||$B3LYP-D3BJ/def2-TZVP and CCSD(T)/cc-pVTZ$||$B3LYP-D3BJ/def2-TZVP levels, for the three-step GOAL protocol at each level (step 1: single step, $E_{\text{th}}=10^{-4}$; step 2: restart from step 1, $E_{\text{th}}=10^{-5}$; step 3: restart from step 2, $E_{\text{th}}=10^{-6}$). Boxes span the interquartile range over the 19 bonds with the median marked; per-column RMSE is given below the boxes. Red labels mark the bonds with $|$deviation$| \geq 0.01$~\AA{} (the Cl--Cl bond of Cl$_2$ in all columns, and the O--H bond of OH in the loose CCSD(T) step 1 column).}
\label{fig:mgbl19_3step}
\end{figure}

Figure~\ref{fig:mgbl19_full} shows the bond-length deviations for both stages of the two-step protocol. Figure~\ref{fig:cl2_pes_scan} shows the energy profiles along the Cl--Cl bond coordinate.

\begin{figure}[!htbp]
\centering
\includegraphics[width=0.9\textwidth]{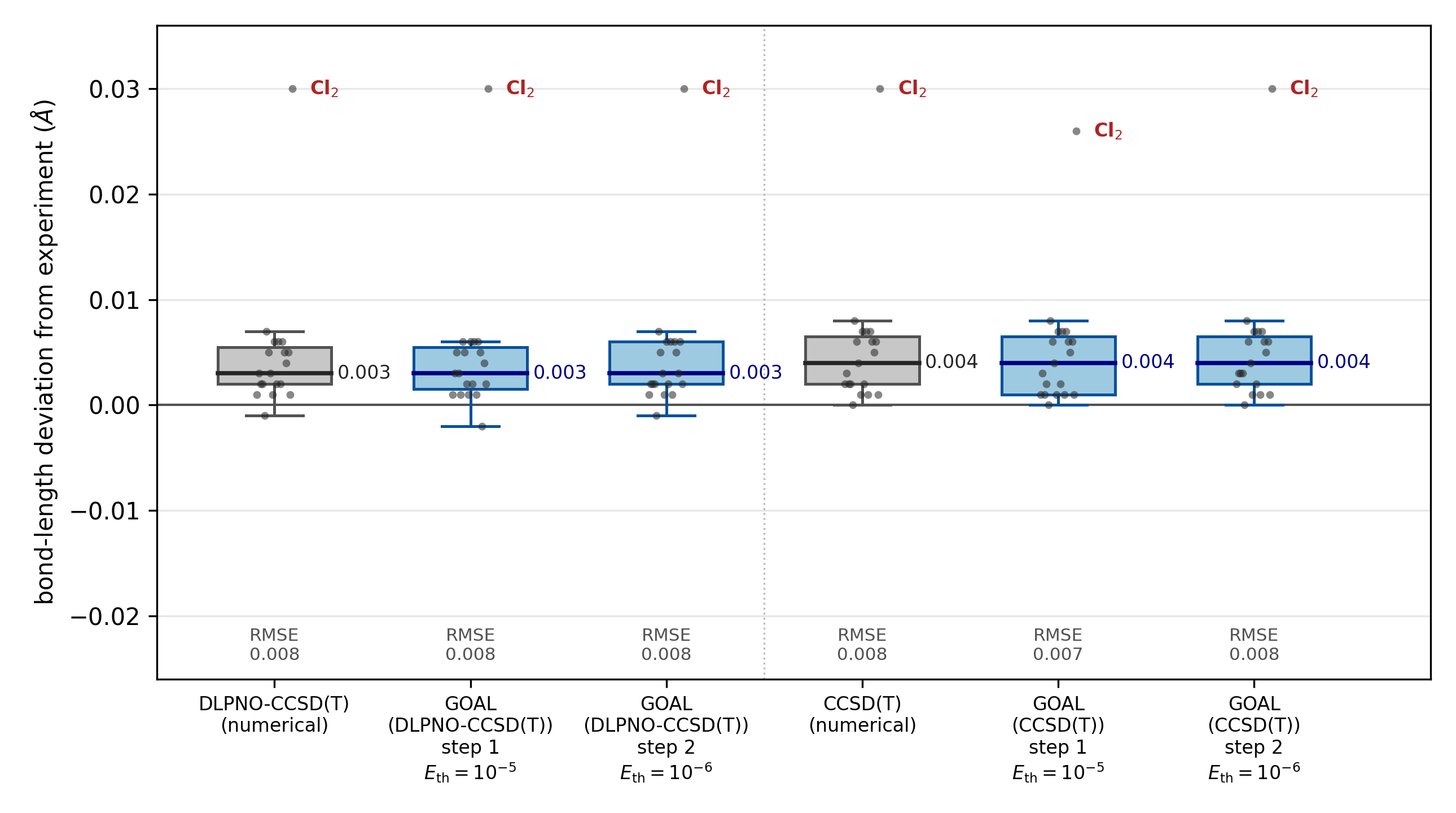}
\caption{Deviations from experiment for the 19 bond lengths in Figure~\ref{fig:mgbl19} after numerical-gradient optimization and each GOAL step ($E_{\mathrm{th}}=10^{-5}$ and $10^{-6}$~hartree). Boxes span the interquartile range with the median marked. Whiskers follow the $1.5\times$ interquartile range rule. Dots represent individual bonds. Red labels identify absolute deviations of at least 0.01~\AA{}.}
\label{fig:mgbl19_full}
\end{figure}

\begin{figure}[!htbp]
\centering
\includegraphics[width=0.7\textwidth]{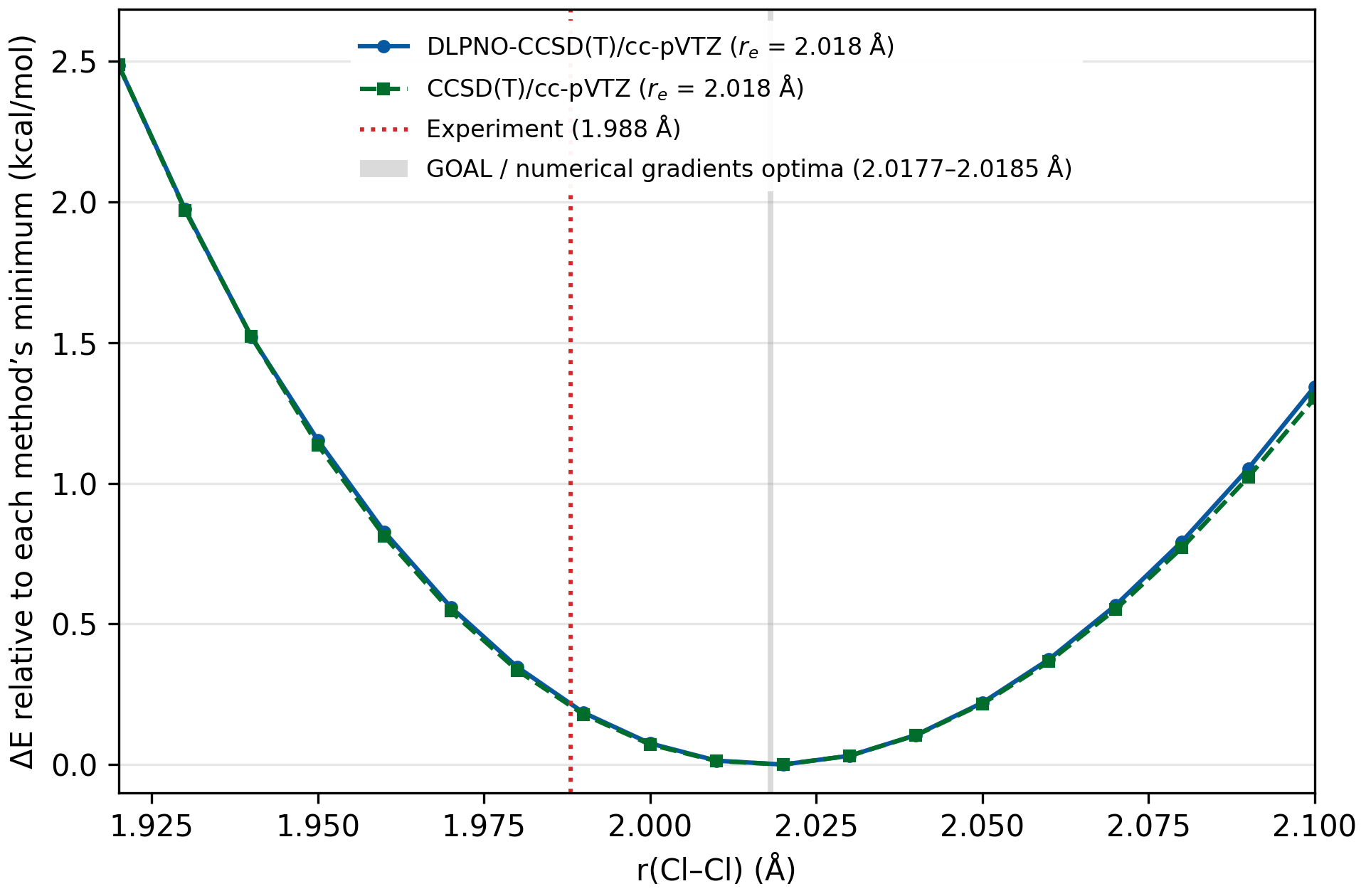}
\caption{Potential energy surface scan of Cl$_2$ at the DLPNO-CCSD(T)/cc-pVTZ (+cc-pVTZ/C, RIJCOSX, TightSCF) and CCSD(T)/cc-pVTZ (TightSCF) levels (ORCA~4.2.0), using the same settings as the geometry optimizations. Relative energies are plotted against the minimum of each method; curves connect the raw single points directly (no fitting), with parabolic fits to the five lowest points (2.000--2.040~\AA) giving $r_e=2.0183$~\AA{} (DLPNO) and $2.0181$~\AA{} (CCSD(T)). The red dotted line marks the experimental bond length (1.988~\AA) and the gray band marks the GOAL and numerical-gradient optimized bond lengths (2.0177--2.0185~\AA), showing that both optimization approaches converge to the true minimum of the underlying PES and that the $+0.030$~\AA{} offset from experiment is intrinsic to the method and basis set.}
\label{fig:cl2_pes_scan}
\end{figure}

\FloatBarrier
\needspace{0.5\textheight}
\sisection{Pericyclic reaction}

Figure~\ref{fig:da_showcase} compares the DFT and GOAL geometries of the reactant complex and both products.

\begin{figure}[H]
\centering
\includegraphics[width=0.95\textwidth]{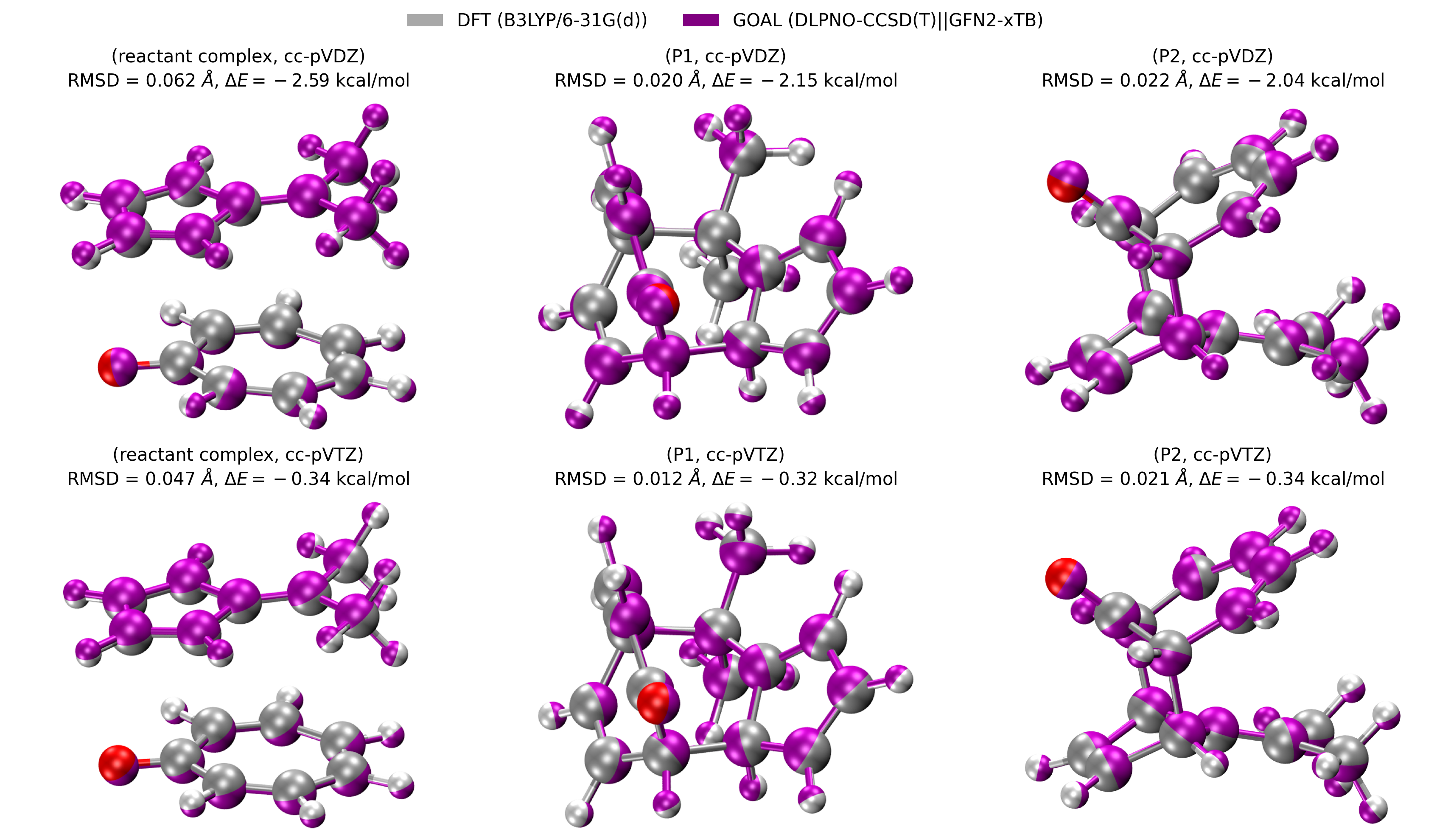}
\caption{Overlay of the B3LYP/6-31G(d)-optimized (normal colors) and GOAL-optimized (purple) structures of the cycloaddition reaction (tropone + 6,6-dimethylfulvene): reactant complex, P1, and P2 at the DLPNO-CCSD(T)/cc-pVDZ$||$GFN2-xTB (top row) and DLPNO-CCSD(T)/cc-pVTZ$||$GFN2-xTB (bottom row) levels. RMSD: alignment with atom matching in MLatom; $\Delta E$ is the GOAL energy estimate at the GOAL geometry minus the DLPNO-CCSD(T) single-point energy at the B3LYP geometry for the indicated basis set.}
\label{fig:da_showcase}
\end{figure}

\FloatBarrier
\needspace{0.5\textheight}
\sisection{Guanine--cytosine complexes}

For the G--C pair, the DLPNO-CCSD(T)/cc-pVDZ single-point formation energies calculated with independently optimized bases differ by 0.096~kcal/mol between the DFT and GOAL geometries. Figure~\ref{fig:gc_energy} compares formation of two G--C pairs and their assembly into the GCGC tetramer. GOAL predicts a tetramer formation energy of $-86.26$~kcal/mol compared with $-85.82$~kcal/mol on the DFT geometries. At identical GOAL geometries, the ML predictions differ from direct DLPNO-CCSD(T)/cc-pVDZ single-point results by 0.006~kcal/mol for the G--C formation energy and 0.015~kcal/mol for the GCGC formation energy.

\begin{figure}[H]
\centering
\includegraphics[width=0.94\textwidth]{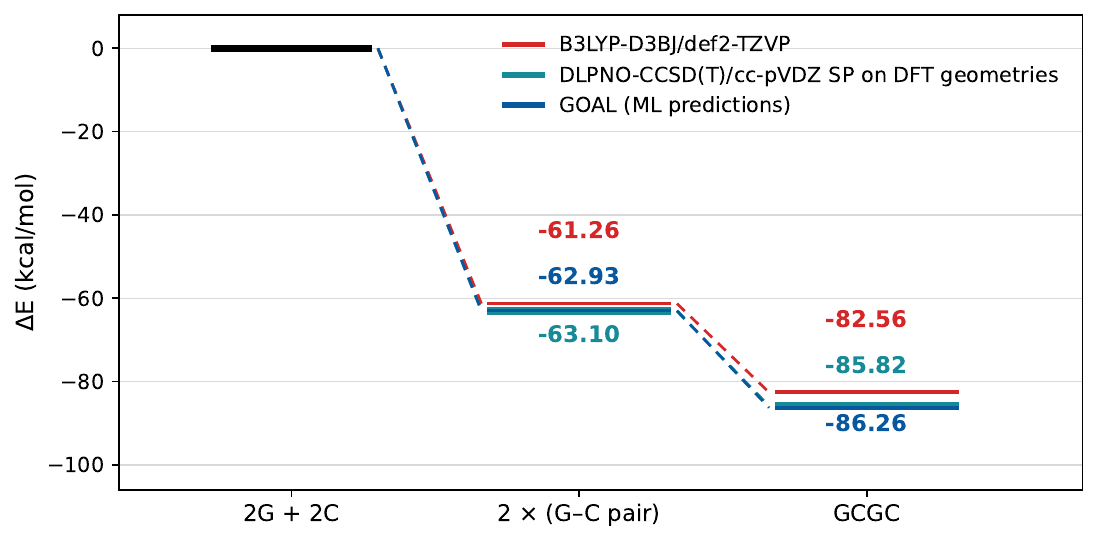}
\caption{Energies relative to two isolated guanines and two isolated cytosines, each independently optimized. Blue denotes GOAL predictions at the DLPNO-CCSD(T)/cc-pVDZ$||$GFN2-xTB level, teal denotes DLPNO-CCSD(T)/cc-pVDZ single points on DFT geometries and red denotes B3LYP-D3BJ/def2-TZVP.}
\label{fig:gc_energy}
\end{figure}

\clearpage
\printsireferences
\clearpage
\endgroup

\end{document}